\newcommand{\FluxFigureTwoDisplayMIK}{3}

\newcommand{\FluxFigureTwoRhoRepeat}{1.000\pm0.000}
\newcommand{\FluxFigureTwoAllRhoRepeat}{1.000\pm0.000}
\newcommand{\FluxFigureThreeNNFourRhoRepeat}{0.926\pm0.007}
\newcommand{\FluxFigureThreeNNFourAllRhoRepeat}{0.464\pm0.048}
\newcommand{\FluxFigureThreeNNEightRhoRepeat}{0.963\pm0.004}
\newcommand{\FluxFigureThreeNNEightAllRhoRepeat}{0.711\pm0.028}
\newcommand{\FluxFigureThreeDenseRhoRepeat}{0.984\pm0.002}
\newcommand{\FluxFigureThreeDenseAllRhoRepeat}{0.984\pm0.002}
\newcommand{\FluxSupportBenchmarkCMIK}{30}

\newcommand{\FluxReferenceFourN}{20{,}000}
\newcommand{\FluxReferenceFourRho}{1.000}
\newcommand{\FluxReferenceNNFourN}{20{,}000}
\newcommand{\FluxReferenceNNFourRho}{0.917}
\newcommand{\FluxReferenceNNFourAllRho}{0.478}
\newcommand{\FluxReferenceNNFourTP}{29}
\newcommand{\FluxReferenceNNFourDisplayed}{29}

\newcommand{\FluxReferenceNNFourPrecision}{1.000}
\newcommand{\FluxReferenceNNFourAP}{0.787}
\newcommand{\FluxReferenceNNFourDcorAP}{0.487}
\newcommand{\FluxReferenceNNFourSubsetAP}{0.201}
\newcommand{\FluxReferenceNNFourSubsetRho}{-0.439}
\newcommand{\FluxReferenceNNEightN}{40{,}000}
\newcommand{\FluxReferenceNNEightRho}{0.960}
\newcommand{\FluxReferenceNNEightAllRho}{0.720}
\newcommand{\FluxReferenceNNEightTP}{45}
\newcommand{\FluxReferenceNNEightDisplayed}{45}

\newcommand{\FluxReferenceNNEightPrecision}{1.000}
\newcommand{\FluxReferenceNNEightAP}{0.893}
\newcommand{\FluxReferenceNNEightDcorAP}{0.672}
\newcommand{\FluxReferenceNNEightSubsetAP}{0.428}
\newcommand{\FluxReferenceNNEightSubsetRho}{0.267}
\newcommand{\FluxReferenceDenseN}{40{,}000}
\newcommand{\FluxReferenceDenseRho}{0.985}
\newcommand{\FluxReferenceDenseAllRho}{0.985}
\newcommand{\FluxReferenceDenseTP}{75}
\newcommand{\FluxReferenceDenseDisplayed}{75}

\newcommand{\UnifiedPulseMIK}{130}
\newcommand{\UnifiedPulseCMIK}{3}
\newcommand{\UnifiedPulseUncoupledN}{40{,}000}

\newcommand{\UnifiedPulseUncoupledEdges}{32}
\newcommand{\UnifiedPulseChainN}{20{,}000}

\newcommand{\UnifiedPulseChainMeanF}{0.7751}

\newcommand{\UnifiedPulseChainEdges}{57}
\newcommand{\UnifiedPulseChainRho}{0.543}
\newcommand{\UnifiedPulseDenseN}{40{,}000}

\newcommand{\UnifiedPulseDenseMeanF}{0.6983}

\newcommand{\UnifiedPulseDenseEdges}{82}
\newcommand{\UnifiedPulseDenseRho}{0.937}

\newcommand{\GCUncoupledPrimaryList}{1.000}
\newcommand{\GCUncoupledPrimaryCoverage}{100.00}
\newcommand{\GCUncoupledPrimaryBatches}{1}
\newcommand{\GCUncoupledPrimaryAllPass}{100.00}
\newcommand{\GCUncoupledPrimaryRetry}{1.000}
\newcommand{\GCUncoupledPrimaryRandom}{100.00}
\newcommand{\GCUncoupledInitial}{0.854532}

\newcommand{\GCUncoupledAuditedHaar}{0.977671}
\newcommand{\GCUncoupledIndividualFinal}{0.976685}

\newcommand{\GCUncoupledIndividualHitMean}{54.125}
\newcommand{\GCUncoupledGraphFinal}{0.977986}

\newcommand{\GCUncoupledGraphHitMean}{9.500}
\newcommand{\GCUncoupledAuditedFinal}{0.977986}

\newcommand{\GCUncoupledShuffledFinal}{0.873135}

\newcommand{\GCChainPrimaryList}{2.250}
\newcommand{\GCChainPrimaryCoverage}{92.19}
\newcommand{\GCChainPrimaryBatches}{3}
\newcommand{\GCChainPrimaryAllPass}{79.17}
\newcommand{\GCChainPrimaryRetry}{3.764}
\newcommand{\GCChainPrimaryRandom}{26.95}
\newcommand{\GCChainInitial}{0.780118}
\newcommand{\GCChainInitialHaar}{0.798795}
\newcommand{\GCChainAuditedHaar}{0.937226}
\newcommand{\GCChainIndividualFinal}{0.933987}

\newcommand{\GCChainIndividualHitMean}{57.250}
\newcommand{\GCChainGraphFinal}{0.938639}

\newcommand{\GCChainGraphHitMean}{23.500}
\newcommand{\GCChainAuditedFinal}{0.938642}

\newcommand{\GCChainShuffledFinal}{0.807798}

\newcommand{\GCDensePrimaryList}{6.875}
\newcommand{\GCDensePrimaryCoverage}{52.34}
\newcommand{\GCDensePrimaryBatches}{8}
\newcommand{\GCDensePrimaryAllPass}{100.00}
\newcommand{\GCDensePrimaryRetry}{8.000}
\newcommand{\GCDensePrimaryRandom}{50.27}
\newcommand{\GCDenseInitial}{0.698146}

\newcommand{\GCDenseAuditedHaar}{0.832533}
\newcommand{\GCDenseIndividualFinal}{0.845490}

\newcommand{\GCDenseGraphFinal}{0.844068}

\newcommand{\GCDenseGraphHitMean}{60.375}
\newcommand{\GCDenseAuditedFinal}{0.845490}

\newcommand{\GCDenseShuffledFinal}{0.826279}

\newcommand{\GCChainValidationGraphList}{2.250}
\newcommand{\GCChainValidationGraphCoverage}{91.41}
\newcommand{\GCChainValidationGraphBatches}{3}
\newcommand{\GCChainValidationGraphAllPass}{57.29}
\newcommand{\GCChainValidationGraphRetry}{4.566}
\newcommand{\GCChainValidationAuditedList}{2.500}
\newcommand{\GCChainValidationAuditedCoverage}{96.88}
\newcommand{\GCChainValidationAuditedBatches}{3}
\newcommand{\GCChainValidationAuditedAllPass}{100.00}
\newcommand{\GCChainValidationAuditedRetry}{3.000}
\newcommand{\GCChainValidationComponentsList}{2.750}
\newcommand{\GCChainValidationComponentsCoverage}{100.00}

\newcommand{\GCChainAuditedCarrierCoverage}{98.83}
\newcommand{\GCChainBlockGraphAuc}{0.6334}
\newcommand{\GCChainBlockSitewiseAuc}{0.6920}
\newcommand{\GCChainBlockJointAuc}{0.5982}
\newcommand{\GCRobustAddQueries}{13\text{--}16}
\newcommand{\GCRobustAddBetter}{6}
\newcommand{\GCRobustDeleteQueries}{10}
\newcommand{\GCRobustDeleteBetter}{4}
\newcommand{\GCRobustOmittedError}{8.07}
\newcommand{\GCRobustOmittedWins}{7}
\newcommand{\GCRobustAuditedWins}{8}

\newcommand{\FluxScreenMIK}{130}
\newcommand{\FluxScreenCMIK}{3}
\newcommand{\FluxPairReferenceCMIK}{30}

\newcommand{\FluxApFiveKThree}{0.779\pm0.018}
\newcommand{\FluxApFiveKThirty}{0.215\pm0.043}
\newcommand{\FluxApTwentyKThree}{0.915\pm0.011}
\newcommand{\FluxApTwentyKThirty}{0.759\pm0.035}
\newcommand{\FluxScanFiveTenAp}{0.619\pm0.064}
\newcommand{\FluxScanTwentySixNonzero}{0.945\pm0.004}
\newcommand{\FluxScanTwentyTenNonzero}{0.945\pm0.010}
\newcommand{\FluxScanNNEightTenAp}{0.907\pm0.017}
\newcommand{\FluxScanNNEightThreeNonzero}{0.926\pm0.005}
\newcommand{\FluxScanNNEightThirtyNonzero}{0.963\pm0.004}
\newcommand{\FluxScanDenseMin}{0.979}
\newcommand{\FluxScanDenseMax}{0.985}
\newcommand{\FluxNullIid}{-0.00281\pm0.00004}
\newcommand{\FluxNullCorr}{0.06164\pm0.00075}
\newcommand{\FluxMatchedNullIid}{-0.00307\pm0.00022}

\newcommand{\FluxMatchedNullTenth}{0.00415\pm0.00068}
\newcommand{\FluxMatchedNullCorr}{0.06089\pm0.00116}
\newcommand{\FluxMatchedDeltaMin}{0.00146}
\newcommand{\FluxMatchedDeltaMax}{0.00197}
\newcommand{\FluxWeakCorr}{0.06234\pm0.00109}
\newcommand{\FluxMatchedDeltaCorr}{0.00146\pm0.00033}
\newcommand{\FluxMatchedOverlapCorr}{5}

\newcommand{\FluxPairComparisonCMIK}{3}
\newcommand{\FluxMatchedOverlapCorrComparison}{0}
\newcommand{\FluxMatchedDeltaCorrComparison}{0.04327\pm0.00077}
\newcommand{\FluxApCorr}{0.702\pm0.033}
\newcommand{\FluxNoiseThreeCleanAp}{0.915\pm0.011}
\newcommand{\FluxNoiseThreeNoisyAp}{0.914\pm0.010}
\newcommand{\FluxNoiseThreeDeltaAp}{-0.0002\pm0.0042}
\newcommand{\FluxNoiseThreeCleanNonzero}{0.917\pm0.004}
\newcommand{\FluxNoiseThreeNoisyNonzero}{0.917\pm0.004}
\newcommand{\FluxNoiseThreeDeltaNonzero}{+0.0003\pm0.0013}
\newcommand{\FluxNoiseThreeCleanAll}{0.610\pm0.020}
\newcommand{\FluxNoiseThreeNoisyAll}{0.608\pm0.017}
\newcommand{\FluxNoiseThreeDeltaAll}{-0.0021\pm0.0070}
\newcommand{\FluxNoiseThirtyCleanAp}{0.759\pm0.035}
\newcommand{\FluxNoiseThirtyNoisyAp}{0.760\pm0.034}
\newcommand{\FluxNoiseThirtyDeltaAp}{+0.0016\pm0.0034}
\newcommand{\FluxNoiseThirtyCleanNonzero}{0.926\pm0.007}
\newcommand{\FluxNoiseThirtyNoisyNonzero}{0.928\pm0.005}
\newcommand{\FluxNoiseThirtyDeltaNonzero}{+0.0019\pm0.0044}
\newcommand{\FluxNoiseThirtyCleanAll}{0.464\pm0.048}
\newcommand{\FluxNoiseThirtyNoisyAll}{0.467\pm0.049}
\newcommand{\FluxNoiseThirtyDeltaAll}{+0.0028\pm0.0051}
\newcommand{\FluxNoiseMaxShift}{0.0028}
\newcommand{\FluxScreenIidP}{0.993\pm0.015}
\newcommand{\FluxScreenIidR}{0.600\pm0.017}
\newcommand{\FluxScreenIidFP}{0.2}
\newcommand{\FluxScreenIidMarginalDrops}{99.8}
\newcommand{\FluxScreenCorrP}{1.000\pm0.000}
\newcommand{\FluxScreenCorrR}{0.621\pm0.017}
\newcommand{\FluxScreenCorrFP}{0.0}
\newcommand{\FluxScreenCorrMarginalDrops}{155.8}
\newcommand{\FluxScreenNoisyP}{0.993\pm0.015}
\newcommand{\FluxScreenNoisyR}{0.604\pm0.015}
\newcommand{\FluxScreenNoisyFP}{0.2}

\newcommand{\FluxSelfMIOneCleanKOneThirty}{1.209\pm0.007}
\newcommand{\FluxSelfMIOneNoisyKOneThirty}{1.209\pm0.007}

\newcommand{\FluxSelfMITwentyCleanKOneThirty}{5.189\pm0.002}
\newcommand{\FluxSelfMITwentyNoisyKOneThirty}{5.141\pm0.002}

\newcommand{\OrientationComparisonRows}{%
Four qubits & 16 & 0 & 0 & 5 & 11\\%
Sparse flux & 45 & 0 & 0 & 16 & 29\\%
Moderate flux & 61 & 6 & 0 & 13 & 42\\%
Dense flux & 91 & 18 & 0 & 7 & 66\\%
Uncoupled pulse & 32 & 0 & 0 & 24 & 8\\%
Segmented-chain pulse & 57 & 1 & 0 & 16 & 40\\%
Dense pulse & 82 & 8 & 0 & 11 & 63\\%
}
\newcommand{\OrientationFluxScreened}{213}
\newcommand{\OrientationFluxVAgree}{24}

\newcommand{\OrientationPulseScreened}{171}
\newcommand{\OrientationPulseVAgree}{9}

\newcommand{\FluxModelCheckCMIK}{30}
\newcommand{\FluxModelCheckScalarFour}{1.0000}
\newcommand{\FluxModelCheckScalarNNFourNonzero}{0.9165}
\newcommand{\FluxModelCheckScalarNNFourAll}{0.4777}
\newcommand{\FluxModelCheckExactBareFour}{1.0000}
\newcommand{\FluxModelCheckExactBareNNFourNonzero}{0.9139}
\newcommand{\FluxModelCheckExactBareNNFourAll}{0.4184}
\newcommand{\FluxModelCheckExactTransmonFour}{1.0000}
\newcommand{\FluxModelCheckExactTransmonNNFourNonzero}{0.8557}
\newcommand{\FluxModelCheckExactTransmonNNFourAll}{0.3648}

\documentclass[twoside,twocolumn,english,aps,showpacs,prx,reprint,amsmath,amssymb,notitlepage,superscriptaddress,longbibliography]{revtex4-1}

\usepackage[T1]{fontenc}
\usepackage[utf8]{inputenc}
\usepackage[english]{babel}
\usepackage{amsmath,amssymb}
\usepackage{bm}
\usepackage{bbm}
\usepackage{mathrsfs}
\usepackage{bigints}
\usepackage{braket}
\usepackage{extarrows}
\usepackage{esint}

\usepackage{graphicx}
\usepackage{subfigure}
\usepackage{booktabs}
\usepackage{multirow}
\usepackage{makecell}
\usepackage{longtable}
\usepackage{dcolumn}
\usepackage{afterpage}
\usepackage[normalem]{ulem}
\usepackage{algpseudocode}
\usepackage{array}
\usepackage{tabularx}

\usepackage{xcolor}
\usepackage{times}

\usepackage{pdfpages}

\usepackage{etoolbox}
\makeatletter
\AtBeginDocument{\let\LS@rot\@undefined}
\@ifundefined{@outputpage@head}{}{%
  \patchcmd{\@outputpage@head}
    {\@ifx{\LS@rot\@undefined}{}{\LS@rot}}
    {}{}{}
}
\patchcmd{\@outputpage}
  {\@ifx{\LS@rot\@undefined}{}{\LS@rot}}
  {}{}{}
\makeatother
\includepdfset{pagecommand={},turn=false,angle=0,fitpaper=false}

\usepackage[
  plainpages=false,
  pdfpagelabels,
  bookmarks,
  bookmarksopen=true,
  bookmarksnumbered=true,
  breaklinks=true,
  linktocpage,
  colorlinks=true,
  linkcolor=blue,
  urlcolor=blue,
  citecolor=blue,
  anchorcolor=green,
  hyperindex=true,
  hyperfigures
]{hyperref}

\newcounter{algorithm}

\newif\ifshowrevision
\showrevisionfalse
\DeclareRobustCommand{\revisioncolor}{\ifshowrevision\color{blue}\fi}
\DeclareRobustCommand{\rev}[1]{{\revisioncolor #1}}
\newenvironment{revision}{\revisioncolor}{}
\hypersetup{hidelinks}
\let\revisionoriginalbibitem\bibitem
\renewcommand{\bibitem}[2][]{%
  \color{black}%
  \revisionoriginalbibitem[#1]{#2}%
  \ifstrequal{#2}{Dai2021Calibration}{\revisioncolor}{}%
  \ifstrequal{#2}{Ding2020FrequencyAware}{\revisioncolor}{}%
  \ifstrequal{#2}{Mundada2018Suppression}{\revisioncolor}{}%
  \ifstrequal{#2}{Sarovar2020detectingcrosstalk}{\revisioncolor}{}%
  \ifstrequal{#2}{Wang2022MicrowaveCrosstalk}{\revisioncolor}{}%
  \ifstrequal{#2}{koch2007transmon}{\revisioncolor}{}%
  \ifstrequal{#2}{barends2014surface}{\revisioncolor}{}%
  \ifstrequal{#2}{decoupling2024}{\revisioncolor}{}%
  \ifstrequal{#2}{PhysRevLett.123.190502}{\revisioncolor}{}%
  \ifstrequal{#2}{heinze2018causalstructure}{\revisioncolor}{}%
  \ifstrequal{#2}{hutchings2017tunable}{\revisioncolor}{}%
  \ifstrequal{#2}{morvan2022optimizing}{\revisioncolor}{}%
  \ifstrequal{#2}{vepsalainen2022feedback}{\revisioncolor}{}%
  \ifstrequal{#2}{ColemanMore1983SparseJacobian}{\revisioncolor}{}%
  \ifstrequal{#2}{Byrd1995LBFGSB}{\revisioncolor}{}%
  \ifstrequal{#2}{Diestel2017GraphTheory}{\revisioncolor}{}%
  \ifstrequal{#2}{CausalQSoftware}{\revisioncolor}{}%
  \ifstrequal{#2}{CausalQRevisionPackage}{\revisioncolor}{}%
  \ifstrequal{#2}{NPEETSoftware}{\revisioncolor}{}%
  \ifstrequal{#2}{aiquantum}{\revisioncolor}{}%
  \ifstrequal{#2}{wu2021strong}{\revisioncolor}{}%
  \ifstrequal{#2}{xiang2023simulating}{\revisioncolor}{}%
  \ifstrequal{#2}{kandala2017hardware}{\revisioncolor}{}%
  \ifstrequal{#2}{carr1954effects}{\revisioncolor}{}%
  \ifstrequal{#2}{khodjasteh2009dynamically}{\revisioncolor}{}%
  \ifstrequal{#2}{granade2012robust}{\revisioncolor}{}%
  \ifstrequal{#2}{hangleiter2024robustly}{\revisioncolor}{}%
  \ifstrequal{#2}{Szekely2007DistanceCorrelation}{\revisioncolor}{}%
}

\begin{document}
\raggedbottom

\title{A Model-Free, Data-Driven Causal Graph Framework for Characterization and Calibration of Superconducting Quantum Chips}

\author{Wei-Feng Zhuang}
\affiliation{Beijing Academy of Quantum Information Sciences, Beijing 100193, China}

\author{Peng Qian}
\affiliation{Beijing Academy of Quantum Information Sciences, Beijing 100193, China}

\author{Xiao Xiao}
\affiliation{Beijing Academy of Quantum Information Sciences, Beijing 100193, China}

\author{Zheng Zhao}
\affiliation{Department of Physics, Tsinghua University, Beijing, 100084, China}

\author{Yan-Wu Gu}
\affiliation{Beijing Academy of Quantum Information Sciences, Beijing 100193, China}

\author{Xu-Dan Chai}
\affiliation{Beijing Academy of Quantum Information Sciences, Beijing 100193, China}

\author{Dong E. Liu}
\email{Correspondence to: dongeliu@mail.tsinghua.edu.cn}
\affiliation{Department of Physics, Tsinghua University, Beijing, 100084, China}
\affiliation{Beijing Academy of Quantum Information Sciences, Beijing 100193, China}
\affiliation{Frontier Science Center for Quantum Information, Beijing 100184, China}
\affiliation{Hefei National Laboratory, Hefei 230088, China}

\begin{abstract}
As superconducting quantum processors scale, calibration becomes a critical bottleneck, characterized by high-dimensional parameter spaces, inter-qubit crosstalk, and non-stationary noise. Conventional model-based approaches often struggle to capture these complexities, while black-box optimization lacks interpretability. In this work, we propose a model-free, causality-aware framework that treats the system's underlying dependency structure as an explicit inference target for characterization and calibration. \rev{We construct interpretable layered dependency graphs by screening candidate edges with numerical independence tests and orienting retained edges according to the calibration sequence.} Through numerical experiments on \rev{flux-to-frequency mapping} and pulse-level tuning, we show that \rev{endpoint-conditioned flux scores rank residual coupling strengths under independent flux sampling. The pulse graphs show how responses spread across qubits and identify candidate performance metrics to remeasure after a control change. Given the inferred graphs, grouping perturbations reduces the optimization queries needed to reach a prescribed mean single-qubit Haar fidelity in the uncoupled and segmented-chain simulations of noiseless two-level qubits, even though the chain graph misses some affected targets in the recheck benchmark.} These results \rev{support} the framework as a diagnostic for calibration complexity and a data-driven \rev{description of} effective connectivity, providing a systematic basis for modular system characterization.
\end{abstract}

\pacs{}
\date{\today}
\maketitle

\section{Introduction}

Superconducting quantum processors based on Josephson circuits have emerged as a leading platform for scalable quantum computation \cite{aiquantum, arute2019quantum, wu2021strong}. Recent progress includes demonstrations of quantum simulation \cite{xiang2023simulating,kandala2017hardware}, quantum error correction~\cite{kelly2015state}, variational algorithms~\cite{moll2018quantum}, and quantum advantage in specific computational tasks~\cite{aiquantum,arute2019quantum, wu2021strong}. Together with continued advances in nanofabrication and system integration, these results underscore the promise of superconducting hardware for large-scale quantum processors \cite{arute2019quantum,krantz2019quantum,vandamme2024highcoherence}.

A central bottleneck in scaling quantum computers is parameter calibration, which entails mapping a high-dimensional set of external controls—such as bias fluxes, drive amplitudes, and waveform parameters—onto stable internal device parameters, thereby enabling high-fidelity operations. In the NISQ (noisy intermediate-scale quantum) regime, this task is inherently limited by noise, slow frequency drift, and residual many-body interactions, which degrade coherence and gate performance \cite{martinis2005decoherence,kjaergaard2020superconducting,PhysRevLett.123.190502,lake2024thermal,decoupling2024}. Calibration must therefore compensate not only for static imperfections but also for continuously evolving dynamical disturbances.

Achieving high fidelity has traditionally relied on model-based optimization strategies, including dynamical decoupling \cite{biercuk2011dynamical,carr1954effects}, dynamically corrected gates \cite{khodjasteh2009dynamically}, gradient-based optimal control algorithms such as GRAPE and its variants \cite{wu2018data,wu2019learning,abdelhafez2019gradient,ciaramella2015newton}, as well as more recent machine-learning-assisted approaches \cite{sivak2022model,niu2019universal}. \rev{The model-based approaches} rely on an explicit mathematical model describing how control parameters determine the system Hamiltonian. Effective optimization therefore presupposes that this control–Hamiltonian relationship is known, at least approximately. In many settings, however, this mathematical description is not directly available and must instead be reconstructed from experimental data. Learning such a model from measurements—commonly referred to as quantum system identification or Hamiltonian learning—aims to characterize the functional relationship between inputs and observable outputs \cite{burgarth2012quantum,wiebe2014hamiltonian,granade2012robust,hangleiter2024robustly,youssry2024experimental}. The effectiveness of model-based calibration thus depends critically on the fidelity of this reconstructed model.

In practice, calibration workflows combine model-driven reasoning with heuristic adjustments, iterative scans, and substantial manual intervention \cite{klimov2024optimizing,wittler2021integrated,majumder2020realtime}. As system size increases, additional structural challenges emerge. The dimensionality of the control space expands rapidly, while inter-qubit couplings and shared control lines create dense, nonlocal parameter dependencies. Crucially, similar degradations in observed performance do not necessarily arise from the same physical mechanism, making the mapping from measured metrics to underlying causes fundamentally ambiguous. In this context, confounders refer to unobserved factors, such as drift, residual environmental noise, or uncontrolled hardware fluctuations, that can induce spurious associations between control parameters and measured performance metrics. \rev{Sarovar \emph{et al.} used conditional dependencies between observed experimental probabilities to detect and localize crosstalk}~\cite{Sarovar2020detectingcrosstalk}.

\rev{We use the calibration sequence and observed data to estimate dependencies in quantum chip characterization and calibration.} We infer a layer-aware directed acyclic graph (DAG) over controls, internal parameters, and performance metrics. \rev{We use ``model-free'' to mean that the graph is estimated from observations and the layer order without specifying a Hamiltonian.} \rev{Our screening procedure draws on the adjacency search of the PC (Peter--Clark) algorithm and uses mutual information to test for conditional independence (CI) within the layer constraints} \cite{spirtes1991fast,colombo2014order,runge2018conditional,runge2019detecting,heinze2018causalstructure}. Our simulations of flux-to-frequency and pulse-parameter mapping show that the resulting graphs \rev{reveal local and nonlocal statistical dependencies}. Crucially, we demonstrate that the inferred \rev{dependency} graph serves as a diagnostic for calibration complexity and a data-driven characterization of the processor's effective connectivity. \rev{We use the pulse graphs to identify candidate performance metrics to recheck, construct task conflict graphs, and group perturbations for gradient measurements. We evaluate the query costs when calibrating to a prescribed gate.}

\section{Causal Calibration Framework: Theory and Algorithm}

\begin{figure*}[t]
    \centering
    \includegraphics[width=\textwidth]{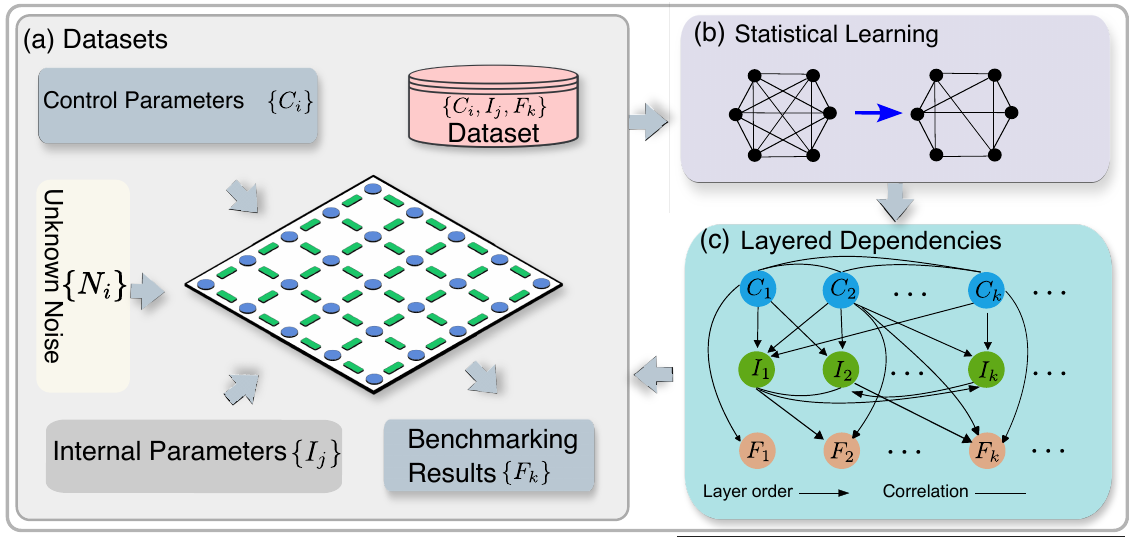}
    \caption{Causality-aware calibration workflow.
    \textbf{(a)} Data layer: collect control parameters $\mathbf C$ (e.g., flux biases and drive amplitudes), internal device parameters $\mathbf I$ (e.g., frequencies, couplings, coherences), and performance metrics $\mathbf F$ (e.g., fidelities), with possible latent noise sources $\{N_i\}$.
    \textbf{(b)} Statistical learning: infer the dependency skeleton via CI tests \rev{over permitted layer pairs}, yielding an undirected graph of \rev{selected dependencies}.
    \textbf{(c)} \rev{Layered dependencies}: use the specified layer order to orient the reference screening graph.
    \rev{Within-layer links illustrate possible associations beyond the screened pairs.}
    Blue nodes represent controls ($\mathbf C$), green nodes internal parameters ($\mathbf I$), and orange nodes performance metrics ($\mathbf F$).}
    \label{fig:calibration-workflow}
\end{figure*}

Modern superconducting quantum processors face a ``curse of dimensionality'' as they scale, where high-dimensional parameter spaces and non-stationary noise make traditional physics-based models incomplete. Treating calibration as a causal inference task allows \rev{dependencies among controls and device responses to be screened directly from data}.

\subsection{Causal Formulation of Calibration Problems}
\label{subsec:causal-formulation}
We frame quantum-chip calibration as a causal problem over three classes of variables: (i) externally set control parameters $\mathbf C=(C_1,\ldots,C_p)$, (ii) internal device parameters $\mathbf I=(I_1,\ldots,I_n)$ that respond to those controls, and (iii) measured performance metrics $\mathbf F=(F_1,\ldots,F_m)$ that quantify operational quality. Here $\mathbf C$ comprises experimental ``knobs'' such as flux biases, drive amplitudes, and pulse-shape parameters; $\mathbf I$ includes quantities such as qubit frequencies, anharmonicities, couplings, and coherence times; and $\mathbf F$ denotes figures of merit such as gate fidelities and error rates.

A natural way to describe these parameter dependencies is through an SCM (structural causal model) \cite{pearl2009causality}, which represents a system using structural equations that map causes to effects while explicitly accounting for unobserved disturbances. In our setting, the calibration process is expressed in two stages,
\begin{equation}
\mathbf I := f(\mathbf C,\mathbf U_I), \qquad
\mathbf F := g(\mathbf I,\mathbf C,\mathbf U_F),
\label{eq:SCM}
\end{equation}
where $f$ and $g$ denote (possibly unknown and nonlinear) calibration mappings, and $\mathbf U_I,\mathbf U_F$ collect unobserved disturbances such as drift, residual environmental noise, and uncontrolled hardware fluctuations. The SCM induces a directed acyclic graph (DAG) $G=(V,E)$ \rev{whose vertices are the measured variables in $\mathbf C$, $\mathbf I$, and $\mathbf F$, and whose edges represent the direct effects specified by the model}. \rev{The model allows} directed edges from controls to internal parameters ($\mathbf C\to\mathbf I$) and from internal parameters to metrics ($\mathbf I\to\mathbf F$). Direct $\mathbf C\to\mathbf F$ edges are also allowed to model effects such as leakage or readout systematics. \rev{The layer constraint} encodes the calibration time order \rev{in which} controls are set, the device responds, and performance is measured.

Once the interventional response $P(\mathbf F \mid \mathrm{do}(\mathbf C=\mathbf c))$ is identifiable, the calibration task can be formulated directly as an optimization problem over control settings under hardware constraints. \rev{The inferred graph captures measured dependencies constrained by the experimental layer order, and a retained edge can reflect a direct effect, a mediated response, or a shared cause. A possible extension would use Fast Causal Inference with the same layer constraints to account for latent common causes}~\cite{spirtes1995latent,zhang2008completeness}.

To illustrate how causal inference can be integrated into the calibration workflow of quantum processors, we summarize the data-to-graph pipeline in Fig.~\ref{fig:calibration-workflow}. In the first step (Fig.~\ref{fig:calibration-workflow}(a)), we follow the standard calibration procedure and collect the dataset $(\mathbf C,\mathbf I,\mathbf F)$ within a single calibration window. Concretely, we record the applied control settings $\mathbf C$, extract (or estimate) internal qubit parameters $\mathbf I$ from the corresponding experimental traces, and measure characterization metrics $\mathbf F$. Collecting these data within the same calibration window \rev{(short relative to the dominant drift timescales) helps limit the contribution of slow drift to the measured dependencies}. Otherwise, drift and other latent disturbances can lead to spurious correlations.
In the second step (Fig.~\ref{fig:calibration-workflow}(b)), we apply conditional-independence tests to prune the fully connected candidate graph \rev{for each permitted layer pair} and obtain a sparse, undirected dependency skeleton. In the third step (Fig.~\ref{fig:calibration-workflow}(c)), \rev{we build the reference DAG by orienting retained edges using the layer order.}

In practical experiments, the precise form of Eq.~\eqref{eq:SCM} is generally unknown, as the exact dependencies among parameters are not directly observable. While some relationships between external controls and internal parameters may appear intuitive, it is often difficult to ascertain which specific internal parameters a given control affects. For example, in flux-tunable qubits, flux crosstalk can complicate the relationship between applied flux and qubit frequency. Similar complexities arise in other quantum control scenarios, where precisely attributing observed changes to particular control parameters is often infeasible in practice. To address these challenges, we use calibration data to infer a layered graph linking controls, internal parameters, and performance metrics. The inferred graph acts as an interpretable calibration map that helps \rev{identify responses to recheck and groups of controls to probe together}.

\subsection{\rev{Layer-aware dependency screening for pre-calibration}}
\rev{Algorithm~\ref{alg:pcmi} is a heuristic dependency screen inspired by the adjacency search of PC} \cite{spirtes1991fast,colombo2014order}. We enforce the ordered layer constraint $\mathbf C \rightarrow \mathbf I \rightarrow \mathbf F$ in structure learning. Given this layer partition, we construct a constrained candidate graph. For each \rev{permitted} layer pair (\rev{such as} $\mathcal{L}_\ell \rightarrow \mathcal{L}_{\ell+1}$), we initialize a fully connected bipartite graph (e.g., connecting every $\Phi_i$ to every $f_j$). This permissive initialization accounts for common hardware effects such as flux crosstalk, coupler-mediated dressing, and spectator-induced shifts.

Starting from the constrained candidate graph, the conditioning-set size $|S|$ is increased iteratively. For each adjacent pair of variables $X-Y$, candidate sets $S$ are selected from the current adjacency set of $X$. \rev{We screen for} $X \perp Y \mid S$ \rev{using the numerical criterion in Eq.~\eqref{eq:screening}. When the criterion is met,} the edge $X-Y$ is removed and $S$ is stored as the separating set $\mathrm{Sep}(X,Y)$. \rev{The screen deletes edges immediately and stops after the first conditioning order with no deletions or after testing the maximum conditioning-set size. The retained edges can depend on the traversal order. The restricted conditioning sets and early stopping can leave higher-order separating sets untested. The causal structure recovery guarantees of the full PC algorithm therefore do not apply to this screen.} Because calibration relations are typically nonlinear, e.g., due to periodic flux dependence and interaction-induced dressing, CI tests are implemented using mutual information (MI) and conditional mutual information (CMI) \cite{frenzel2007partial,runge2018conditional}.

\begin{revision}

A pair is removed when an evaluated estimate satisfies
\begin{equation}
\widehat I(X;Y\mid S)\le\tau_{\mathrm{bits}},
\label{eq:screening}
\end{equation}
where $S=\varnothing$ denotes MI. We denote the neighbor counts for marginal MI and CMI by $k_{\rm MI}$ and $k_{\rm CMI}$, respectively. Their values are specified for each calculation (Methods, Sec.~\ref{subsec:information-estimation}). The cutoff $\tau_{\mathrm{bits}}$ is a numerical threshold on the signed estimate in bits. We use zero for the flux-to-frequency screen. Algorithm~\ref{alg:pcmi} directs every retained edge from the earlier calibration layer to the later one. In Appendix~\ref{app:v-orientation} we independently test which of these directions are supported by unshielded colliders in a joint graph.
\end{revision}

\begin{revision}
\begin{figure*}[t]
\revisioncolor
\centering
\begin{minipage}{0.96\textwidth}

\hrule
\vspace{0.5em}
\refstepcounter{algorithm}
\label{alg:pcmi}\label{algorithm1}
\textbf{Algorithm~\thealgorithm. Heuristic dependency screening with layer constraints}
\vspace{0.35em}\hrule\vspace{0.4em}
\begin{algorithmic}[1]
\Require Samples, variable order, permitted layer pairs, neighbor counts $k_{\rm MI}$ and $k_{\rm CMI}$, cutoff $\tau$, and maximum conditioning size $s_{\max}=2$.
\Ensure Selected dependencies, with directions fixed by the layer order.
\ForAll{permitted pairs of layers}
 \State Initialize their complete bipartite candidate graph $G$; set $\ell=0$ and $\mathrm{changed}=\mathrm{true}$.
 \While{$\mathrm{changed}$ and $\ell\le s_{\max}$}
  \State Set $\mathrm{changed}=\mathrm{false}$ and list the current edges in sorted order.
  \ForAll{edges $(X,Y)$ in that list, with $X$ first in the variable order}
   \ForAll{size-$\ell$ subsets $S$ of current $\operatorname{Adj}(X)\setminus\{Y\}$}
    \State Estimate MI with $k_{\rm MI}$ if $\ell=0$ or CMI with $k_{\rm CMI}$ if $\ell>0$, in bits.
    \If{the estimate is $\le\tau$}
     \State Delete $(X,Y)$ immediately; record $S$; set $\mathrm{changed}=\mathrm{true}$; stop testing this pair.
    \EndIf
   \EndFor
  \EndFor
  \State Increase $\ell$ by one.
 \EndWhile
 \State Direct each retained edge from the earlier layer to the later layer.
\EndFor
\State Return the retained directed edges.
\end{algorithmic}
\vspace{0.3em}\hrule
\end{minipage}
\end{figure*}
\end{revision}

\section{Case Studies: \rev{Flux and Pulse Dependencies}}

A primary challenge in superconducting chip characterization is the presence of unintended classical and quantum crosstalk, such as mutual inductance and flux leakage~\cite{Dai2021Calibration,Wang2022MicrowaveCrosstalk,Mundada2018Suppression,Ding2020FrequencyAware}. In flux-tunable qubits, these interactions cause a single flux bias to shift the frequencies of multiple qubits, complicating the \rev{frequency calibration} process~\cite{Dai2021Calibration,Ding2020FrequencyAware}. We utilize numerical simulations to demonstrate how our framework can distinguish local responses from nonlocal \rev{dependencies in flux and pulse calibration}.

\subsection{\rev{Layered dependency screening for flux-to-frequency calibration}}
\label{sec:Flux_to_Frequcency}
As an illustrative example, we apply the \rev{dependency screen} to the flux-to-frequency calibration problem using the synthetic dataset described in Section~\ref{subsec:model_data}, which is generated from \rev{the self-consistent frequency approximation in Eq.~\eqref{eq:legacy-self-consistent}}, including residual interaction terms that produce cross-qubit frequency shifts. In this setting, the applied flux biases $\{\Phi_i\}$ are treated as control variables, and the corresponding qubit frequencies $\{f_i\}$ as internal variables. In the ideal local picture, each $\Phi_i$ directly influences its target frequency $f_i$, corresponding to the edge $\Phi_i \to f_i$. In the presence of crosstalk, however, a flux bias $\Phi_i$ may also affect nonlocal frequencies $f_j$ with $j \neq i$~\cite{Dai2021Calibration,Wang2022MicrowaveCrosstalk,Mundada2018Suppression,Ding2020FrequencyAware}. The goal is to determine whether the inferred graph recovers both the intended local dependencies and the cross-qubit \rev{associations} induced by the underlying interaction structure.

\begin{figure*}[t]
    \centering
    \includegraphics[width=.85\textwidth]{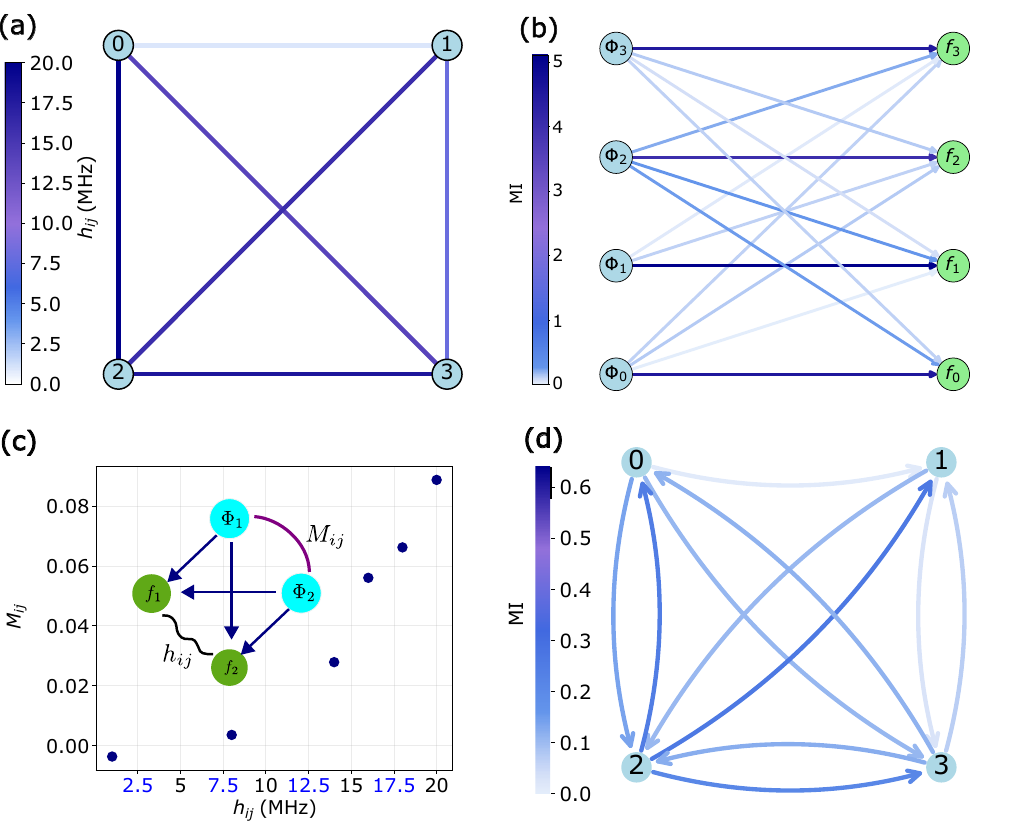}
    \caption{Information-theoretic reconstruction of \rev{dependencies} from quantum calibration data.
    (a) Ground-truth interaction graph of a four-node system, where edge weights $h_{ij}$ represent \rev{the simulated coupling strengths in MHz}. This graph is shown for reference and is not assumed to be known in the inference procedure.
    (b) Empirical dependence graph between control variables $\{\Phi_i\}$ and observable quantities $\{f_j\}$. \rev{The graph shows edges retained by Algorithm~\ref{alg:pcmi} whose marginal MI exceeds the display cutoff.}
    (c) Relationship between physical interaction strength $h_{ij}$ and the endpoint-conditioned score $M_{ij}$ in Eq.~\eqref{eq:M_ij}. \rev{The inset illustrates the two endpoint responses. The scatter uses \FluxReferenceFourN{} samples, with $r_s=\FluxReferenceFourRho$ across the six coupled pairs.}
    (d) \rev{Cross-qubit edges from (b) shown on the qubit layout. In (b) and (d), directions follow the layer order and edge colors encode marginal MI. Both information statistics are in bits. See Sec.~\ref{subsec:information-estimation} for the estimator settings.}}
    \label{fig:four-qubit-flux-frequency}
\end{figure*}

\begin{figure*}[t]
    \centering
    \includegraphics[width=\textwidth]{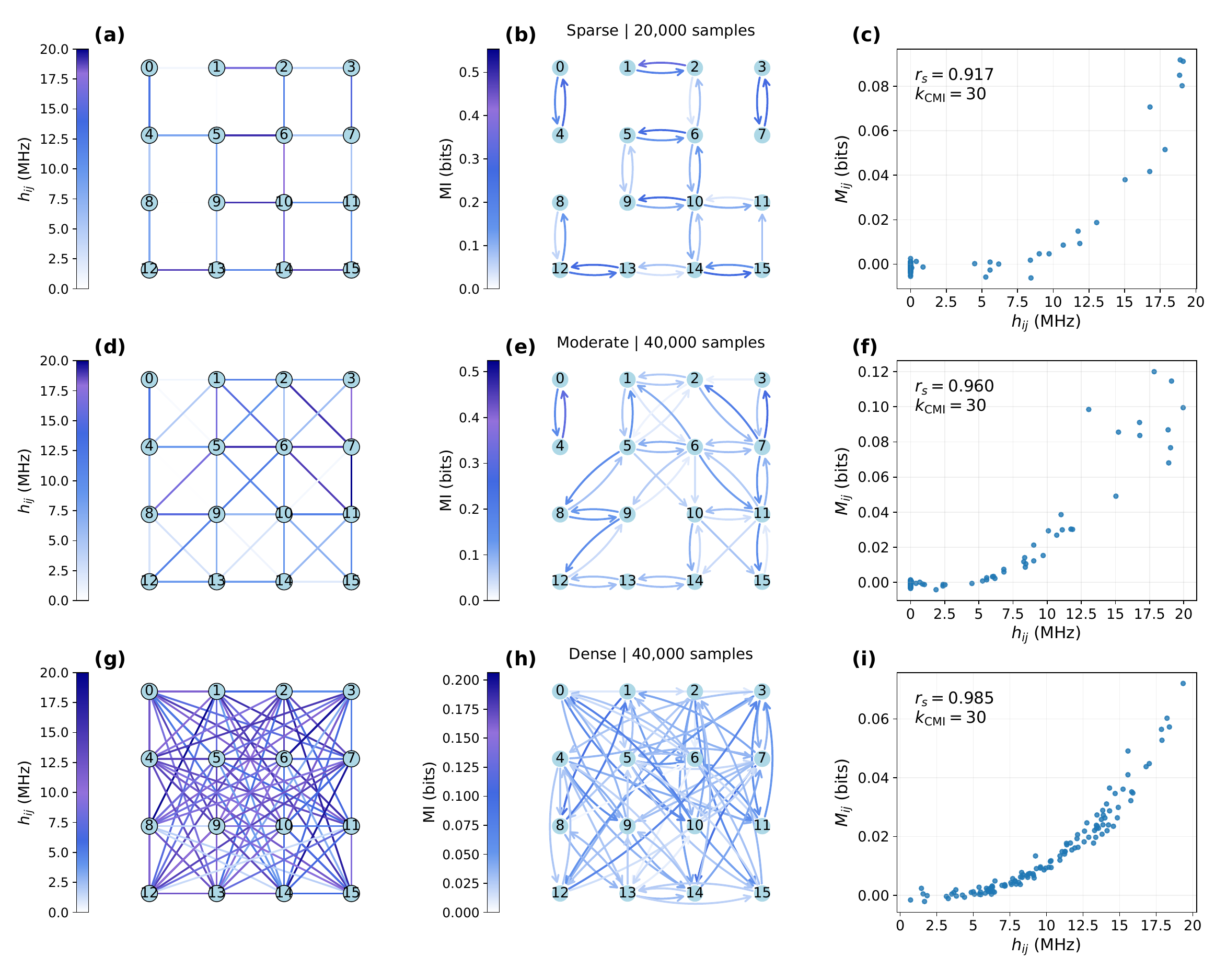}
    \caption{\rev{Flux dependencies} under increasing interaction density.
    (a,d,g) Ground-truth interaction graphs for a \rev{16-qubit system on an open $4\times4$ grid with sparse (a), moderate (d), and dense (g) coupling}. \rev{Edge weights give the coupling coefficients $h_{ij}$ in MHz} and are shown for reference only.
    (b,e,h) \rev{Directed cross-qubit edges retained by Algorithm~\ref{alg:pcmi} with positive marginal MI estimates for display. Edge colors encode these estimates. Appendix~\ref{app:v-orientation} compares the layer directions on the screened edges with the directions obtained from unshielded colliders.}
    (c,f,i) \rev{Endpoint-conditioned pair scores $M_{ij}$ from Eq.~\eqref{eq:M_ij} versus physical coupling strengths $h_{ij}$. The three cases use \FluxReferenceNNFourN{}, \FluxReferenceNNEightN{}, and \FluxReferenceDenseN{} samples, respectively, with noiseless self-consistent frequencies. The panels report rank correlations among coupled pairs. Table~\ref{tab:flux-reproduction} also reports correlations across all pairs. See Sec.~\ref{subsec:information-estimation} for the estimator settings.}}
    \label{fig:coupling-density-scalability}
\end{figure*}

\begin{revision}
In a physical flux-control experiment, the applied voltage or current on a bias line can change the flux through several qubits. We write the transfer from source settings $\mathbf u$ to flux phases as $\boldsymbol\Phi=\mathcal T(\mathbf u,\boldsymbol\xi)$, where $\boldsymbol\xi$ denotes transfer disturbances and $\Phi_i$ is $\pi$ times the physical flux in units of the flux quantum. Mixing between bias lines can therefore correlate the fluxes even when the source settings are independently randomized~\cite{Dai2021Calibration}. A measured dependence between a source setting and a frequency can reflect this mixing as well as direct or mediated qubit interactions.
\end{revision}

To generate calibration data linking the applied fluxes to the resulting qubit frequencies, \rev{we sample the flux phases directly. In the baseline simulations their joint distribution factorizes,}
\begin{revision}
\begin{equation}
p(\boldsymbol\Phi)=\prod_i p_i(\Phi_i).
\label{eq:independent-flux-design}
\end{equation}
We draw each $\Phi_i$ from $\mathcal N(0,0.25^2)$ and use noiseless frequency responses. By Eq.~\eqref{eq:independent-flux-design}, $I(\Phi_i;\Phi_j)=0$ in the population for $i\ne j$. If two such controls contribute to a shared frequency response $f_k$, conditioning on $f_k$ can make them dependent. The combination of marginal independence and positive conditional dependence is the collider signature examined in Appendix~\ref{app:v-orientation}.
\end{revision}

To quantify \rev{the conditional dependence between the flux controls of} qubits $i$ and $j$ from observational data, we define
\begin{equation}
M_{ij}=\tfrac{1}{2}\big[I(\Phi_i;\Phi_j\mid f_i)+I(\Phi_i;\Phi_j\mid f_j)\big],
\label{eq:M_ij}
\end{equation}
as the average CMI associated with the two endpoint frequencies. Since the flux controls $\Phi_i$ and $\Phi_j$ are sampled independently, \rev{a nonzero value of either term can arise from} the shared frequency shifts induced by the residual coupling between the corresponding qubits. The quantity $M_{ij}$ therefore serves as an information-theoretic proxy for \rev{ranking} the underlying interaction \rev{strengths $|h_{ij}|$ in these simulations. Mediated paths can also contribute to the frequency shifts, as in the exchange model of Appendix~\ref{app:flux-model-check}.}

\begin{revision}
In a local uncoupled model $f_i=g_i(\Phi_i,U_i)$ with $\Phi_j$ independent of $(\Phi_i,U_i)$, $\Phi_j$ is also independent of the joint pair $(\Phi_i,f_i)$. Consequently, $I(\Phi_i;\Phi_j\mid f_i)=0$ exactly for the underlying population distribution. Finite-sample CMI estimates can deviate from zero because of estimator bias and sampling fluctuations.
\end{revision}

A representative four-qubit case is illustrated in Fig.~\ref{fig:four-qubit-flux-frequency}. Panel (a) shows the ground-truth coupling graph. Panel (b) presents the inferred DAG linking flux controls $\Phi_i$ to frequencies $f_j$, where edge weights reflect the MI strength. In panel (c), \rev{the pair score $M_{ij}$ recovers the order of all six coupling strengths, a result that holds in each of the five reference datasets.} Finally, panel (d) summarizes the directed \rev{cross-qubit dependencies. Here the arrows follow the layer order. The independent collider analysis in Appendix~\ref{app:v-orientation} yields no directions on these screened edges.}

\rev{We next consider the sixteen-qubit array.} As the interaction density increases \rev{across the examples in Fig.~\ref{fig:coupling-density-scalability}(b,e,h), the screen retains more cross-qubit links, but its recall falls. Of the directed flux-to-frequency links between directly coupled qubits, it recovers \FluxReferenceNNFourTP{} of 48 in the sparse example ($60.4\%$), \FluxReferenceNNEightTP{} of 84 in the moderate example ($53.6\%$), and \FluxReferenceDenseTP{} of 240 in the dense example ($31.25\%$). Every retained link in the sparse and moderate examples connects directly coupled qubits. These links suggest which frequencies to recheck first after a flux adjustment. Other frequencies may also shift through direct or mediated interactions.}

The relationship between physical coupling strength \rev{$|h_{ij}|$} and the inferred statistical dependence $M_{ij}$ is plotted in \rev{Fig.~\ref{fig:coupling-density-scalability}(c,f,i)}. We observe a strong monotonic correlation between these two quantities \rev{among the coupled pairs in all three models. In the sparse reference dataset ($N=\FluxReferenceNNFourN$), Spearman's rank correlation (the Pearson correlation of the ranks) is $\FluxReferenceNNFourRho$ among coupled pairs and $\FluxReferenceNNFourAllRho$ when uncoupled pairs are included. Thus a score that orders the strengths of known couplings can still have difficulty identifying which pairs are coupled. We use average precision (AP) to quantify how well a ranking places directly coupled pairs near the top of the list of all 120 unordered qubit pairs. Ranking by $M_{ij}$ gives higher AP than ranking by distance correlation in both the sparse (\FluxReferenceNNFourAP{} versus \FluxReferenceNNFourDcorAP{}) and moderate (\FluxReferenceNNEightAP{} versus \FluxReferenceNNEightDcorAP{}) reference datasets. In the dense model every pair is coupled, so any ordering gives $\mathrm{AP}=1$. Here Spearman's rank correlation measures how well the score orders pairs by coupling strength. With fewer observations, identifying coupled pairs becomes more difficult at the reference neighbor count. The neighbor count that best distinguishes coupled pairs can also differ from the one that best orders their strengths.}

\rev{These comparisons assume independently sampled fluxes. When the fluxes are correlated, even an uncoupled pair can acquire a score comparable to that of a weakly coupled pair. At $\rho=0.30$ and the reference neighbor count $k_{\rm CMI}=\FluxPairReferenceCMIK$, the score ranges of the eight weakest coupled pairs and their matched uncoupled controls overlap in all five sparse-case datasets. A single cutoff therefore cannot separate the two groups at this setting. With independently sampled fluxes, adding Gaussian noise with a standard deviation of $0.5$~MHz to the observed frequencies has little effect on the sparse-case ranking metrics. Appendix~\ref{app:flux-robustness} gives the full comparisons across datasets and estimator settings.}

\subsection{\rev{Layered dependency screening for pulse parameters}}
We next apply the \rev{same dependency screen} to pulse-level calibration, where control pulses constitute an intermediate layer between static device parameters and gate-level performance. This setting closely reflects practical multiqubit calibration workflows, in which static frequency tuning and dynamical pulse optimization are performed sequentially, while the latter still depends on the static parameters and residual interactions established by the former. \rev{We use the bare frequency response and exchange normalization of the flux study and evolve the driven system in the rotating-wave approximation (Sec.~\ref{subsec:model_data}).}

\begin{figure*}[t]
    \centering
    \includegraphics[width=\textwidth]{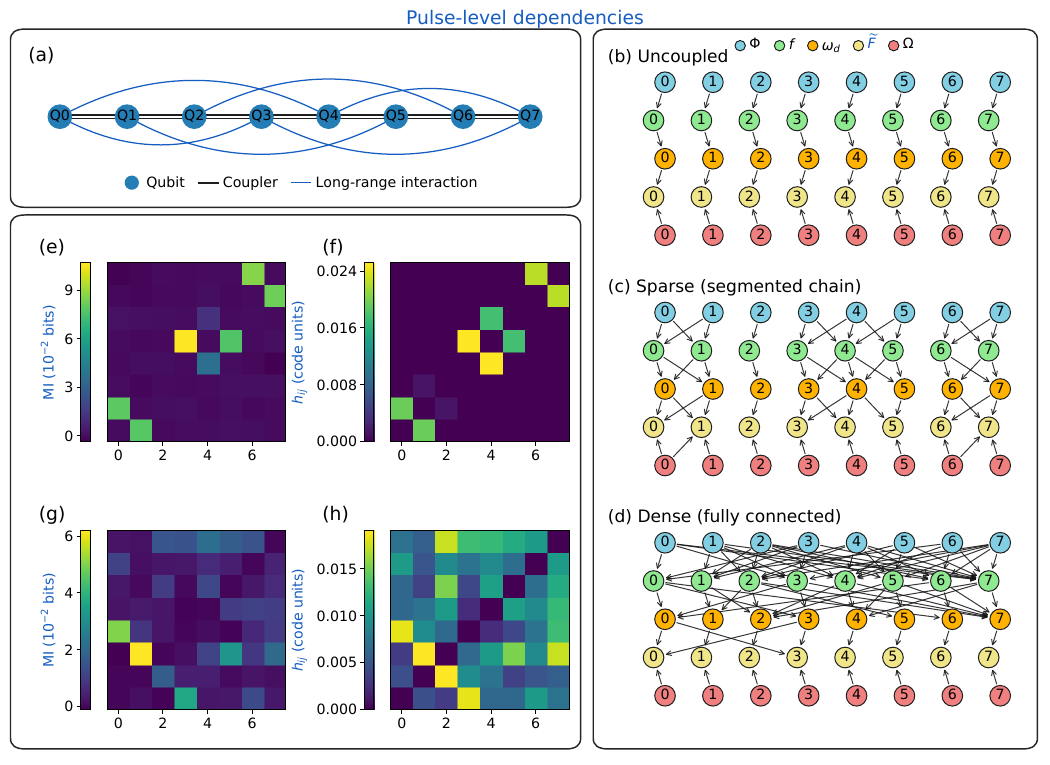}
    \caption{Pulse-level parameter \rev{dependencies} in an 8-qubit calibration benchmark under different interaction topologies.
    \textbf{(a)} Qubit layout with nearest-neighbor couplers (black double lines) and additional long-range interactions (blue links).
    \textbf{(b--d)} Layered \rev{dependency} graphs under three interaction regimes: (b) \rev{uncoupled qubits}, (c) \rev{sparse coupling along a segmented nearest-neighbor chain}, and (d) \rev{dense coupling between all qubit pairs}. Node indices correspond to qubit labels, and node colors denote variables in the pulse-level control stack: external flux bias $\Phi$, qubit frequency $f$, drive frequency $\omega_d$, gate-fidelity surrogate $\rev{\widetilde F}$, and \rev{drive} amplitude $\Omega$.
    \textbf{(e--h)} Comparison between inferred dependence strength and physical coupling patterns. \rev{In (e) and (g), row $i$ indexes the drive and column $j$ indexes the performance target.}
    \textbf{(e)} \rev{Segmented chain:} dependence map between \rev{drive frequencies $\{\omega_{d,i}\}$ and four-probe surrogates $\{\widetilde F_j\}$. The marginal MI $S_{ij}$ in Eq.~\eqref{eq:pulse-mi} uses $k_{\rm MI}=\UnifiedPulseMIK$ (colorbar in $10^{-2}$ bits)}.
    \textbf{(f)} Corresponding physical interaction matrix $h_{ij}$ \rev{in numerical coefficient units} for the \rev{segmented chain}.
    \textbf{(g)} Fully connected regime: dependence map $S_{ij}$ for \rev{$\{\omega_{d,i}\}$ and $\{\widetilde F_j\}$ under dense couplings, using the same $k_{\rm MI}=\UnifiedPulseMIK$.}
    \textbf{(h)} Corresponding interaction matrix $h_{ij}$ \rev{in the same units} for the fully connected system.
    \rev{The chain has components $\{0,1,2\}$, $\{3,4,5\}$, and $\{6,7\}$ with five active links. Dense coupling includes all 28 qubit pairs. The uncoupled graph uses \UnifiedPulseUncoupledN{} samples. Screening in (b)--(d) uses $k_{\rm MI}=\UnifiedPulseMIK$ and $k_{\rm CMI}=\UnifiedPulseCMIK$, with the layer-specific cutoffs in Sec.~\ref{subsec:information-estimation}.}}
    \label{fig:pulse-level-causal-structure}
\end{figure*}

For each qubit $i$, the \rev{nominal} drive amplitude \rev{$\Omega_i^{(0)}$} is independently sampled from a narrow \rev{Gaussian distribution, $\mathcal N(0.07,(0.02/6)^2)$}, with small Gaussian perturbations \rev{of standard deviation $0.005$} added to emulate amplitude calibration errors. \rev{The carrier is centered on the bare frequency, $\omega_{d,i}=f_{0,i}+\epsilon_i^{(d)}$, with Gaussian carrier error of standard deviation $0.02$.} For simplicity, we fix the drive phase at $\phi_i=0$, implementing nominal $X$-axis rotations, and the gate duration is fixed to \rev{$T_{\rm code}=120$ numerical time units. We characterize the performance of the driven qubit by $\widetilde F_i$, its mean fidelity across four probe states relative to the nominal reference for that sample, with spectators initially in $|0\rangle$ (Methods).}

Figure~\ref{fig:pulse-level-causal-structure}(b--d) summarizes the inferred layered \rev{dependency} graphs for an eight-qubit system under three representative interaction regimes. Each column corresponds to a qubit, and nodes represent variables at successive stages of the calibration hierarchy. In the uncoupled regime, the inferred graph is strictly local, with each qubit evolving independently and no cross-qubit dependencies. \rev{Removing links $(2,3)$ and $(5,6)$ from the nearest-neighbor chain divides it into three components. All retained cross-qubit links in this case lie within those components.} In the fully connected regime, \rev{we observe widespread} cross-layer and cross-qubit dependencies. \rev{Here the arrows follow the calibration hierarchy. In particular, $f\to\omega_d$ denotes a screened association in data whose carriers are centered on the bare frequencies $f_0$. Appendix~\ref{app:v-orientation} compares the layer directions with those obtained from unshielded colliders.}

While the inferred graphs in Fig.~\ref{fig:pulse-level-causal-structure}(b--d) characterize the global dependency structure, Fig.~\ref{fig:pulse-level-causal-structure}(e--h) provides a more direct and quantitative view of \rev{the dependence between drive frequency and qubit performance.} As a representative case, we examine \rev{the mutual information between} the drive frequency $\omega_{d,i}$ \rev{and the performance score $\widetilde F_j$ on another qubit,}

\begin{revision}
\begin{equation}
S_{ij}=\widehat I(\omega_{d,i};\widetilde F_j),\qquad i\ne j.
\label{eq:pulse-mi}
\end{equation}
The diagonal is set to zero for display. For the segmented chain and the fully connected system, we estimate $S_{ij}$ from \UnifiedPulseChainN{} and \UnifiedPulseDenseN{} samples, respectively, using $k_{\rm MI}=\UnifiedPulseMIK$ in both cases. We retain signed estimates in bits. The mean four-probe scores are \UnifiedPulseChainMeanF{} and \UnifiedPulseDenseMeanF{}, respectively. Comparing each dependence map with the corresponding coupling matrix gives an off-diagonal rank correlation of $r_s=\UnifiedPulseChainRho$ for the chain and $\UnifiedPulseDenseRho$ for the fully connected system at these sample counts. In what follows, we use the screened graphs in panels (b)--(d) to select candidate qubits for remeasurement after a control adjustment.
\end{revision}

\section{Graph Complexity and Calibration Complexity}
\label{sec:graph-complexity}
A practical challenge in scaling quantum systems is to characterize calibration complexity beyond a simple count of tunable parameters. In many-body devices, \rev{the structure of unwanted interactions matters because} a system with many independent variables can be easier to tune than one with fewer variables coupled through dense, nonlocal crosstalk. \rev{In the pulse graphs,} directed paths allow us to trace \rev{which downstream metrics may respond to a change in a calibration control. We use these paths to relate the graph structure to the measurements required for a given calibration task.}
\begin{revision}

\subsection{From layered structure to calibration tasks}
\label{sec:graph-calibration-benchmark}
In the pulse examples of Fig.~\ref{fig:pulse-level-causal-structure}, a nominally local drive adjustment can change the performance of several qubits. Directed paths identify which readouts to revisit after the adjustment. When two adjustments reach the same target, their inferred responses overlap and our scheduling rule assigns them to different batches. Connected components collect tasks linked by these overlaps, and graph coloring determines which tasks can share a batch~\cite{Diestel2017GraphTheory}. The resulting measurement costs depend on the calibration operation and how the targets are read out.

Let $A$ be the binary adjacency matrix of a directed acyclic graph, with $A_{uv}=1$ for an edge $u\to v$. Then $(A^\ell)_{uv}$ counts directed paths of length $\ell$. Let $L$ denote the longest path length. A calibration task $T_i\subseteq C$ is the set of controls changed together in one local operation. In the numerical study $T_i=\{\Phi_i,\Omega_i,\omega_{d,i}\}$ groups the flux bias, drive amplitude, and carrier at qubit $i$. For $n$ tasks and $m$ performance targets, define
\begin{equation}
 B_{ij}=\mathbf1\!\left[\sum_{a\in T_i}\sum_{\ell=1}^{L}(A^\ell)_{a,F_j}>0\right].
 \label{eq:graph-task-reach}
\end{equation}
The candidate recheck list $\widehat R_i=\{j:B_{ij}=1\}$ contains every performance target reachable from an adjusted control. Each target is counted once, even if several paths reach it. The graph specifies which scores to remeasure, while the measured changes determine the response magnitude.

Two tasks conflict under our scheduling rule if their candidate lists share any target. The symmetric matrix
\begin{equation}
 Q_{ik}=\begin{cases}
 \mathbf1[(BB^{\mathsf T})_{ik}>0],&i\ne k,\\
 0,&i=k
 \end{cases}
 \label{eq:graph-task-conflict}
\end{equation}
is the adjacency matrix of an undirected task conflict graph: its nodes are tasks, and its edges join conflicting pairs. A connected component is a maximal group linked by chains of conflict edges. Let its component sizes be $b_1,\ldots,b_r$, with $\sum_{\ell=1}^r b_\ell=n$. We define
\begin{align}
 \mathcal C_{\rm reach}&=\frac1n\sum_{i=1}^n\sum_{j=1}^m B_{ij},\\
 \mathcal C_{\rm group}&=\frac1n\sum_{\ell=1}^r b_\ell^2,\\
 \mathcal C_{\rm batch}&=\chi(Q).
 \label{eq:graph-workload-profile}
\end{align}
The first quantity, $\mathcal C_{\rm reach}$, is the mean number of distinct targets in a task's recheck list. The second, $\mathcal C_{\rm group}$, is the mean size of the connected group containing a uniformly selected task. A group of size $b_\ell$ is selected with probability $b_\ell/n$, giving $\sum_\ell(b_\ell/n)b_\ell$. Its size measures how many tasks are linked by shared targets.

The third quantity, $\mathcal C_{\rm batch}=\chi(Q)$, gives the minimum number of batches under the rule that tasks with a shared target are performed separately. A proper coloring assigns different colors to adjacent tasks. Tasks of one color have disjoint candidate lists and form one batch. The chromatic number $\chi(Q)$ is the minimum number of colors required~\cite{Diestel2017GraphTheory}.

For example, consider three tasks with candidate target lists $\{F_1,F_2\}$, $\{F_2,F_3\}$, and $\{F_3\}$. The first and second tasks conflict through $F_2$, while the second and third conflict through $F_3$. The first and third tasks have no shared target. The conflict graph is the chain $T_1-T_2-T_3$. Assigning $T_1$ and $T_3$ to one batch and $T_2$ to another gives $\chi(Q)=2$. All three tasks belong to one connected component, while only two batches are required. The tests below assess interference when the tasks within a batch are performed simultaneously.

For a uniformly selected task, checking each listed target separately with unit cost requires $\mathcal C_{\rm reach}$ checks on average. A query that returns all targets instead has the cost defined in Sec.~\ref{sec:graph-colored-optimization}.

{\clubpenalty=10000
We illustrate these costs with the uncoupled, segmented chain, and dense eight-qubit cases in Fig.~\ref{fig:pulse-level-causal-structure}(b--d). For each case, $A$ contains the retained edges of the corresponding graph. There are five variables per qubit, giving 40 nodes in total. Each qubit has one local task and one performance target, so $n=m=8$. Every task reaches its own target. Here $F_j$ denotes the performance node $\widetilde F_j$. The longest paths have $L=3$ edges, as in $\Phi_i\to f_k\to\omega_{d,k}\to F_j$. This path places $F_j$ on task $i$'s list, as does a retained $\Omega_i\to F_j$ or $\omega_{d,i}\to F_j$ edge. We evaluate the resulting recheck lists and derivative probes using the pulse dynamics of Fig.~\ref{fig:pulse-level-causal-structure} and the scoring protocol in Sec.~\ref{sec:graph-calibration-methods}.\par}

\begin{table}[t]
\revisioncolor

\caption{Structure and query compression derived from Fig.~\ref{fig:pulse-level-causal-structure}(b--d). Each layered graph has five nodes per qubit across eight qubits. The number of queries for the loss and gradient $q_{FG}$ includes one baseline and one probe per control color (Sec.~\ref{sec:graph-colored-optimization}). Individual differences use one baseline and one probe for each of the three controls at each of the eight qubits, for $1+8\times3=25$ queries.}
\label{tab:graph-structure}
\begin{ruledtabular}
\begin{tabular}{lrrr}
Quantity & Uncoupled & Segmented chain & Dense\\
\hline
Edges & \UnifiedPulseUncoupledEdges & \UnifiedPulseChainEdges & \UnifiedPulseDenseEdges\\
Reachable task--target pairs & 8 & 18 & 55\\
$\mathcal C_{\rm reach}$ & 1 & 2.25 & 6.875\\
$\mathcal C_{\rm group}$ & 1 & 2.25 & 8\\
Largest group & 1 & 3 & 8\\
$\mathcal C_{\rm batch}$ & 1 & 3 & 8\\
Control colors & 3 & 9 & 24\\
$q_{FG}$ & 4 & 10 & 25\\
\end{tabular}
\end{ruledtabular}
\end{table}

The three cases have the same number of controls, yet the inferred responses leave progressively fewer tasks that can be performed in parallel. The uncoupled case gives eight isolated tasks, the segmented chain gives groups of sizes $(2,1,3,2)$, and the dense case connects all eight [Fig.~\ref{fig:graph-calibration}(a--c)]. This loss of separability lengthens the recheck lists and increases both the number of batches and the cost of estimating the gradient (Table~\ref{tab:graph-structure}).

\subsection{Recheck coverage and parallel calibration}
\label{sec:graph-policy-validation}
We test the recheck lists against the observed changes after each adjustment. For an adjustment event $e$ on task $i$, the affected targets are $R_\tau(e)=\{j:|\Delta F_j|>\tau\}$, where $\Delta F_j$ is the observed score change and $\tau$ is its tolerance. Recheck coverage is the fraction of events for which $R_\tau(e)\subseteq\widehat R_i$.

In the benchmark we set $\tau=10^{-3}$. At each of 16 operating points, we probe the complete three-control adjustment at each qubit in both directions, giving $16\times8\times2=256$ events per case. The segmented chain case achieves $\GCChainPrimaryCoverage\%$ coverage, compared with $\GCChainPrimaryRandom\%$ for random lists of the same size that include the adjusted qubit. Table~\ref{tab:graph-policy} also reports the dense case, where the graph lists an average of $\GCDensePrimaryList$ of the eight targets.

Disjoint recheck lists suggest opportunities for parallel adjustments, which we test by comparing simultaneous and isolated probes. Interference is the absolute difference between the two scores on each adjusted qubit. A schedule passes if this difference is at most $\tau$ on every adjusted qubit in every batch. On the first four operating points, the three batches predicted for the segmented chain pass in $\GCChainPrimaryAllPass\%$ of trials. Discarding failed batches and repeating their tasks serially gives a mean of $\GCChainPrimaryRetry$ batches. The dense case uses eight singleton batches. Failure detection uses the simulated isolated responses. An experiment would also incur the cost of obtaining these reference responses.

\begin{table*}[t]
\revisioncolor

\caption{Recheck and scheduling tests of the graph-based policies. Primary recheck coverage uses 16 operating points, eight qubits, and two signed probes of the complete task per qubit. Scheduling uses the first four operating points, eight fixed sign vectors, and equal averaging over minimum colorings. The last two rows use independent new operating points after freezing the audit additions, with 16 points for rechecks and four for scheduling. Random lists match the graph list size and include the adjusted qubit.}
\label{tab:graph-policy}
\begin{ruledtabular}
\begin{tabular}{lrrrrrr}
Case and policy & Mean list & Coverage (\%) & Random (\%) & Planned batches & All-pass (\%) & With retries\\
\hline
Uncoupled, primary & \GCUncoupledPrimaryList & \GCUncoupledPrimaryCoverage & \GCUncoupledPrimaryRandom & \GCUncoupledPrimaryBatches & \GCUncoupledPrimaryAllPass & \GCUncoupledPrimaryRetry\\
Segmented chain, primary & \GCChainPrimaryList & \GCChainPrimaryCoverage & \GCChainPrimaryRandom & \GCChainPrimaryBatches & \GCChainPrimaryAllPass & \GCChainPrimaryRetry\\
Dense, primary & \GCDensePrimaryList & \GCDensePrimaryCoverage & \GCDensePrimaryRandom & \GCDensePrimaryBatches & \GCDensePrimaryAllPass & \GCDensePrimaryRetry\\
Segmented chain, new points, graph support & \GCChainValidationGraphList & \GCChainValidationGraphCoverage & --- & \GCChainValidationGraphBatches & \GCChainValidationGraphAllPass & \GCChainValidationGraphRetry\\
Segmented chain, new points, audited support & \GCChainValidationAuditedList & \GCChainValidationAuditedCoverage & --- & \GCChainValidationAuditedBatches & \GCChainValidationAuditedAllPass & \GCChainValidationAuditedRetry\\
\end{tabular}
\end{ruledtabular}
\end{table*}

The response audit checks the candidate lists for missing dependencies. We add any target whose score changes by more than $\tau$ in the audit and freeze the resulting lists before independent testing. On the new operating points of the segmented chain, this increases the mean list size from $\GCChainValidationGraphList$ to $\GCChainValidationAuditedList$ and coverage from $\GCChainValidationGraphCoverage\%$ to $\GCChainValidationAuditedCoverage\%$. With the added targets, all schedules pass the interference test and retain the three-batch schedule (Table~\ref{tab:graph-policy}). Probes of the carrier alone attain $\GCChainAuditedCarrierCoverage\%$ coverage after auditing. The audit costs 520 vector queries per model, including a baseline and both signs of four adjustments at eight training points (Sec.~\ref{sec:graph-calibration-methods}). Lists based on the connected components of the physical coupling graph give $\GCChainValidationComponentsCoverage\%$ coverage with $\GCChainValidationComponentsList$ targets per task.

Connected groups also give a way to choose which qubits to tune together. We optimize the drive amplitudes by connected group, one qubit at a time, or jointly over all qubits. The loss is one minus the mean performance score. We quantify convergence by the normalized loss AUC, the mean over all queries of the lowest loss reached divided by the initial loss. Smaller values indicate faster improvement. At four operating points of the segmented chain and 256 queries per method, optimizing by connected group improves on single-qubit tuning by this measure. Joint optimization improves faster still. The AUCs are $\GCChainBlockGraphAuc$ for connected groups, $\GCChainBlockSitewiseAuc$ for individual qubits, and $\GCChainBlockJointAuc$ for joint optimization.

\subsection{Derivative queries using graph coloring}
\label{sec:graph-colored-optimization}
When two controls have disjoint candidate lists, perturbing them together can also save measurements when estimating a gradient. Near a working point, the Jacobian describes how the performance scores respond to small changes in those controls. The candidate lists supply its assumed support and determine which controls can share a probe.

\begin{figure*}[t]
\revisioncolor
\centering
\includegraphics[width=\textwidth]{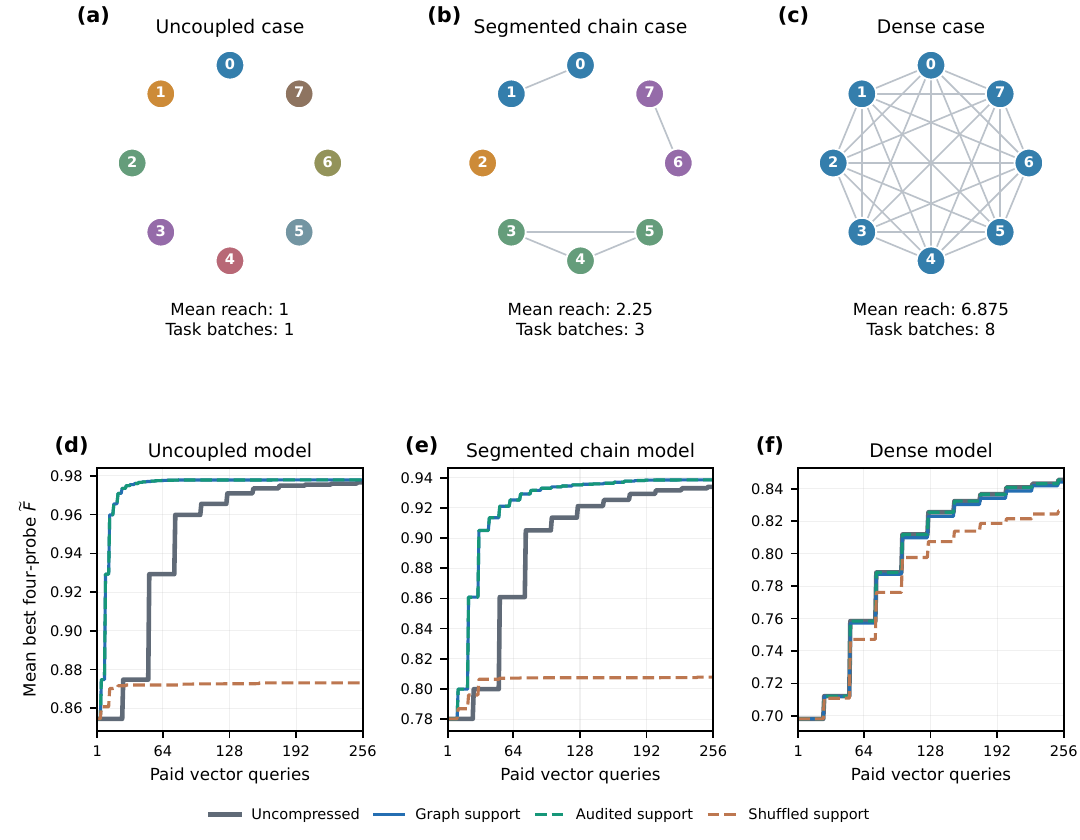}
\caption{Task conflicts and optimization using compressed gradients. (a--c) Task conflict graphs obtained from Fig.~\ref{fig:pulse-level-causal-structure}(b--d) using Eqs.~\eqref{eq:graph-task-reach} and \eqref{eq:graph-task-conflict}. Each node is a local task, and an edge denotes a shared reachable target. Node colors identify connected groups. The batch counts follow the separate coloring rule in Sec.~\ref{sec:graph-calibration-benchmark}. (d--f) Highest queried mean four-probe score versus vector queries, averaged over eight new working points per model. The curve labeled ``Uncompressed'' uses individual differences, with one probe per control. The other curves group probes using graph, audited, or shuffled support. Each query evaluates eight scores at one control setting using the pulse dynamics of Fig.~\ref{fig:pulse-level-causal-structure}. The nominal targets and initial carrier frames remain fixed during each run. The response audit costs 520 queries per model. Graph acquisition, the audit, and final diagnostics are additional to the plotted optimization budget.}
\label{fig:graph-calibration}
\end{figure*}

Let $P$ be the binary support matrix for control responses used for coloring and finite-difference reconstruction. When the tasks partition the controls, let $i(a)$ be the index of the task containing control $a$. We assign that task's candidate list to $a$. For graph support this gives $P_{aj}=B_{i(a),j}$, with $B$ from Eq.~\eqref{eq:graph-task-reach}. The audited variant uses the augmented task lists, and the shuffled variant permutes the rows of $B$ before assigning them to controls.

The control conflict graph $G_{\mathrm{ctrl}}$ has one vertex per control coordinate. Two distinct coordinates $a$ and $b$ are joined by an edge if $P_{aj}=P_{bj}=1$ for some target $j$. Controls of one color have disjoint candidate responses and can be perturbed in the same query. This compresses the finite-difference measurements of a sparse Jacobian~\cite{ColemanMore1983SparseJacobian}. Let $z$ be the vector of normalized controls and $F_j(z)$ the score of target $j$. Write $e_r$ for the unit vector in coordinate $r$, $h_r$ for its signed step, and $C(a)$ for the color class containing $a$. The estimated derivative is
\begin{equation}
 \widehat J_{aj}=P_{aj}
 \frac{F_j(z+\sum_{r\in C(a)}h_r e_r)-F_j(z)}{h_a}.
 \label{eq:graph-colored-difference}
\end{equation}
When the support is complete for these perturbations, each listed score responds to only one control in its color class. Equation~\eqref{eq:graph-colored-difference} then recovers the individual finite difference. A missing dependency can mix two responses in the same difference and bias the inferred derivative. For the loss $\ell=1-m^{-1}\sum_j F_j$, the estimated gradient is $\widehat g_a=-m^{-1}\sum_j\widehat J_{aj}$.

For example, with graph support in the segmented chain, one color probes $\Omega_0$, $\Omega_2$, $\Omega_3$, and $\Omega_6$ together. Their candidate lists are $\{F_0,F_1\}$, $\{F_2\}$, $\{F_3,F_4,F_5\}$, and $\{F_6,F_7\}$, so each listed score is assigned to one of the four perturbed controls. The audit adds $F_1$ to the list for $\Omega_2$. The two amplitude probes now share a target and use separate queries.

A vector query evaluates all $m$ scores at one fixed control setting. The baseline query at $z$ supplies the loss and the scores $F_j(z)$ reused in Eq.~\eqref{eq:graph-colored-difference}. Let $n_{\mathrm{col}}(G_{\mathrm{ctrl}})$ be the number of colors used and $\chi(G_{\mathrm{ctrl}})$ the minimum over all proper colorings of this graph. Each color requires one query at the setting obtained by perturbing its controls together. The number of queries for a complete evaluation of the loss and gradient is
\begin{equation}
 q_{FG}=1+n_{\mathrm{col}}(G_{\mathrm{ctrl}}).
 \label{eq:graph-gradient-cost}
\end{equation}
Individual differences use one probe per control plus the baseline, for $1+|C|$ queries. For the eight-qubit cases in Fig.~\ref{fig:pulse-level-causal-structure}(b--d), each task $T_i=\{\Phi_i,\Omega_i,\omega_{d,i}\}$ contributes three controls that inherit the same candidate list. This gives $|C|=8\times3=24$ coordinates and $m=8$ targets, so individual differences cost 25 queries. Coloring the graph support requires 3, 9, and 24 colors in the uncoupled, segmented chain, and dense cases, respectively, attaining $\chi(G_{\mathrm{ctrl}})$ in each case. The corresponding costs are 4, 10, and 25 queries.

We compare the methods at a fixed budget of 256 vector queries using the same L-BFGS-B solver~\cite{Byrd1995LBFGSB}. The solver proposes trial settings from the loss and estimated gradient, and we retain the setting with the highest queried mean score. If the budget were used only for complete evaluations of the loss and gradient, it would allow 64, 25, and 10 evaluations in the three cases, compared with 10 for individual differences.

\begin{table*}[t]
\revisioncolor

\caption{Mean final four-probe score over eight new working points per coupling model. Each run optimizes 24 controls with 256 vector queries. The methods use the same solver and initial settings. Shuffling reassigns the support lists to controls while preserving the number of colors. The last column gives the mean single-qubit Haar fidelity at the final settings obtained with audited support, relative to the same nominal target.}
\label{tab:graph-optimization}
\begin{ruledtabular}
\begin{tabular}{lrrrrrr}
Case & Initial $\overline F$ & Individual differences & Graph support & Audited support & Shuffled support & Audited Haar\\
\hline
Uncoupled & \GCUncoupledInitial & \GCUncoupledIndividualFinal & \GCUncoupledGraphFinal & \GCUncoupledAuditedFinal & \GCUncoupledShuffledFinal & \GCUncoupledAuditedHaar\\
Segmented chain & \GCChainInitial & \GCChainIndividualFinal & \GCChainGraphFinal & \GCChainAuditedFinal & \GCChainShuffledFinal & \GCChainAuditedHaar\\
Dense & \GCDenseInitial & \GCDenseIndividualFinal & \GCDenseGraphFinal & \GCDenseAuditedFinal & \GCDenseShuffledFinal & \GCDenseAuditedHaar\\
\end{tabular}
\end{ruledtabular}
\end{table*}

The savings per gradient estimate translate into faster initial calibration for the uncoupled and segmented chain cases [Fig.~\ref{fig:graph-calibration}(d,e)]. At each query count, the curves average the best mean four-probe score found so far over the eight starting points for each model. For a gain of 0.05 over the starting score, graph support reduces the mean query count from $\GCUncoupledIndividualHitMean$ to $\GCUncoupledGraphHitMean$ in the uncoupled case and from $\GCChainIndividualHitMean$ to $\GCChainGraphHitMean$ in the segmented chain. Graph and audited support also give higher terminal scores than individual differences at all eight starting points in each case (Table~\ref{tab:graph-optimization}). The segmented-chain graph provides this benefit with incomplete recheck lists, which cover all affected targets in $\GCChainValidationGraphCoverage\%$ of events at new operating points (Table~\ref{tab:graph-policy}). Shuffling the lists preserves the number of colors but degrades performance in both cases, showing that the assignment of responses to controls matters. With audited support in the segmented chain, the mean Haar fidelity for the same target increases from $\GCChainInitialHaar$ to $\GCChainAuditedHaar$. Appendix~\ref{app:graph-robustness} tests how support errors change the query cost and optimization outcome in the segmented chain.

In the dense case, the inferred overlap makes every control require its own perturbation [Fig.~\ref{fig:graph-calibration}(f)]. Graph support and individual differences both require 25 queries per evaluation of the loss and gradient and reach the 0.05 gain after an average of $\GCDenseGraphHitMean$ queries. All methods attain that gain at all eight starting points. The graph support gives a slightly lower terminal mean score than individual differences ($\GCDenseGraphFinal$ versus $\GCDenseIndividualFinal$). The audited support covers all control--target pairs and gives the same probes as individual differences, so the two curves coincide.

Short recheck lists reduce the number of measurements when targets are read individually. In the optimization benchmark, each query returns every target, and the savings come from combining perturbations whose responses can be distinguished in those readouts. Graph acquisition and the 520 queries used for the response audit are additional to the optimization budget. These costs describe noiseless two-level dynamics for the three fixed coupling matrices within the stated control bounds.

\end{revision}
\begin{revision}

\section{Fixed-Target Gate Calibration}
\label{sec:fixed-gate}

The preceding benchmark fixes the nominal target in Eq.~\eqref{eq:pulse-nominal-target} at each initial working point and calibrates the controls to improve its four-probe score (Sec.~\ref{sec:graph-colored-optimization}). To test whether the inferred dependencies also guide calibration to a prescribed gate, we use the same graphs and time-dependent Hamiltonian for an $X_{\pi/2}$ target. The query comparison uses the mean single-qubit Haar fidelity of the resulting channels.

\begin{figure*}[t]
\revisioncolor
\centering
\includegraphics[width=\textwidth]{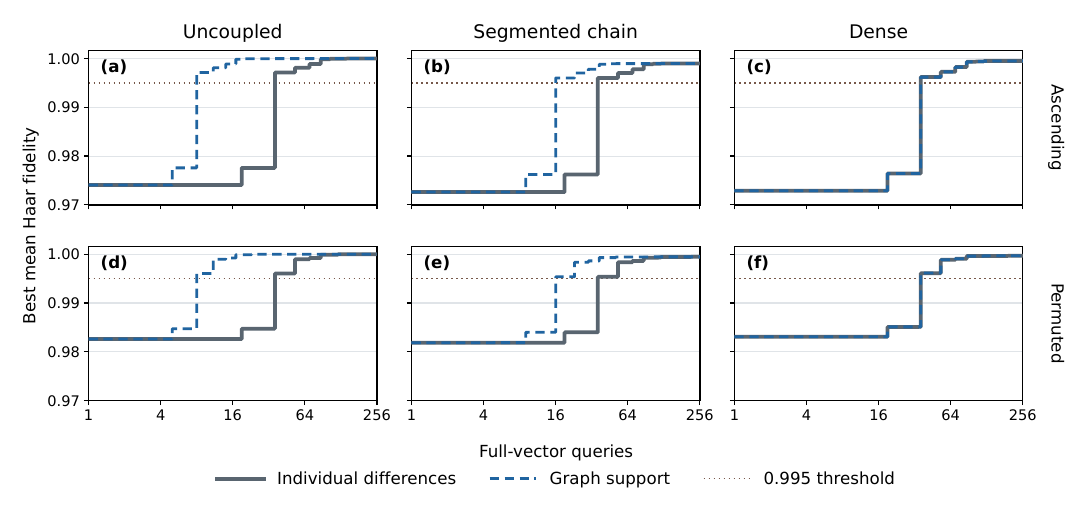}
\caption{Calibration to $X_{\pi/2}$ using graph coloring. Columns show the uncoupled, segmented chain, and dense models for the ascending (a--c) and permuted (d--f) frequency assignments. Curves give the highest mean single-qubit Haar fidelity reached by each query. The query axis is logarithmic. Both methods start from the same settings in each panel, use 4~ns pulses, and have a budget of 256 vector queries. The dotted line marks a mean fidelity of 0.995.}
\label{fig:fixed-gate-graph}
\end{figure*}

The ensembles used to infer the graphs vary both carrier detuning and drive amplitude. The carrier and amplitude errors have standard deviations $0.02$ and $0.005$, respectively, or $28.6\%$ and $7.1\%$ of the mean nominal Rabi amplitude $0.07$. The resulting mean four-probe scores in Fig.~\ref{fig:pulse-level-causal-structure} are $0.872906$, $0.775055$, and $0.698254$ for the uncoupled, segmented chain, and dense cases.

When the bare frequency difference is comparable to the exchange matrix element, excitation transfer couples the single-qubit dynamics. In the characterization ensembles, $45.30\%$ of segmented chain samples and $82.65\%$ of dense samples contain at least one coupled pair with $|f_{0,i}-f_{0,j}|\le |h_{ij}|$.

To reduce resonant exchange, we assign the bare frequencies $3.0,3.5,\ldots,6.5$~GHz to the eight qubits, with a minimum separation of $0.5$~GHz. We use the response in Eq.~\eqref{eq:flux_freq} to obtain the flux biases for an ascending assignment and a fixed permutation of this frequency ladder. The dense coupling matrix is the one used in the pulse study (Sec.~\ref{subsec:model_data}). The target on every qubit is $V=X_{\pi/2}=\exp(-i\pi X/4)$. All eight qubits are driven simultaneously by rectangular pulses of duration $T=4$~ns and nominal Rabi frequency $\Omega=1/(4T)=0.0625$~GHz. For an isolated resonant qubit, these values give a rotation by $\pi/2$. The evolution follows Eq.~\eqref{eq:full-drive}, including exchange and the phases from carrier-frequency differences.

At each working point, the target and logical frame are fixed throughout calibration. For qubit $i$, we compute the Haar fidelity of its induced single-qubit channel relative to $V$, with all other input qubits in $|0\rangle$. The objective is the mean of these eight fidelities. We also report the minimum to quantify the variation among qubits.

For each frequency plan, we compare calibration of the carriers alone with joint calibration of amplitudes and carriers from the same initial settings. Each query returns all eight channel fidelities. The carrier scan uses one initial query and four offsets per carrier in each of three sweeps, for $1+3\times8\times4=97$ queries. Joint calibration varies one amplitude and one carrier per qubit, giving $2\times8=16$ coordinates. L-BFGS-B uses a finite difference for each coordinate and a budget of 256 queries, including probes, line searches, and repeated settings.

\begin{table}[b]
\revisioncolor

\caption{Calibration to $X_{\pi/2}$ for two frequency assignments on the same dense model. Initial, Carrier, and Joint give mean single-qubit Haar fidelities. Calibration of the carriers alone uses 97 vector queries, including the initial evaluation and three sweeps. Joint calibration starts from the same settings and uses 256 queries. ``Min.'' gives the lowest single-qubit fidelity after joint calibration.}
\label{tab:fixed-gate}
\begin{ruledtabular}
\setlength{\tabcolsep}{3pt}
\begin{tabular}{lrrrr}
Plan & Initial & Carrier & Joint & Min. \\
\hline
Ascending & 0.972890 & 0.994621 & 0.999470 & 0.998886 \\
Permuted  & 0.983059 & 0.997828 & 0.999673 & 0.999553 \\
\end{tabular}
\end{ruledtabular}
\end{table}

Adjusting the carriers recovers most of the observed fidelity gain on the dense coupling matrix. In the ascending and permuted plans, carrier-only calibration raises the mean fidelity to $0.994621$ and $0.997828$, respectively. Calibrating the amplitudes along with the carriers further raises the mean to $0.999470$ and $0.999673$, with minimum qubit fidelities of $0.998886$ and $0.999553$ (Table~\ref{tab:fixed-gate}).

Graph coloring can combine some of the probes needed to calibrate amplitudes and carriers jointly. We compare grouped and individual probes under the same two frequency plans in each of the uncoupled, segmented chain, and dense models. The inferred graphs in Fig.~\ref{fig:pulse-level-causal-structure}(b--d) supply the derivative supports used to color the 16 amplitude and carrier coordinates (Sec.~\ref{subsec:fixed-gate-methods}). Both methods use the same initial pulse offsets, solver, and query budget.

The same pattern of query savings appears for both frequency assignments [Fig.~\ref{fig:fixed-gate-graph}(a--f)]. An evaluation of the loss and gradient requires 17 queries with individual differences. With graph support, it requires 3, 7, and 17 queries in the uncoupled, segmented chain, and dense cases, respectively. Graph support reaches a mean fidelity of 0.995 after 8 queries for uncoupled qubits and 16 for the segmented chain, compared with 36 for individual differences. In the dense graph, every pair of control coordinates shares a candidate response, so all 16 perturbations remain separate and both methods reach the same threshold after 36 queries. The final fidelities agree to six decimal places for every pair of runs.

Each panel of Fig.~\ref{fig:fixed-gate-graph} holds the physical conditions fixed, isolating the effect of grouping probes on query cost. The higher fixed-gate values relative to the characterization ensembles accompany changes in frequency assignment, pulse duration, pulse area, target operation, and fidelity metric. These simulations use two-level models with rectangular pulses and omit leakage, relaxation, dephasing, measurement noise, and pulse distortion.

\end{revision}

\section{Conclusion}
\rev{We used the calibration sequence to orient statistically selected dependencies among controls, internal parameters, and performance metrics of superconducting quantum chips.} Using synthetic case studies on flux-to-frequency \rev{mapping} and pulse-to-\rev{performance dependencies, we showed how the measured responses can guide calibration. With independently varied fluxes, the pair score tracked residual coupling strength. It also distinguished coupled from uncoupled pairs with an AP of \FluxReferenceNNFourAP{} in the sparse example and \FluxReferenceNNEightAP{} in the moderate example, exceeding distance correlation in both cases. Across the three arrays the directed screen found more cross-qubit links as coupling became denser, yet its recall fell from about three fifths in the sparse array to less than one third in the dense array. The graph can thus guide the first frequency checks after a bias adjustment, while frequencies outside the screened set may still respond.}

A key practical outcome of our framework is that \rev{the overlap between control responses helps explain why systems with the same number of tunable parameters can require different numbers of calibration measurements. In the pulse benchmarks, the segmented-chain graph captured enough of the control--response dependencies to group derivative probes despite missing some affected targets in the recheck tests. At both tested frequency plans, graph-guided calibration reached a mean single-qubit Haar fidelity of $0.995$ for the fixed $X_{\pi/2}$ target in 16 queries, compared with 36 for individual differences (Sec.~\ref{sec:fixed-gate}). The uncoupled case also benefited from grouped probes. The dense case required separate probes because of shared responses. These query counts cover optimization after the graph is available.}

Beyond calibration guidance, the learned weighted graph provides a data-driven view of an ``effective connectivity'' of the processor that captures calibration-relevant \rev{responses extending beyond the connections evident from the chip layout. Targeted perturbations on hardware could test which dependencies persist across operating points as the device drifts. Measuring the cost of learning and verifying the graph alongside the savings over successive calibration cycles would show where modular calibration is practical on larger processors.}

\section{Code availability}
\label{sec:code-availability}
\rev{The scripts, software requirements, and reproduction guide for the numerical benchmarks are publicly available on GitHub in Causal-Q v2026.11.20.1~\cite{CausalQRevisionPackage}. The initial implementation is available separately~\cite{CausalQSoftware}.}

\begin{revision}
\section{Data availability}
\label{sec:data-availability}
{\interlinepenalty=10000
The synthetic samples, dependence estimates, calibration query records, and numerical results underlying Figs.~2--10, Tables~I--VIII, and supplemental Figs.~S1--S3 are publicly available in the \href{https://github.com/BAQIS-Quantum/Causal-Q/tree/v2026.11.20.1}{Causal-Q GitHub repository}, version v2026.11.20.1~\cite{CausalQRevisionPackage}.\par}
\end{revision}

\section{Methods}
\subsection{Physical Model and Data Generation}
\label{subsec:model_data}
In practical calibration experiments, the exact functional dependencies among parameters---such as which internal properties are affected by which external controls---are often unknown or only partially understood. While some relationships, like flux-to-frequency tuning, may appear intuitive, real devices exhibit crosstalk, nonlinearities, and residual couplings that complicate the picture. For instance, in flux-tunable qubits, mutual inductance and shared couplers can lead to situations where adjusting the flux $\Phi_i$ not only tunes qubit $i$'s frequency $f_i$, but also inadvertently shifts $f_j$ for $j\neq i$.

To address this, we adopt a simulation-based approach. Starting from a \rev{two-level} physical model, we generate synthetic calibration datasets and apply \rev{layer-constrained dependency screening} over the key variable sets $(\mathbf C,\mathbf I,\rev{\mathbf F})$, where $\mathbf C$ denotes control parameters, $\mathbf I$ denotes internal chip parameters, and $\rev{\mathbf F}$ denotes performance metrics. \rev{The two-level model omits higher transmon levels, leakage, and decoherence.}

We model the system using the following multiqubit Hamiltonian in the lab frame (with $\hbar=1$):
\begin{equation}
H(t)=H_{\text{static}}+H_d(t),
\label{eq:fullH}
\end{equation}
where the static part comprises both single-qubit and two-qubit interaction terms
\begin{equation}
H_{\text{static}}=H_0+V.
\label{eq:H_static}
\end{equation}
The single qubit term $H_0$ is given by
\begin{equation}
H_0=\sum_i\frac{f_{0,i}(\Phi_i)}2Z_i,
\label{eq:H0}
\end{equation}
where $Z_i$ is the Pauli-$Z$ operator on qubit $i$, and $f_{0,i}(\Phi_i)$ denotes the \rev{bare} qubit frequency determined by the external flux bias $\Phi_i$.

\begin{revision}
For a flux-tunable transmon, $\Phi_i=\pi\Phi_i^{\rm phys}/\Phi_0$ is the dimensionless flux phase, $\Phi_0$ is the flux quantum, and $d_i$ is the SQUID asymmetry. We sample $\Phi_i$ directly, omitting the transfer from voltage or current to flux described in Sec.~\ref{sec:Flux_to_Frequcency}. The flux dependence of the frequency is modeled as
\begin{equation}
f_{0,i}(\Phi_i)=B_i\left[\cos^2\Phi_i+d_i^2\sin^2\Phi_i\right]^{1/2}-C_i.
\label{eq:flux_freq}
\end{equation}
Here $B_i$ sets the frequency scale and $C_i$ is a constant offset, so $f_{0,i}(0)=B_i-C_i$. In the standard transmon approximation, the SQUID Josephson energy is $E_{J,i}(\Phi_i)=E_{J\Sigma,i}[\cos^2\Phi_i+d_i^2\sin^2\Phi_i]^{1/2}$ and $f_{0,i}\simeq\sqrt{8E_{C,i}E_{J,i}(\Phi_i)}-E_{C,i}$ in units with $\hbar=1$~\cite{koch2007transmon}. This gives a fourth root of the bracket, while the phenomenological response in Eq.~\eqref{eq:flux_freq} uses a square root. Appendix~\ref{app:flux-model-check} compares the two responses with matched samples.
\end{revision}

Static two-qubit interactions are modeled by the $XX$ coupling term
\begin{equation}
V=\sum_{i<j}h_{ij}X_iX_j,
\label{eq:V}
\end{equation}
where $X_i$ is the Pauli-$X$ operator on qubit $i$, and $h_{ij}$ is the coupling strength between qubits $i$ and $j$, possibly mediated by tunable couplers. \rev{Keeping the excitation-conserving part gives, with $a_i=|0\rangle_i\langle1|$,}

\begin{revision}
\begin{equation}
\frac{h_{ij}}2(X_iX_j+Y_iY_j)
=h_{ij}(a_i^\dagger a_j+a_j^\dagger a_i).
\label{eq:coupling-rwa}
\end{equation}
The terms that create or annihilate excitation pairs oscillate at the sum frequencies in the interaction picture and are omitted in the coupling RWA. The resulting exchange model has matrix element $h_{ij}$ and a leading far-detuned frequency shift $h_{ij}^2/(f_{0,i}-f_{0,j})$ when $|h_{ij}|\ll|f_{0,i}-f_{0,j}|$. This shift excludes counter-rotating contributions of the full $XX$ interaction.
\end{revision}

We use the static Hamiltonian in Eq.~\eqref{eq:H_static} to simulate the flux-to-frequency behavior and generate datasets for \rev{dependency screening}. Specifically, we compute the effective qubit frequencies under various flux configurations \rev{by approximating the coupling-induced shifts with the scalar self-consistent equations}

\begin{revision}
\begin{equation}
f_i=f_{0,i}+\sum_{j\ne i}\frac{h_{ij}^{\,2}}{f_i-f_{0,j}}.
\label{eq:legacy-self-consistent}
\end{equation}
The effective frequency $f_i$ includes the coupling shift from the bare response $f_{0,i}$ in Eq.~\eqref{eq:flux_freq}. The static frequency calculations express $f_i$, $f_{0,i}$, and $h_{ij}$ in GHz, with energies divided by Planck's constant. Initialization and iteration of these scalar equations can affect branch selection near resonance.
\end{revision}

On the other hand, coherent control in Eq.~\eqref{eq:fullH} is captured by the drive term
\begin{equation}
H_d(t)=\frac12\sum_i\Omega_{d,i}(t)\cos\!\bigl(\omega_{d,i}t+\phi_i\bigr)X_i,
\label{eq:Hd}
\end{equation}
where $\Omega_{d,i}(t)$ is the envelope applied to qubit $i$ at carrier frequency $\omega_{d,i}$ with phase $\phi_i$. To simplify the analysis of driven qubit dynamics, we move to a rotating frame (RF) defined by the unitary transformation $U_R(t)=\prod_i\exp(-i\rev{\omega_{d,i}}tZ_i/2)$, \rev{with the state convention $|\psi_{\rm RF}\rangle=U_R^\dagger|\psi\rangle$.} In this frame, the effective Hamiltonian becomes

\begin{revision}
\begin{equation}
H_{\rm RF}=U_R^\dagger HU_R-iU_R^\dagger\dot U_R.
\label{eq:rotating-frame}
\end{equation}
The rotating-wave approximation (RWA) drops terms at carrier sums and twice the carrier frequencies, giving
\end{revision}

\begin{equation}
\begin{aligned}
\rev{H_{\rm RF}^{\rm RWA}}={}&\rev{\sum_i\frac{\Delta_{0,i}}2Z_i}\\
&\rev{+\sum_i\frac{\Omega_{d,i}(t)}4}(\cos\phi_iX_i\rev{+}\sin\phi_iY_i)\\
&\rev{+\sum_{i<j}}\frac{h_{ij}}2\bigl[\cos(\rev{\delta_{ij}}t)(X_iX_j+Y_iY_j)\\
&\hspace{4em}+\sin(\rev{\delta_{ij}}t)(X_iY_j-Y_iX_j)\bigr],
\end{aligned}
\label{eq:full-drive}
\end{equation}

\begin{revision}
where $\Delta_{0,i}=f_{0,i}-\omega_{d,i}$ and $\delta_{ij}=\omega_{d,i}-\omega_{d,j}$. The exchange retains the phases at the carrier-frequency differences and has coefficient $h_{ij}/2$, as in Eq.~\eqref{eq:coupling-rwa}. With the laboratory drive prefactor $1/2$ in Eq.~\eqref{eq:Hd}, the RWA drive coefficient is $\Omega_{d,i}/4$ and the resonant Rabi frequency is $\Omega_{d,i}/2$.
\end{revision}

\begin{revision}
For a pulse of duration $T_{\rm code}$, we use Eq.~\eqref{eq:full-drive} with $\phi_i=0$ and $\Omega_{d,i}=2\Omega_i$, giving
\begin{equation}
\begin{aligned}
H_{\rm p}(\tau)&=\left.H_{\rm RF}^{\rm RWA}(\tau)\right|_{\phi_i=0,\,\Omega_{d,i}=2\Omega_i},\\
U(T_{\rm code})&=\mathcal T\exp\!\left[-i\int_0^{T_{\rm code}}H_{\rm p}(\tau)\,\mathrm d\tau\right].
\end{aligned}
\label{eq:pulse-propagator}
\end{equation}
Here $\Omega_i$ is the effective Rabi amplitude and $\mathcal T$ denotes time ordering. Within each pulse case, the same $h_{ij}$ enters the frequency approximation in Eq.~\eqref{eq:legacy-self-consistent} and the exchange term in Eq.~\eqref{eq:full-drive}. The diagonal uses the bare $f_{0,i}$, and the coupling shifts arise from the explicit exchange dynamics. The resulting propagator lets us evaluate how errors in the drive frequency and amplitude affect gate performance.
\end{revision}

\paragraph{\rev{Numerical parameters.}}

\begin{revision}
We generate the synthetic calibration datasets by drawing flux phases independently from $\mathcal N(0,0.25^2)$ with fixed $B_i=7$, $C_i=0.22$, and $d_i=0.35$. We solve Eq.~\eqref{eq:legacy-self-consistent} by Newton iteration with damping $0.7$, at most 50 updates, and a successive-iterate tolerance of $10^{-10}$. For the initial estimate, we replace $f_i$ by $f_{0,i}$ in the denominator and set terms with exactly zero denominators to zero. This stopping rule does not separately certify a unique branch or convergence near poles.
\end{revision}

\begin{revision}
The sparse and moderate coupling matrices in the sixteen-qubit flux study have 24 and 42 nonzero undirected pairs, drawn uniformly from $[0,0.02]$ and copied symmetrically. Dense matrices average a full uniform matrix with its transpose and set the diagonal to zero. The four-qubit coefficients are specified in Appendix~\ref{subsec:flux-support-check}. For the pulse study, the segmented chain has adjacent couplings drawn uniformly from $[0,0.03]$. Removing links $(2,3)$ and $(5,6)$ leaves five nonzero pairs.
\end{revision}

\begin{revision}
For each pulse sample, we add a carrier error and an amplitude error to the nominal controls, giving $\omega_{d,i}=f_{0,i}+\epsilon_i^{(d)}$ and $\Omega_i=\Omega_i^{(0)}+\epsilon_i^{(A)}$. Here $\Omega_i^{(0)}\sim\mathcal N(0.07,(0.02/6)^2)$, $\epsilon_i^{(d)}\sim\mathcal N(0,0.02^2)$, and $\epsilon_i^{(A)}\sim\mathcal N(0,0.005^2)$. Phases and added qubit-frequency noise are zero. We use the propagator in Eq.~\eqref{eq:pulse-propagator} with $T_{\rm code}=120$ in the numerical time coordinate and coefficients in its inverse units. Expressing the coefficient values in cyclic GHz would give an elapsed time of $120/(2\pi)$ ns. We integrate the time-dependent dynamics using DOP853 with relative and absolute tolerances of $10^{-9}$ and $10^{-11}$, respectively, and a carrier-phase step constraint. We retain all output excitation sectors and factorize disconnected components exactly.
\end{revision}

\paragraph{\rev{Performance averaged over four probe states.}}
To quantitatively evaluate gate performance under \rev{sampled} controls, we compute \rev{the mean output fidelity $\widetilde F_i$ over four probe states},
\begin{equation}
\rev{\widetilde F_i}=\frac14\sum_{|\psi\rangle\in\mathcal B}\mathcal F(\rho_i,\sigma_i),
\label{eq:four-probe}
\end{equation}
where $\mathcal{B} = \{ |0\rangle, |1\rangle, |+\rangle, |+i\rangle \}$ is a standard set of probe states. Here, $\rho_i$ is the reduced density matrix of qubit $i$ obtained by tracing out all other qubits after applying $U_{\text{real}}$, and $\sigma_i$ is the ideal output produced by applying $U^{(i)}_{\text{ideal}}$ to the same input state $|\psi\rangle$. The fidelity function $\mathcal{F}(\rho, \sigma)$ is defined as
\begin{equation}
\mathcal F(\rho,\sigma)=\left(\operatorname{Tr}\sqrt{\sqrt\rho\sigma\sqrt\rho}\right)^2.
\end{equation}
\rev{Here $U_{\rm real}=U$ from Eq.~\eqref{eq:pulse-propagator}, and $|+i\rangle=(|0\rangle+i|1\rangle)/\sqrt2$. For each target and probe all spectators start in $|0\rangle$, while the real propagator drives all qubits. The reference is sample dependent,}
\begin{equation}
\rev{U^{(i)}_{\rm ideal}=\exp\!\left[-iT_{\rm code}\left(\frac{f_i-f_{0,i}}2Z+\frac{\Omega_i^{(0)}}2X\right)\right].}
\label{eq:pulse-nominal-target}
\end{equation}
\rev{Equation~\eqref{eq:pulse-nominal-target} defines the nominal target from the scalar shift $f_i-f_{0,i}$ and nominal amplitude in the same rotating frame as $U$. The frequency $f_i$ enters this target and the frequency observable, while the bare $f_{0,i}$ enters the dynamical diagonal. The four equally weighted input states define a performance score for dependency screening. Haar fidelities relative to this target are evaluated separately in Sec.~\ref{sec:graph-colored-optimization}.}

\subsection{\rev{Information estimation and reproducibility}}
\label{subsec:information-estimation}
For continuous random variables $X$ and $Y$ taking values in domains $\mathcal X$ and $\mathcal Y$, mutual information is \rev{defined} as
\begin{equation}
I(X;Y)=\int_{\mathcal X}\int_{\mathcal Y}p(x,y)\,\rev{\log_2}\!\frac{p(x,y)}{p(x)p(y)}\,\mathrm dx\,\mathrm dy,
\label{eq:MI_cont}
\end{equation}
where $p(x,y)$ denotes the joint probability density and $p(x)$, $p(y)$ are the corresponding marginal densities. MI is nonnegative and quantifies statistical dependence between random variables, with $I(X;Y)=0$ indicating the absence of shared information. Given an additional continuous variable $Z$, the CMI is defined as
\begin{multline}
I(X;Y\mid Z)=\int_{\mathcal X}\int_{\mathcal Y}\int_{\mathcal Z}p(x,y,z)\\
\times\rev{\log_2}\!\frac{p(x,y\mid z)}{p(x\mid z)p(y\mid z)}\,\mathrm dx\,\mathrm dy\,\mathrm dz,
\label{eq:CMI_cont}
\end{multline}
which quantifies the remaining statistical dependence between $X$ and $Y$ after conditioning on $Z$.

In our data-driven setting, all variables are continuous, and the probability densities entering MI and CMI cannot be evaluated analytically. We therefore estimate these quantities directly from samples using a $k$-nearest-neighbor approach \cite{kraskov2004estimating,gao2017demystifying,lord2018geometric}. \rev{We use the MI and CMI estimators of Refs.~\cite{kraskov2004estimating,frenzel2007partial} as implemented in NPEET 1.0.1~\cite{NPEETSoftware}. The reproduction package includes the wheel built from commit \texttt{8b0d948}. We use logarithms to base two (bits) and retain signed estimates. A deterministic flux response can give a singular joint distribution, in which case the finite estimates depend on sample size and estimator resolution.}

\begin{revision}

The reference analyses use the following neighbor counts.
\begin{center}
\small
\begin{tabular}{@{}lcc@{}}
\toprule
Calculation & $k_{\rm MI}$ & $k_{\rm CMI}$\\
\midrule
Edge screening (Algorithm~\ref{alg:pcmi}) & \FluxScreenMIK & \FluxScreenCMIK\\
Marginal MI for flux-edge display & \FluxFigureTwoDisplayMIK & ---\\
Flux-pair score $M_{ij}$ (Eq.~\eqref{eq:M_ij}) & --- & \FluxPairReferenceCMIK\\
Pulse heatmap score $S_{ij}$ (Eq.~\eqref{eq:pulse-mi}) & \UnifiedPulseMIK & ---\\
\bottomrule
\end{tabular}
\end{center}

For flux-to-frequency screening, each CMI test evaluates a candidate edge $\Phi_i\to f_j$ given other frequencies in the current graph. The pair score $M_{ij}$ evaluates dependence between two fluxes, with one endpoint frequency in each conditioning term. Each calculation of $M_{ij}$ uses the same $k_{\rm CMI}$ in both terms. Appendix~\ref{app:flux-robustness} lists the settings varied in the sensitivity comparisons.

The flux screen uses a zero-bit cutoff at both stages. The marginal MI weights for display in Figs.~\ref{fig:four-qubit-flux-frequency} and \ref{fig:coupling-density-scalability} are estimated separately after screening. Figure~\ref{fig:four-qubit-flux-frequency}(b,d) shows retained edges with weights above $0.010$ bit. Figure~\ref{fig:coupling-density-scalability}(b,e,h) uses a common display cutoff of $0$ bit and shows edges with positive weights. The panels projected onto the qubit layout omit dependencies within each qubit.

In the pulse graphs in Fig.~\ref{fig:pulse-level-causal-structure}, the screen uses cutoffs of $0$, $0.006$, $0.003$, and $0.025$ bits for $\Phi\to f$, $f\to\omega_d$, $\Omega\to\widetilde F$, and $\omega_d\to\widetilde F$, respectively. We checked the inferred links between qubits against the connected components of the physical coupling graph. For the flux and pulse screens, we traverse pairs in sorted order, delete edges immediately, and stop after a conditioning order with no deletions. The maximum conditioning-set size is two. Input scales and negative estimates are retained. The cutoffs are numerical screening parameters without statistical significance calibration.
\end{revision}

\begin{revision}

\subsection{Graph-guided calibration protocol}
\label{sec:graph-calibration-methods}
To follow the effects of a control adjustment through the calibration stack, we use Eq.~\eqref{eq:graph-task-reach} to identify the performance targets reachable from each task in Fig.~\ref{fig:pulse-level-causal-structure}(b--d). We then evaluate the response to each trial setting using the pulse model and parameters of Sec.~\ref{subsec:model_data}.

At each working point, we keep the nominal target operation and the initial carrier frame fixed throughout calibration. For trial carriers $\boldsymbol\nu$, we compute the propagator $U_{\boldsymbol\nu}$ using Eq.~\eqref{eq:pulse-propagator} and transform it to the frame of the initial carriers $\boldsymbol\nu^{(0)}$ before evaluating the four-probe score,
\begin{equation}
 U_{\rm ref}=\exp\!\left[-\frac{iT_{\rm code}}{2}
              \sum_i(\nu_i-\nu_i^{(0)})Z_i\right]U_{\boldsymbol\nu}.
 \label{eq:graph-calibration-frame}
\end{equation}
At the initial controls, the frame transformation is the identity, so the score agrees with the characterization protocol.

To test the recheck lists, we probe 16 working points. For each qubit, the local task changes amplitude, carrier, and flux phase by $(0.005,0.002,0.005)$ or its negative, giving $16\times8\times2=256$ adjustment events per model. A target is affected when its absolute score change exceeds $10^{-3}$. Coverage is the fraction of events for which the list contains every affected target. The random baseline averages over all lists of the same size containing the adjusted qubit.

To test simultaneous adjustments, we use the first four working points and eight fixed sign vectors, with equal weight for each minimum coloring. We probe each batch from the same initial settings. A batch fails if the absolute difference between simultaneous and isolated score changes exceeds $10^{-3}$ on any adjusted qubit. We discard failed batches and repeat their tasks serially. The batch count includes these retries. Measurements used to detect and verify failures incur additional queries.

We check for missing dependencies at the first eight working points of the recheck test. For each qubit, we probe four adjustments, varying the amplitude alone, the carrier alone, the flux at fixed carrier, or all three controls together. We add a target to the corresponding list if any training probe changes its score by more than $10^{-3}$. One baseline and two probes for each adjustment on each qubit require $8(1+8\times2\times4)=520$ vector queries per model. We fix these lists before testing at 16 independently sampled working points. Recheck validation uses all 16 points and scheduling uses the first four. Gradient estimation uses the audit additions for the complete local task.

The optimization test uses eight independently sampled working points per model, shared by all methods. Each run starts from the imperfect controls at $z=0$. The vector $z$ in Eq.~\eqref{eq:graph-colored-difference} contains three corrections per qubit, ordered as eight amplitudes, eight carriers, and eight flux phases. Each coordinate lies in $[-1,1]$, with correction bounds $\pm0.015$, $\pm0.006$, and $\pm0.015$, respectively, in the numerical units of the pulse model. Forward differences use a step of $10^{-4}$ in normalized coordinates, reversed at the boundary. L-BFGS-B uses $\mathrm{ftol}=10^{-11}$, $\mathrm{gtol}=10^{-6}$, and at most 12 line search trials per iteration.

A vector query evaluates all eight four-probe scores in Eq.~\eqref{eq:four-probe} at one fixed setting of $z$. For an experimental implementation, one query would comprise the input preparations and measurement repetitions required to estimate these scores at fixed pulse controls. The required shots and acquisition time depend on the measurement protocol. The 256-query budget includes initial evaluations, derivative probes, line searches, repeated settings, and probes in any incomplete gradient evaluation at the budget limit. We retain the setting with the highest queried mean score. When a gain is reached at all eight working points, we report the mean number of queries to first reach it. Final four-probe scores and Haar fidelities for the same targets are evaluated separately from the search budget. Repeating the endpoint integrations with tolerances $10^{-11}/10^{-13}$ and half the maximum step checks their numerical accuracy. All working points use the three fixed coupling matrices. The simulations omit measurement noise, leakage, and decoherence.

\end{revision}
\begin{revision}

\subsection{Fixed-target pulse protocol and fidelity}
\label{subsec:fixed-gate-methods}

To calibrate a fixed target gate, we use the bare frequency response in Eq.~\eqref{eq:flux_freq} and the coupling matrices of the pulse study. We express frequencies and effective Rabi amplitudes in cyclic GHz and time in ns. The resulting propagator is $\mathcal T\exp[-i2\pi\int K_{\rm RF}(t)\,\mathrm dt]$, where $K_{\rm RF}$ is Eq.~\eqref{eq:full-drive} expressed in cyclic frequency units, with $\Omega_{d,i}=2\Omega_i$ and zero drive phases. For trial carriers $\nu_i$ and $\nu_j$ in GHz, the phase in the exchange terms is $2\pi(\nu_i-\nu_j)t$ with $t$ in ns.

We assign the frequency ladder in ascending order or by the permutation $(4,6,0,2,1,3,7,5)$ of qubit indices. The initial amplitude and carrier errors for the two plans come from samples drawn from the distributions of the pulse study. Each plan uses the same errors at each qubit across coupling models. The errors remain fixed during calibration.

Let $\nu_i$ be a trial carrier and $\nu_i^{\rm ref}=f_{0,i}$ the fixed reference frequency for qubit $i$. The propagator is transformed to this reference frame before calculating the fidelity,
\begin{equation}
U_{\rm ref}(T)=\exp\!\left[-i\pi T\sum_i(\nu_i-\nu_i^{\rm ref})Z_i\right]U_{\boldsymbol\nu}(T).
\label{eq:fixed-gate-frame}
\end{equation}
The initial state is $\rho$ on qubit $i$ and $|0\rangle\langle0|$ on each spectator qubit. Evolution with $U_{\rm ref}$ followed by a partial trace over the spectators defines the reduced channel $\mathcal E_i(\rho)$. Its fidelity relative to the target gate is
\begin{equation}
F_i^{\rm H}=\int\mathrm d\psi\,
\langle\psi|V^\dagger\mathcal E_i(|\psi\rangle\langle\psi|)V|\psi\rangle,
\label{eq:fixed-gate-haar}
\end{equation}
with normalized Haar measure and fixed $V=\exp(-i\pi X/4)$. The channel is reconstructed from the propagated input states while retaining every output excitation sector. The optimization uses the applied initial carriers and returned fidelity scores. Bare frequencies and coupling coefficients enter the simulated dynamics.

Each query returns the eight channel fidelities. When calibrating the carriers alone, we make three sweeps over the eight carriers after the initial query. Each sweep tests four offsets $\{\pm s,\pm s/2\}$ per carrier, with $s=0.04,0.01,0.0025$~GHz in successive sweeps and bounds $\pm0.05$~GHz around the initial carrier. This gives $1+3\times8\times4=97$ queries per plan.

Joint calibration uses one amplitude correction and one carrier correction per qubit, giving 16 normalized coordinates in $[-1,1]^{16}$. The correction bounds are $\pm0.02$~GHz for amplitudes and $\pm0.08$~GHz for carriers. L-BFGS-B minimizes $1-\frac18\sum_iF_i^{\rm H}$ with difference step $10^{-4}$, tolerances $10^{-13}$ and $10^{-7}$, and a budget of 256 queries per plan. After early termination, the optimizer restarts from the queried setting with the lowest loss until the budget is exhausted.

For the comparison using graph coloring, each amplitude or carrier coordinate of qubit $i$ inherits row $i$ of $B$ from Sec.~\ref{sec:graph-colored-optimization}. Removing the flux coordinates and discarding empty color classes leaves the groups for joint probes. We reconstruct derivatives of the eight Haar fidelities in Eq.~\eqref{eq:fixed-gate-haar} using Eq.~\eqref{eq:graph-colored-difference}. The flux biases remain fixed. Both methods use the bounds, difference step, stopping criteria, and budget specified above.

Propagation uses DOP853 with relative/absolute tolerances $10^{-9}/10^{-11}$, maximum step $0.1$~ns, and an additional carrier-phase step constraint. We verified the best setting for each plan in Table~\ref{tab:fixed-gate} by repeating the integration at $10^{-11}/10^{-13}$ tolerances and a $0.025$~ns maximum step. The fidelities changed by at most $3.4\times10^{-16}$. These two verification calls are counted separately from the optimization queries.

\end{revision}

\begin{acknowledgments}
This work was supported by Shanghai Municipal Science and Technology (Grant No.  25LZ2600200), National Natural Science Foundation of China (Grant No. 92365111), Beijing Natural Science Foundation (Grant No. Z220002), Quantum Science and Technology—National Science and Technology Major Project (Grant No. 2021ZD0302400), and National Key Research and Development Program of China (Grant No. 2025YFE0217200).
\end{acknowledgments}

\appendix

\begin{revision}
\section{Representative checks of the frequency model}
\label{app:flux-model-check}
To assess how the simulated frequencies affect the ranking of couplings, we compare the scalar approximation with exact diagonalization of $\operatorname{diag}(\mathbf f_0)+h$ in the single-excitation exchange sector. We perform the exact calculation with the phenomenological bare response and with the standard transmon response $7[\cos^2\Phi_i+0.35^2\sin^2\Phi_i]^{1/4}-0.22$. Both responses give the same zero-flux frequency, $7-0.22=6.78$ in the numerical coefficient units. We assign exact modes to qubits by maximizing total squared overlap. This assignment labels the modes even near avoided crossings, where a mode can have weight on several qubits. Within each of the four-qubit and sparse sixteen-qubit examples, we reuse the same coupling matrix and 20000 flux samples across the three calculations. We evaluate the scores with $k_{\rm CMI}=\FluxModelCheckCMIK$ and logarithms to base two without adding measurement noise.
\end{revision}

\begin{revision}
\begin{table}[htbp]
\revisioncolor

\small
\setlength{\tabcolsep}{4pt}
\caption{Comparison of the frequency models. Correlations use Eq.~\eqref{eq:M_ij}; the four-qubit case has six nonzero pairs, while the sparse case has 24 nonzero pairs out of 120.}
\label{tab:flux-model-check}
\begin{ruledtabular}
\begin{tabular}{lrrr}
 & Four qubits & \multicolumn{2}{c}{Sparse, 16 qubits}\\
Frequency model & $r_s^{\rm all}$ & $r_s^{\ne0}$ & $r_s^{\rm all}$\\
Scalar, Eq.~\eqref{eq:legacy-self-consistent} & \FluxModelCheckScalarFour & \FluxModelCheckScalarNNFourNonzero & \FluxModelCheckScalarNNFourAll\\
Exact, Eq.~\eqref{eq:flux_freq} & \FluxModelCheckExactBareFour & \FluxModelCheckExactBareNNFourNonzero & \FluxModelCheckExactBareNNFourAll\\
Exact, transmon response & \FluxModelCheckExactTransmonFour & \FluxModelCheckExactTransmonNNFourNonzero & \FluxModelCheckExactTransmonNNFourAll\\
\end{tabular}
\end{ruledtabular}
\end{table}
\end{revision}

\begin{revision}
All three frequency models recover the ordering of the six coupling strengths in the four-qubit example (Table~\ref{tab:flux-model-check}). In the sparse example the correlations vary with the frequency model and remain positive. The correlation over the 24 coupled pairs is consistently higher than over all 120 pairs.
\end{revision}

\begin{revision}

\section{Sensitivity of calibration decisions to dependency errors}
\label{app:graph-robustness}

An extra dependency can force two controls into separate probes, while a missing dependency can introduce error in the reconstructed gradient. To examine both effects in the segmented chain of Fig.~\ref{fig:graph-calibration}, we perturb the audited task--target support $B$ and reuse the eight operating points and 256-query budget.

Adding three cross-component entries gives $q_{FG}=\GCRobustAddQueries$. Of the six supports with these additions, $\GCRobustAddBetter$ attain a higher mean terminal score than individual differences. Deleting three audited entries between distinct qubits gives $q_{FG}=\GCRobustDeleteQueries$, with a mean terminal advantage for $\GCRobustDeleteBetter$ of six supports. Omitting $B_{01}$ alone gives a mean initial relative gradient error of $\GCRobustOmittedError\%$ against individual forward differences and a higher terminal score at $\GCRobustOmittedWins$ of eight points. The unperturbed audited support gives a higher terminal score at $\GCRobustAuditedWins$ points.

\end{revision}
\begin{revision}
\section{Robustness of flux dependency estimates}
\label{app:flux-robustness}

To assess how the flux-to-frequency dependencies in Figs.~\ref{fig:four-qubit-flux-frequency} and \ref{fig:coupling-density-scalability} depend on the sampling conditions, we use the same coupling matrices, bare response, and scalar frequency solver as in those figures. For each coupling matrix, we draw five independent flux datasets. The standard deviations therefore describe sampling variation for a fixed physical model.

\begin{figure*}[t]
 \revisioncolor
 \centering
 \includegraphics[width=\textwidth]{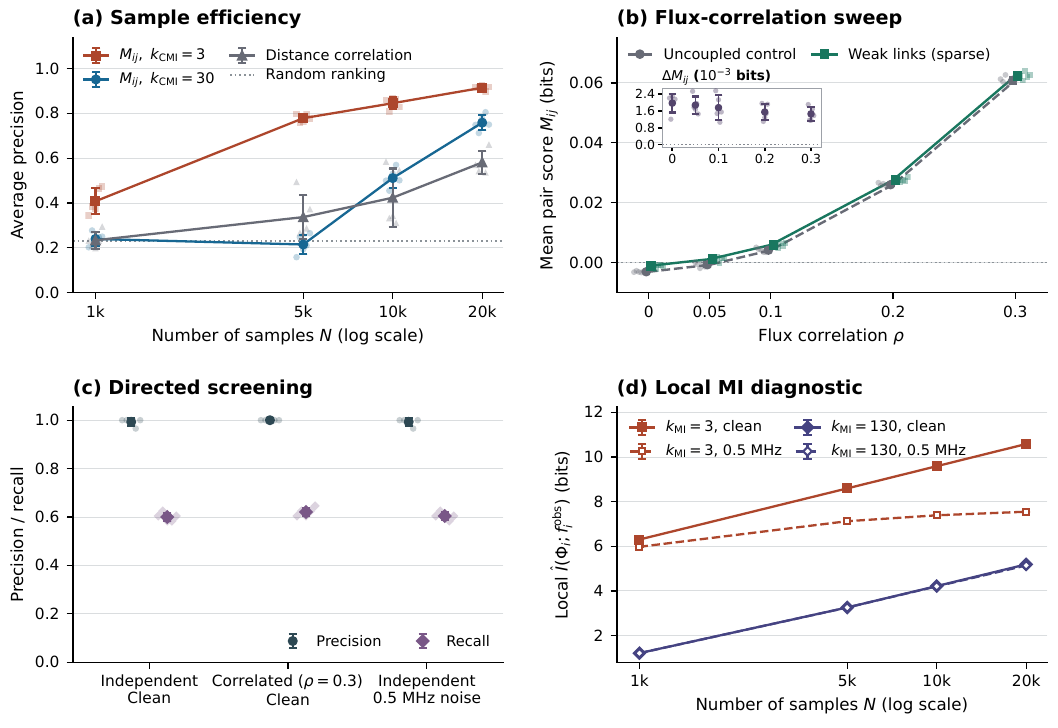}
 \caption{Sensitivity of flux dependency estimates in the fixed sparse sixteen-qubit example and its uncoupled control.
  (a) AP for the 24 directly coupled pairs among all 120 unordered pairs with independent fluxes and clean frequencies, for two values of $k_{\rm CMI}$ in the pair score and for a distance-correlation baseline.
  (b) Mean endpoint-conditioned score $M_{ij}$ at $N=20000$ for the eight weakest coupled pairs in the sparse case and the same pair indices at $h=0$. Each dataset contributes one mean per model and $\rho$. The inset shows the paired difference in Eq.~\eqref{eq:flux-robustness-delta}. Lines connect the evaluated settings. Points are offset slightly along the $\rho$ axis for visibility.
  (c) Precision and recall of Algorithm~\ref{alg:pcmi} relative to 48 directed links among 240 cross-qubit candidates at $N=20000$. The mean counts of retained links outside the direct-coupling support are $\FluxScreenIidFP$, $\FluxScreenCorrFP$, and $\FluxScreenNoisyFP$, respectively. Panels (b) and (c) use the reference pair-score and edge-screening settings in Sec.~\ref{subsec:information-estimation}.
  (d) Local MI under independent flux sampling at $h=0$, averaged first over the sixteen local links. The local MI estimates compare $k_{\rm MI}=3$ and $\FluxScreenMIK$. Both sample-count axes are logarithmic.
  Large markers and error bars are the mean and sample standard deviation across five datasets. Small markers in (a)--(c) show individual datasets.}
 \label{fig:flux-robustness}
\end{figure*}

\subsection{Reference coupling and ranking benchmarks}
\label{subsec:flux-support-check}

The four-qubit model uses $h_{01}=1$, $h_{02}=20$, $h_{03}=14$, $h_{12}=16$, $h_{13}=8$, and $h_{23}=18$, all in MHz. On the open $4\times4$ grid, sparse coupling links horizontal and vertical neighbors (24 pairs), moderate coupling adds diagonals (42 pairs), and dense coupling links all 120 pairs.

Against the simulated direct-coupling support $h_{ij}\ne0$, the directed screen recovers \FluxReferenceNNFourTP{} of 48 cross-qubit links under sparse coupling and \FluxReferenceNNEightTP{} of 84 under moderate coupling, with precisions \FluxReferenceNNFourPrecision{} and \FluxReferenceNNEightPrecision{}, respectively. In the dense case the screen retains \FluxReferenceDenseTP{} of the 240 direct links. The positive marginal-MI display filter in Fig.~\ref{fig:coupling-density-scalability}(b,e,h) leaves \FluxReferenceNNFourDisplayed{}, \FluxReferenceNNEightDisplayed{}, and \FluxReferenceDenseDisplayed{} cross-qubit links, respectively.

We evaluate strength ranking with Spearman's $r_s$, the Pearson correlation of the ranks. In the three sixteen-qubit scatter plots of Fig.~\ref{fig:coupling-density-scalability}, $r_s$ among coupled pairs is $\FluxReferenceNNFourRho$, $\FluxReferenceNNEightRho$, and $\FluxReferenceDenseRho$, respectively. Including uncoupled pairs yields $\FluxReferenceNNFourAllRho$, $\FluxReferenceNNEightAllRho$, and $\FluxReferenceDenseAllRho$. Table~\ref{tab:flux-reproduction} summarizes both metrics across the five datasets.

\begin{table}[t]
 \revisioncolor
 \caption{Flux-pair rank correlations across five independent flux datasets per fixed coupling matrix (mean $\pm$ sample standard deviation). All rows use Eq.~\eqref{eq:M_ij}, $k_{\rm CMI}=\FluxPairReferenceCMIK$, base two, and clean responses, as in the scatter plots in Figs.~\ref{fig:four-qubit-flux-frequency} and \ref{fig:coupling-density-scalability}.}
 \label{tab:flux-reproduction}
 \small
 \setlength{\tabcolsep}{4pt}
 \begin{ruledtabular}
  \begin{tabular}{lrrrr}
   Case & Samples & Pairs${}^{a}$ & $r_s^{\ne0}$ & $r_s^{\rm all}$\\
   Four qubits & \FluxReferenceFourN & 6 & $\FluxFigureTwoRhoRepeat$ & $\FluxFigureTwoAllRhoRepeat$\\
   Sparse & \FluxReferenceNNFourN & 24 & $\FluxFigureThreeNNFourRhoRepeat$ & $\FluxFigureThreeNNFourAllRhoRepeat$\\
   Moderate & \FluxReferenceNNEightN & 42 & $\FluxFigureThreeNNEightRhoRepeat$ & $\FluxFigureThreeNNEightAllRhoRepeat$\\
   Dense & \FluxReferenceDenseN & 120 & $\FluxFigureThreeDenseRhoRepeat$ & $\FluxFigureThreeDenseAllRhoRepeat$\\
  \end{tabular}
 \end{ruledtabular}
 \footnotesize ${}^{a}$Number of nonzero undirected coupling pairs. All-pair counts are 6 for four qubits and 120 for sixteen qubits.
\end{table}

The sparse and moderate cases also allow us to test how well $M_{ij}$ distinguishes coupled from uncoupled pairs. For each unordered qubit pair $i<j$, we define the distance-correlation baseline as
\begin{equation}
 D_{ij}=\tfrac12\big[\operatorname{dCor}(\Phi_i,f_j)+\operatorname{dCor}(\Phi_j,f_i)\big],
 \label{eq:flux-pair-distance-correlation}
\end{equation}
where $\operatorname{dCor}$ denotes the sample distance correlation~\cite{Szekely2007DistanceCorrelation}. Each term pairs one qubit's flux with the other qubit's frequency. On each reference dataset we rank all 120 pairs by $D_{ij}$ and separately by $M_{ij}$, using $k_{\rm CMI}=\FluxSupportBenchmarkCMIK$ for $M_{ij}$ as in the scatter plots. Taking nonzero couplings as positives, average precision (AP) for $M_{ij}$ and distance correlation is \FluxReferenceNNFourAP{} and \FluxReferenceNNFourDcorAP{} in the sparse case and \FluxReferenceNNEightAP{} and \FluxReferenceNNEightDcorAP{} in the moderate case, respectively. In a fixed random subset of 5000 observations per case, at the same $k_{\rm CMI}$, AP for $M_{ij}$ drops to \FluxReferenceNNFourSubsetAP{} and \FluxReferenceNNEightSubsetAP{}, respectively. The corresponding coupled-pair $r_s$ values are $\FluxReferenceNNFourSubsetRho$ and $\FluxReferenceNNEightSubsetRho$.

\begin{figure*}[!t]
 \revisioncolor
 \centering
 \includegraphics[width=.90\textwidth]{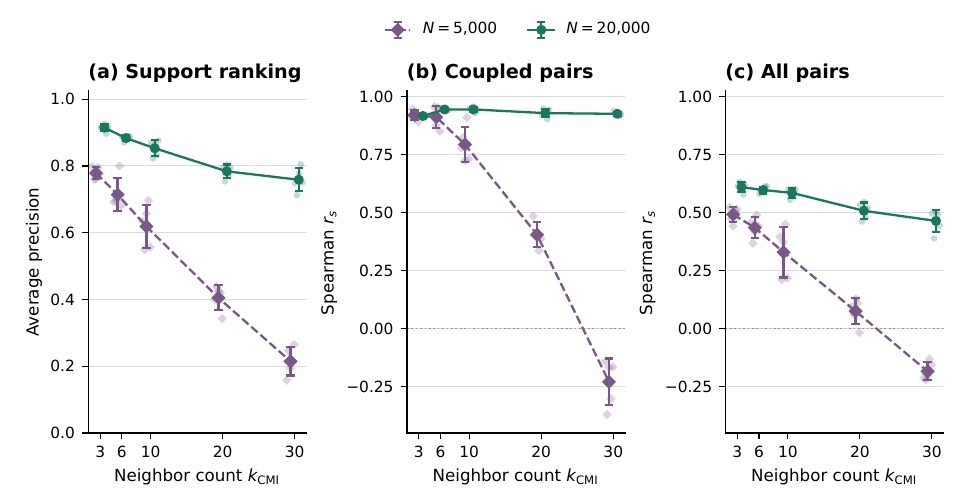}
 \caption{Sensitivity of sparse-case pair ranking to the neighbor count in Eq.~\eqref{eq:M_ij}. At $N=5000$ and $20000$, nested prefixes of each of five datasets supply independent fluxes and noiseless frequencies. The same rows are used for each tested $k_{\rm CMI}$. (a) AP for ranking the 24 coupled pairs among all 120 unordered pairs. (b,c) Spearman's $r_s$ between $M_{ij}$ and $|h_{ij}|$ for the 24 coupled pairs and for all 120 pairs, respectively. Small markers show individual datasets. Large markers and bars show their mean and sample standard deviation. Markers are offset horizontally for clarity.}
 \label{fig:flux-sparse-k-scan}
 \par\medskip
 \includegraphics[width=.90\textwidth]{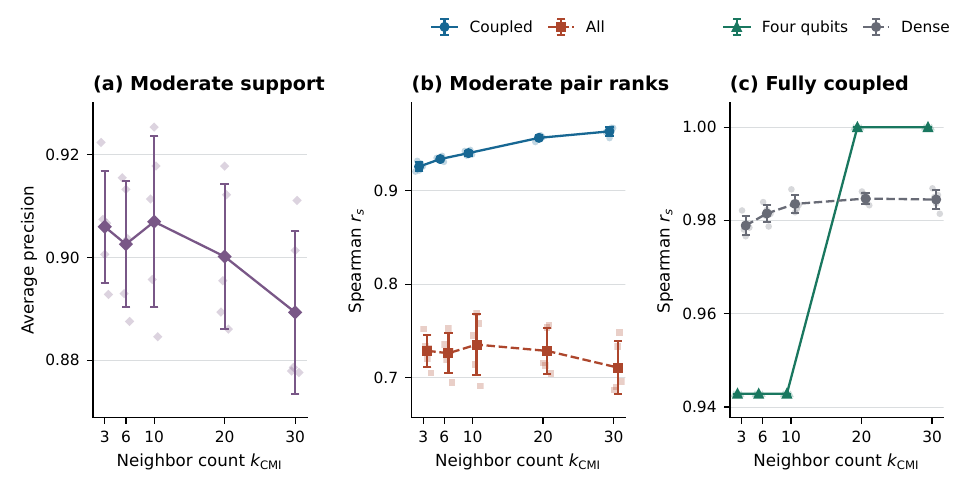}
 \caption{Sensitivity of pair ranking to the neighbor count in Eq.~\eqref{eq:M_ij} in the four-qubit, moderate, and dense cases. Each of five independent-flux datasets per case uses clean frequencies and the same rows for each tested $k_{\rm CMI}$. The sample counts are $N=20000$ for four qubits and $N=40000$ for both sixteen-qubit cases. (a) AP for the 42 coupled pairs among all 120 pairs in the moderate case. (b) Spearman's $r_s$ between $M_{ij}$ and $|h_{ij}|$ for coupled pairs and for all pairs in the moderate case. (c) All-pair $r_s$ for the four-qubit and dense cases, with six and 120 coupled pairs, respectively. Vertical scales differ by panel. Small markers show individual datasets. Large markers and bars show their mean and sample standard deviation. Markers are offset horizontally for clarity.}
 \label{fig:flux-other-k-scan}
\end{figure*}

\subsection{Sample size and estimator neighbor count}

For sparse coupling, the sample-size sweep takes the first $N$ rows of each 20000-row dataset for $N=1000$, $5000$, $10000$, and $20000$. Figure~\ref{fig:flux-robustness}(a) compares $M_{ij}$ at two $k_{\rm CMI}$ settings and distance correlation on the same rows. At $k_{\rm CMI}=30$, the average precision is $\FluxApFiveKThirty$ at $N=5000$, near the expected AP of $0.229$ for a uniformly random ranking of the 120 pairs. It rises to $\FluxApTwentyKThirty$ at $N=20000$. At $k_{\rm CMI}=3$, the corresponding values are $\FluxApFiveKThree$ and $\FluxApTwentyKThree$.

\begin{figure*}[!t]
 \revisioncolor
 \centering
 \includegraphics[width=\textwidth]{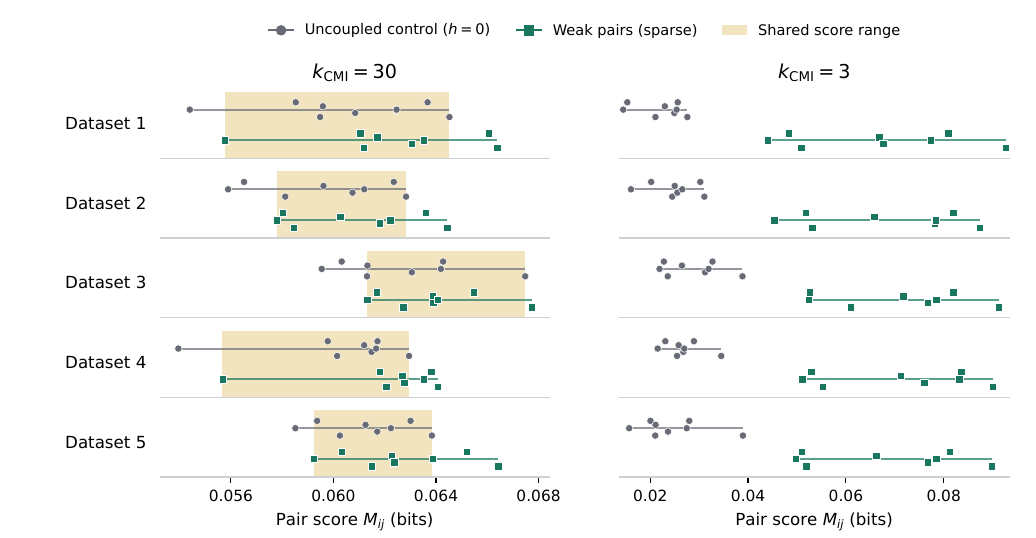}
 \caption{Score ranges at $\rho=0.30$ for the eight weakest coupled pairs in the sparse model and their matched pair indices in the uncoupled control. Both panels use the same five independent datasets with $N=20000$ and noiseless frequency responses. The two models use the same flux rows. Dots show individual $M_{ij}$ scores with vertical offsets. Lines span the observed ranges and shading marks their intersection. The horizontal scales differ between panels.}
 \label{fig:flux-matched-score-ranges}
\end{figure*}

In the sparse case, mean AP and mean all-pair $r_s$ decrease at each successive tested $k_{\rm CMI}$ for both sample counts [Fig.~\ref{fig:flux-sparse-k-scan}]. At $N=5000$, AP is $\FluxScanFiveTenAp$ at $k_{\rm CMI}=10$, and both mean rank correlations are negative at $k_{\rm CMI}=30$. At $N=20000$, the two highest mean correlations for coupled pairs occur at $k_{\rm CMI}=6$ ($\FluxScanTwentySixNonzero$) and $k_{\rm CMI}=10$ ($\FluxScanTwentyTenNonzero$). Thus the strongest observed ranking depends on the sample count and on whether the target is coupling support or ordering the strengths of coupled pairs.

Figure~\ref{fig:flux-other-k-scan} extends the scan to the four-qubit, moderate, and dense cases at their reference sample counts. In the four-qubit case, $k_{\rm CMI}=3$, $6$, and $10$ reverse the order of the two adjacent strengths at 16 and 18~MHz, giving $r_s=0.943$ in each dataset. Both $k_{\rm CMI}=20$ and $30$ recover the exact order of all six strengths in each dataset. For moderate coupling, the mean AP and all-pair $r_s$ peak at $k_{\rm CMI}=10$, where AP is $\FluxScanNNEightTenAp$ and is close to the value at $k_{\rm CMI}=3$. The mean $r_s$ among the 42 coupled pairs rises across the tested settings from $\FluxScanNNEightThreeNonzero$ at $k_{\rm CMI}=3$ to $\FluxScanNNEightThirtyNonzero$ at $k_{\rm CMI}=30$. The dense-case mean $r_s$ varies from $\FluxScanDenseMin$ to $\FluxScanDenseMax$ across the five settings.

\subsection{Correlated fluxes and weak couplings}

To examine how the ranking changes when the flux controls share a common fluctuation, we generate each flux row using independent standard normal variables $Z_i$ and $L$,
\begin{equation}
 \Phi_i(\rho)=0.25\left(\sqrt{1-\rho}\, Z_i+\sqrt{\rho}\,L\right).
 \label{eq:flux-robustness-input}
\end{equation}
This keeps the marginal flux variance fixed. We reuse the same $Z_i$ and $L$ in the five settings $\rho=0$, $0.05$, $0.10$, $0.20$, and $0.30$. The uncoupled control sets the entire matrix $h$ to zero and uses $f_i=f_{0,i}(\Phi_i)$. The score estimates retain their signs and use logarithms to base two.

Figure~\ref{fig:flux-robustness}(b) compares the eight weakest directly coupled pairs in the sparse case, denoted by $\mathcal W$, with the same pair indices in the uncoupled model. We use clean frequencies and the same flux rows in both models at each $\rho$. At $k_{\rm CMI}=\FluxPairReferenceCMIK$, the uncoupled mean over these pairs is $\FluxMatchedNullIid$~bit at $\rho=0$, $\FluxMatchedNullTenth$~bit at $\rho=0.10$, and $\FluxMatchedNullCorr$~bit at $\rho=0.30$. The negative values are finite-sample estimates.

For each dataset $r$, we compare the scores of the same pairs with and without coupling. The inset shows their mean paired difference,
\begin{equation}
 \Delta_r(\rho)=\frac{1}{8}\sum_{(i,j)\in\mathcal W}
   \left[M_{ij,r}^{\mathrm{sparse}}(\rho)-M_{ij,r}^{h=0}(\rho)\right].
 \label{eq:flux-robustness-delta}
\end{equation}
This contrast switches all couplings together and measures their joint effect on the scores. Across the five settings, the mean paired difference ranges from $\FluxMatchedDeltaMin$ to $\FluxMatchedDeltaMax$~bit. At $\rho=0.30$, it is $\FluxMatchedDeltaCorr$~bit, with a mean score of $\FluxWeakCorr$~bit for the sparse case. Figure~\ref{fig:flux-matched-score-ranges} compares the individual scores for $k_{\rm CMI}=\FluxPairReferenceCMIK$ and $\FluxPairComparisonCMIK$ at $\rho=0.30$ on the same five datasets. The ranges overlap in \FluxMatchedOverlapCorr{} and \FluxMatchedOverlapCorrComparison{} of the five datasets, respectively. The mean paired difference at $k_{\rm CMI}=\FluxPairComparisonCMIK$ is $\FluxMatchedDeltaCorrComparison$~bit. For the reference neighbor count, the uncoupled mean across all 120 pairs is $\FluxNullIid$~bit at $\rho=0$ and $\FluxNullCorr$~bit at $\rho=0.30$. The AP for the sparse case changes from $\FluxApTwentyKThirty$ at $\rho=0$ to $\FluxApCorr$ at $\rho=0.30$.

In the uncoupled model, the chain rule gives $I(\Phi_i;\Phi_j\mid f_i)=I(\Phi_i;\Phi_j)-I(f_i;\Phi_j)$, since $f_i$ depends only on $\Phi_i$. The even bare response leaves the sign of $\Phi_i$ unresolved. At the reference neighbor count, the correlated-flux background limits the separation achievable with a single score cutoff, as seen in the overlapping ranges at $\rho=0.30$. The comparison at $k_{\rm CMI}=\FluxPairComparisonCMIK$ shows that the size of this effect depends on the estimator setting.

\subsection{Observation noise and directed screening}

For the observation-noise test in Table~\ref{tab:flux-noisy-ranking}, we use $f_i^{\rm obs}=f_i+\sigma_f\epsilon_i$ in both conditioning terms of Eq.~\eqref{eq:M_ij}. The $\epsilon_i$ are independent standard normal draws independent of the fluxes, and $\sigma_f=0.5$~MHz. The clean and noisy runs use the same 20000 independent-flux rows per dataset and the same three ranking metrics as in Fig.~\ref{fig:flux-sparse-k-scan}. At both noise levels, $k_{\rm CMI}=3$ gives higher AP and higher all-pair $r_s$. The coupled-only $r_s$ is slightly higher for $k_{\rm CMI}=30$. The largest absolute mean paired change across the three metrics and both values of $k_{\rm CMI}$ is $\FluxNoiseMaxShift$.

\begin{table}[!t]
 \revisioncolor
 \caption{Paired noise test in the fixed sparse model ($N=20000$, independent fluxes). Entries give the mean and sample standard deviation across five datasets. $r_s^{\ne 0}$ uses the 24 coupled pairs and $r_s^{\rm all}$ uses all 120 pairs. $\Delta$ is the noisy-minus-clean difference computed within each dataset before rounding.}
 \label{tab:flux-noisy-ranking}
 \small
 \setlength{\tabcolsep}{3.5pt}
 \begin{ruledtabular}
  \begin{tabular}{@{}lrrr@{}}
   Metric & Clean & 0.5 MHz & $\Delta$\\
   \multicolumn{4}{@{}l}{$k_{\rm CMI}=3$}\\
   AP & $\FluxNoiseThreeCleanAp$ & $\FluxNoiseThreeNoisyAp$ & $\FluxNoiseThreeDeltaAp$\\
   $r_s^{\ne 0}$ & $\FluxNoiseThreeCleanNonzero$ & $\FluxNoiseThreeNoisyNonzero$ & $\FluxNoiseThreeDeltaNonzero$\\
   $r_s^{\rm all}$ & $\FluxNoiseThreeCleanAll$ & $\FluxNoiseThreeNoisyAll$ & $\FluxNoiseThreeDeltaAll$\\
   \multicolumn{4}{@{}l}{$k_{\rm CMI}=30$}\\
   AP & $\FluxNoiseThirtyCleanAp$ & $\FluxNoiseThirtyNoisyAp$ & $\FluxNoiseThirtyDeltaAp$\\
   $r_s^{\ne 0}$ & $\FluxNoiseThirtyCleanNonzero$ & $\FluxNoiseThirtyNoisyNonzero$ & $\FluxNoiseThirtyDeltaNonzero$\\
   $r_s^{\rm all}$ & $\FluxNoiseThirtyCleanAll$ & $\FluxNoiseThirtyNoisyAll$ & $\FluxNoiseThirtyDeltaAll$\\
  \end{tabular}
 \end{ruledtabular}
\end{table}

Figure~\ref{fig:flux-robustness}(c) evaluates the edges retained by Algorithm~\ref{alg:pcmi} before the display filter, with cross-qubit links scored against $h_{ij}\ne0$. Under independent controls, precision and recall are $\FluxScreenIidP$ and $\FluxScreenIidR$ for the clean observations and $\FluxScreenNoisyP$ and $\FluxScreenNoisyR$ with observation noise. At $\rho=0.3$, they are $\FluxScreenCorrP$ and $\FluxScreenCorrR$, respectively. The initial marginal MI step removes an average of $\FluxScreenIidMarginalDrops$ cross-qubit candidates in the independent, clean case and $\FluxScreenCorrMarginalDrops$ at $\rho=0.3$. The remaining deletions use the conditional tests in Algorithm~\ref{alg:pcmi}.

\subsection{Local mutual information}

With zero couplings, the clean response $f_{0,i}(\Phi_i)$ is a deterministic, nonconstant function of a continuous control. This response yields a singular joint distribution and infinite population MI. The finite-sample estimates in Fig.~\ref{fig:flux-robustness}(d) depend on both $N$ and $k_{\rm MI}$. At $k_{\rm MI}=\FluxScreenMIK$, the clean estimate rises from $\FluxSelfMIOneCleanKOneThirty$~bits at $N=1000$ to $\FluxSelfMITwentyCleanKOneThirty$~bits at $N=20000$, and the noisy estimate rises from $\FluxSelfMIOneNoisyKOneThirty$ to $\FluxSelfMITwentyNoisyKOneThirty$~bits. With nonzero independent Gaussian noise, this bounded local response gives finite population MI. The noisy estimates continue to rise over the tested range at both MI neighbor counts.

\end{revision}
\begin{revision}
\section{Orientation evidence from unshielded colliders}
\label{app:v-orientation}

Algorithm~\ref{alg:pcmi} directs each retained edge according to the calibration layer order. To check which directions the data support, we first estimate the joint skeleton using the adjacency search of PC-stable~\cite{colombo2014order} with conditioning sets of at most two variables. We then use the tested separating sets to identify unshielded colliders (v-structures), which provide evidence for the two arrows into the central node, $X\to Z\leftarrow Y$. Conditioning on $Z$ opens a path between $X$ and $Y$ through this collider.

\begin{table*}[t]
 \revisioncolor
 \caption{Collider evidence for the layer directions on edges retained by Algorithm~\ref{alg:pcmi}. Agree and Oppose count collider arrows on shared adjacencies according to their direction relative to the layer order. Unoriented counts shared adjacencies with no collider arrow. Absent counts screened edges missing from the joint skeleton. Counts include local edges even when the drawing omits them.}
 \label{tab:v-orientation-comparison}
 \begin{ruledtabular}
  \begin{tabular}{lrrrrr}
   & & \multicolumn{2}{c}{Collider direction} & & \\
   Case & Screened & Agree & Oppose & Unoriented & Absent\\
   \colrule
   \OrientationComparisonRows
  \end{tabular}
 \end{ruledtabular}
\end{table*}

For each dataset in Figs.~\ref{fig:four-qubit-flux-frequency}--\ref{fig:pulse-level-causal-structure}, we standardize the variables using all rows and start from a complete undirected graph, including within-layer pairs. At each conditioning order, we hold the neighborhoods fixed and test conditioning sets drawn from the neighbors of either endpoint. We use $k_{\rm MI}=k_{\rm CMI}=10$. An estimate at or below 0.02~bit meets the numerical separation criterion.

For an unshielded triple $X-Z-Y$, we test additional subsets of the endpoint neighborhoods in the retained skeleton. We propose $X\to Z\leftarrow Y$ if at least one tested set separates $X$ and $Y$ and all accepted sets exclude $Z$. Mixed membership of $Z$ makes the triple ambiguous. We retain consistent, acyclic collider arrows and compare them with the layer directions wherever the two graphs share an adjacency.

Of the flux collider arrows that agree with the layer order in Table~\ref{tab:v-orientation-comparison}, 3 of 6 in the moderate case and 9 of 18 in the dense case appear in Fig.~\ref{fig:coupling-density-scalability}(e,h), respectively. For example, $\Phi_7$ and $\Phi_{11}$ in the moderate case are independent by Eq.~\eqref{eq:independent-flux-design}. Their estimated MI is $0.00071$~bit, and their estimated CMI given $f_{11}$ is $0.189$~bit. Both flux--frequency adjacencies survive and all accepted separating sets, including the empty set, exclude $f_{11}$, yielding $\Phi_7\to f_{11}\leftarrow\Phi_{11}$. The four-qubit and sparse datasets yield no collider directions on screened adjacencies.

The dense pulse case yields eight flux-to-frequency collider arrows, all agreeing with the layer order. In the segmented chain the joint graph yields $\Omega_1\to\widetilde F_1\leftarrow\widetilde F_0$, with an endpoint CMI of $0.02008$~bit given $\widetilde F_1$. Only the amplitude-to-performance arrow is on the screened support, and it agrees with the layer order. The arrow between the two performance scores describes their statistical pattern in the joint graph. Both scores are readouts, and the simulation does not intervene on $\widetilde F_0$ to measure an effect on $\widetilde F_1$. The uncoupled pulse dataset yields no collider directions. For its eight triples $\omega_{d,i}-\widetilde F_i-\Omega_i$, both the endpoint MI and the CMI given $\widetilde F_i$ fall below the cutoff, making these triples ambiguous.

Overall, the joint analysis yields collider arrows on \OrientationFluxVAgree{} of \OrientationFluxScreened{} screened flux edges and \OrientationPulseVAgree{} of \OrientationPulseScreened{} screened pulse edges. Each arrow agrees with the layer order. For the remaining edges in Figs.~\ref{fig:four-qubit-flux-frequency}--\ref{fig:pulse-level-causal-structure}, the calibration sequence supplies the direction. The number of edges supported by colliders depends on the joint separation criterion. The collider check provides statistical evidence about individual directions. Finite sample size and the order-two limit restrict the separations we can detect. In the presence of deterministic relations or latent common causes, agreement on individual arrows is insufficient to identify the full causal graph.
\end{revision}

\bibliographystyle{apsrev4-1-titles}
\bibliography{ref}

\begin{thebibliography}{56}%
\makeatletter
\providecommand \@ifxundefined [1]{%
 \@ifx{#1\undefined}
}%
\providecommand \@ifnum [1]{%
 \ifnum #1\expandafter \@firstoftwo
 \else \expandafter \@secondoftwo
 \fi
}%
\providecommand \@ifx [1]{%
 \ifx #1\expandafter \@firstoftwo
 \else \expandafter \@secondoftwo
 \fi
}%
\providecommand \natexlab [1]{#1}%
\providecommand \enquote  [1]{``#1''}%
\providecommand \bibnamefont  [1]{#1}%
\providecommand \bibfnamefont [1]{#1}%
\providecommand \citenamefont [1]{#1}%
\providecommand \href@noop [0]{\@secondoftwo}%
\providecommand \href [0]{\begingroup \@sanitize@url \@href}%
\providecommand \@href[1]{\@@startlink{#1}\@@href}%
\providecommand \@@href[1]{\endgroup#1\@@endlink}%
\providecommand \@sanitize@url [0]{\catcode `\\12\catcode `\$12\catcode
  `\&12\catcode `\#12\catcode `\^12\catcode `\_12\catcode `\%12\relax}%
\providecommand \@@startlink[1]{}%
\providecommand \@@endlink[0]{}%
\providecommand \url  [0]{\begingroup\@sanitize@url \@url }%
\providecommand \@url [1]{\endgroup\@href {#1}{\urlprefix }}%
\providecommand \urlprefix  [0]{URL }%
\providecommand \Eprint [0]{\href }%
\providecommand \doibase [0]{http://doi.org/}%
\providecommand \selectlanguage [0]{\@gobble}%
\providecommand \bibinfo  [0]{\@secondoftwo}%
\providecommand \bibfield  [0]{\@secondoftwo}%
\providecommand \translation [1]{[#1]}%
\providecommand \BibitemOpen [0]{}%
\providecommand \bibitemStop [0]{}%
\providecommand \bibitemNoStop [0]{.\EOS\space}%
\providecommand \EOS [0]{\spacefactor3000\relax}%
\providecommand \BibitemShut  [1]{\csname bibitem#1\endcsname}%
\let\auto@bib@innerbib\@empty
\bibitem [{\citenamefont {{Google Quantum AI and
  Collaborators}}(2025)}]{aiquantum}%
  \BibitemOpen
  \bibfield  {author} {\bibinfo {author} {\bibnamefont {{Google Quantum AI and
  Collaborators}}},\ }\bibfield  {title} {\emph {\bibinfo {title} {Quantum
  error correction below the surface code threshold}},\ }\href {\doibase
  10.1038/s41586-024-08449-y} {\bibfield  {journal} {\bibinfo  {journal}
  {Nature}\ }\textbf {\bibinfo {volume} {638}},\ \bibinfo {pages} {920}
  (\bibinfo {year} {2025})}\BibitemShut {NoStop}%
\bibitem [{\citenamefont {Arute}\ \emph {et~al.}(2019)\citenamefont {Arute},
  \citenamefont {Arya}, \citenamefont {Babbush}, \citenamefont {Bacon},
  \citenamefont {Bardin}, \citenamefont {Barends}, \citenamefont {Biswas},
  \citenamefont {Boixo}, \citenamefont {Brandao}, \citenamefont {Buell} \emph
  {et~al.}}]{arute2019quantum}%
  \BibitemOpen
  \bibfield  {author} {\bibinfo {author} {\bibfnamefont {F.}~\bibnamefont
  {Arute}}, \bibinfo {author} {\bibfnamefont {K.}~\bibnamefont {Arya}},
  \bibinfo {author} {\bibfnamefont {R.}~\bibnamefont {Babbush}}, \bibinfo
  {author} {\bibfnamefont {D.}~\bibnamefont {Bacon}}, \bibinfo {author}
  {\bibfnamefont {J.~C.}\ \bibnamefont {Bardin}}, \bibinfo {author}
  {\bibfnamefont {R.}~\bibnamefont {Barends}}, \bibinfo {author} {\bibfnamefont
  {R.}~\bibnamefont {Biswas}}, \bibinfo {author} {\bibfnamefont
  {S.}~\bibnamefont {Boixo}}, \bibinfo {author} {\bibfnamefont {F.~G.}\
  \bibnamefont {Brandao}}, \bibinfo {author} {\bibfnamefont {D.~A.}\
  \bibnamefont {Buell}},  \emph {et~al.},\ }\bibfield  {title} {\emph {\bibinfo
  {title} {Quantum supremacy using a programmable superconducting processor}},\
  }\href {https://www.nature.com/articles/s41586-019-1666-5} {\bibfield
  {journal} {\bibinfo  {journal} {Nature}\ }\textbf {\bibinfo {volume} {574}},\
  \bibinfo {pages} {505} (\bibinfo {year} {2019})}\BibitemShut {NoStop}%
\bibitem [{\citenamefont {Wu}\ \emph {et~al.}(2021)\citenamefont {Wu},
  \citenamefont {Bao}, \citenamefont {Cao}, \citenamefont {Chen}, \citenamefont
  {Chen}, \citenamefont {Chen}, \citenamefont {Chung}, \citenamefont {Deng},
  \citenamefont {Du}, \citenamefont {Fan} \emph {et~al.}}]{wu2021strong}%
  \BibitemOpen
  \bibfield  {author} {\bibinfo {author} {\bibfnamefont {Y.}~\bibnamefont
  {Wu}}, \bibinfo {author} {\bibfnamefont {W.-S.}\ \bibnamefont {Bao}},
  \bibinfo {author} {\bibfnamefont {S.}~\bibnamefont {Cao}}, \bibinfo {author}
  {\bibfnamefont {F.}~\bibnamefont {Chen}}, \bibinfo {author} {\bibfnamefont
  {M.-C.}\ \bibnamefont {Chen}}, \bibinfo {author} {\bibfnamefont
  {X.}~\bibnamefont {Chen}}, \bibinfo {author} {\bibfnamefont {T.-H.}\
  \bibnamefont {Chung}}, \bibinfo {author} {\bibfnamefont {H.}~\bibnamefont
  {Deng}}, \bibinfo {author} {\bibfnamefont {Y.}~\bibnamefont {Du}}, \bibinfo
  {author} {\bibfnamefont {D.}~\bibnamefont {Fan}},  \emph {et~al.},\
  }\bibfield  {title} {\emph {\bibinfo {title} {Strong quantum computational
  advantage using a superconducting quantum processor}},\ }\href
  {https://journals.aps.org/prl/abstract/10.1103/PhysRevLett.127.180501}
  {\bibfield  {journal} {\bibinfo  {journal} {Physical Review Letters}\
  }\textbf {\bibinfo {volume} {127}},\ \bibinfo {pages} {180501} (\bibinfo
  {year} {2021})}\BibitemShut {NoStop}%
\bibitem [{\citenamefont {Xiang}\ \emph {et~al.}(2023)\citenamefont {Xiang},
  \citenamefont {Huang}, \citenamefont {Zhang}, \citenamefont {Liu},
  \citenamefont {Shi}, \citenamefont {Deng}, \citenamefont {Liu}, \citenamefont
  {Li}, \citenamefont {Liang}, \citenamefont {Mei} \emph
  {et~al.}}]{xiang2023simulating}%
  \BibitemOpen
  \bibfield  {author} {\bibinfo {author} {\bibfnamefont {Z.-C.}\ \bibnamefont
  {Xiang}}, \bibinfo {author} {\bibfnamefont {K.}~\bibnamefont {Huang}},
  \bibinfo {author} {\bibfnamefont {Y.-R.}\ \bibnamefont {Zhang}}, \bibinfo
  {author} {\bibfnamefont {T.}~\bibnamefont {Liu}}, \bibinfo {author}
  {\bibfnamefont {Y.-H.}\ \bibnamefont {Shi}}, \bibinfo {author} {\bibfnamefont
  {C.-L.}\ \bibnamefont {Deng}}, \bibinfo {author} {\bibfnamefont
  {T.}~\bibnamefont {Liu}}, \bibinfo {author} {\bibfnamefont {H.}~\bibnamefont
  {Li}}, \bibinfo {author} {\bibfnamefont {G.-H.}\ \bibnamefont {Liang}},
  \bibinfo {author} {\bibfnamefont {Z.-Y.}\ \bibnamefont {Mei}},  \emph
  {et~al.},\ }\bibfield  {title} {\emph {\bibinfo {title} {Simulating {Chern}
  insulators on a superconducting quantum processor}},\ }\href
  {https://www.nature.com/articles/s41467-023-41230-9} {\bibfield  {journal}
  {\bibinfo  {journal} {Nature Communications}\ }\textbf {\bibinfo {volume}
  {14}},\ \bibinfo {pages} {5433} (\bibinfo {year} {2023})}\BibitemShut
  {NoStop}%
\bibitem [{\citenamefont {Kandala}\ \emph {et~al.}(2017)\citenamefont
  {Kandala}, \citenamefont {Mezzacapo}, \citenamefont {Temme}, \citenamefont
  {Takita}, \citenamefont {Brink}, \citenamefont {Chow},\ and\ \citenamefont
  {Gambetta}}]{kandala2017hardware}%
  \BibitemOpen
  \bibfield  {author} {\bibinfo {author} {\bibfnamefont {A.}~\bibnamefont
  {Kandala}}, \bibinfo {author} {\bibfnamefont {A.}~\bibnamefont {Mezzacapo}},
  \bibinfo {author} {\bibfnamefont {K.}~\bibnamefont {Temme}}, \bibinfo
  {author} {\bibfnamefont {M.}~\bibnamefont {Takita}}, \bibinfo {author}
  {\bibfnamefont {M.}~\bibnamefont {Brink}}, \bibinfo {author} {\bibfnamefont
  {J.~M.}\ \bibnamefont {Chow}}, \ and\ \bibinfo {author} {\bibfnamefont
  {J.~M.}\ \bibnamefont {Gambetta}},\ }\bibfield  {title} {\emph {\bibinfo
  {title} {Hardware-efficient variational quantum eigensolver for small
  molecules and quantum magnets}},\ }\href
  {https://www.nature.com/articles/nature23879} {\bibfield  {journal} {\bibinfo
   {journal} {Nature}\ }\textbf {\bibinfo {volume} {549}},\ \bibinfo {pages}
  {242} (\bibinfo {year} {2017})}\BibitemShut {NoStop}%
\bibitem [{\citenamefont {Kelly}\ \emph {et~al.}(2015)\citenamefont {Kelly},
  \citenamefont {Barends}, \citenamefont {Fowler}, \citenamefont {Megrant},
  \citenamefont {Jeffrey}, \citenamefont {White}, \citenamefont {Sank},
  \citenamefont {Mutus}, \citenamefont {Campbell}, \citenamefont {Chen} \emph
  {et~al.}}]{kelly2015state}%
  \BibitemOpen
  \bibfield  {author} {\bibinfo {author} {\bibfnamefont {J.}~\bibnamefont
  {Kelly}}, \bibinfo {author} {\bibfnamefont {R.}~\bibnamefont {Barends}},
  \bibinfo {author} {\bibfnamefont {A.~G.}\ \bibnamefont {Fowler}}, \bibinfo
  {author} {\bibfnamefont {A.}~\bibnamefont {Megrant}}, \bibinfo {author}
  {\bibfnamefont {E.}~\bibnamefont {Jeffrey}}, \bibinfo {author} {\bibfnamefont
  {T.~C.}\ \bibnamefont {White}}, \bibinfo {author} {\bibfnamefont
  {D.}~\bibnamefont {Sank}}, \bibinfo {author} {\bibfnamefont {J.~Y.}\
  \bibnamefont {Mutus}}, \bibinfo {author} {\bibfnamefont {B.}~\bibnamefont
  {Campbell}}, \bibinfo {author} {\bibfnamefont {Y.}~\bibnamefont {Chen}},
  \emph {et~al.},\ }\bibfield  {title} {\emph {\bibinfo {title} {State
  preservation by repetitive error detection in a superconducting quantum
  circuit}},\ }\href {https://www.nature.com/articles/nature14270} {\bibfield
  {journal} {\bibinfo  {journal} {Nature}\ }\textbf {\bibinfo {volume} {519}},\
  \bibinfo {pages} {66} (\bibinfo {year} {2015})}\BibitemShut {NoStop}%
\bibitem [{\citenamefont {Moll}\ \emph {et~al.}(2018)\citenamefont {Moll},
  \citenamefont {Barkoutsos}, \citenamefont {Bishop}, \citenamefont {Chow},
  \citenamefont {Cross}, \citenamefont {Egger}, \citenamefont {Filipp},
  \citenamefont {Fuhrer}, \citenamefont {Gambetta}, \citenamefont {Ganzhorn}
  \emph {et~al.}}]{moll2018quantum}%
  \BibitemOpen
  \bibfield  {author} {\bibinfo {author} {\bibfnamefont {N.}~\bibnamefont
  {Moll}}, \bibinfo {author} {\bibfnamefont {P.}~\bibnamefont {Barkoutsos}},
  \bibinfo {author} {\bibfnamefont {L.~S.}\ \bibnamefont {Bishop}}, \bibinfo
  {author} {\bibfnamefont {J.~M.}\ \bibnamefont {Chow}}, \bibinfo {author}
  {\bibfnamefont {A.}~\bibnamefont {Cross}}, \bibinfo {author} {\bibfnamefont
  {D.~J.}\ \bibnamefont {Egger}}, \bibinfo {author} {\bibfnamefont
  {S.}~\bibnamefont {Filipp}}, \bibinfo {author} {\bibfnamefont
  {A.}~\bibnamefont {Fuhrer}}, \bibinfo {author} {\bibfnamefont {J.~M.}\
  \bibnamefont {Gambetta}}, \bibinfo {author} {\bibfnamefont {M.}~\bibnamefont
  {Ganzhorn}},  \emph {et~al.},\ }\bibfield  {title} {\emph {\bibinfo {title}
  {Quantum optimization using variational algorithms on near-term quantum
  devices}},\ }\href
  {https://iopscience.iop.org/article/10.1088/2058-9565/aab822/meta} {\bibfield
   {journal} {\bibinfo  {journal} {Quantum Science and Technology}\ }\textbf
  {\bibinfo {volume} {3}},\ \bibinfo {pages} {030503} (\bibinfo {year}
  {2018})}\BibitemShut {NoStop}%
\bibitem [{\citenamefont {Krantz}\ \emph {et~al.}(2019)\citenamefont {Krantz},
  \citenamefont {Kjaergaard}, \citenamefont {Yan}, \citenamefont {Orlando},
  \citenamefont {Gustavsson},\ and\ \citenamefont
  {Oliver}}]{krantz2019quantum}%
  \BibitemOpen
  \bibfield  {author} {\bibinfo {author} {\bibfnamefont {P.}~\bibnamefont
  {Krantz}}, \bibinfo {author} {\bibfnamefont {M.}~\bibnamefont {Kjaergaard}},
  \bibinfo {author} {\bibfnamefont {F.}~\bibnamefont {Yan}}, \bibinfo {author}
  {\bibfnamefont {T.~P.}\ \bibnamefont {Orlando}}, \bibinfo {author}
  {\bibfnamefont {S.}~\bibnamefont {Gustavsson}}, \ and\ \bibinfo {author}
  {\bibfnamefont {W.~D.}\ \bibnamefont {Oliver}},\ }\bibfield  {title} {\emph
  {\bibinfo {title} {A quantum engineer's guide to superconducting qubits}},\
  }\href {https://aip.scitation.org/doi/10.1063/1.5089550} {\bibfield
  {journal} {\bibinfo  {journal} {Applied Physics Reviews}\ }\textbf {\bibinfo
  {volume} {6}},\ \bibinfo {pages} {021318} (\bibinfo {year}
  {2019})}\BibitemShut {NoStop}%
\bibitem [{\citenamefont {Van~Damme}\ \emph {et~al.}(2024)\citenamefont
  {Van~Damme}, \citenamefont {Massar}, \citenamefont {Acharya}, \citenamefont
  {Ivanov}, \citenamefont {Perez~Lozano}, \citenamefont {Canvel}, \citenamefont
  {Demarets}, \citenamefont {Vangoidsenhoven}, \citenamefont {Hermans},
  \citenamefont {Lai} \emph {et~al.}}]{vandamme2024highcoherence}%
  \BibitemOpen
  \bibfield  {author} {\bibinfo {author} {\bibfnamefont {J.}~\bibnamefont
  {Van~Damme}}, \bibinfo {author} {\bibfnamefont {S.}~\bibnamefont {Massar}},
  \bibinfo {author} {\bibfnamefont {R.}~\bibnamefont {Acharya}}, \bibinfo
  {author} {\bibfnamefont {T.}~\bibnamefont {Ivanov}}, \bibinfo {author}
  {\bibfnamefont {D.}~\bibnamefont {Perez~Lozano}}, \bibinfo {author}
  {\bibfnamefont {Y.}~\bibnamefont {Canvel}}, \bibinfo {author} {\bibfnamefont
  {M.}~\bibnamefont {Demarets}}, \bibinfo {author} {\bibfnamefont
  {D.}~\bibnamefont {Vangoidsenhoven}}, \bibinfo {author} {\bibfnamefont
  {Y.}~\bibnamefont {Hermans}}, \bibinfo {author} {\bibfnamefont {J.-G.}\
  \bibnamefont {Lai}},  \emph {et~al.},\ }\bibfield  {title} {\emph {\bibinfo
  {title} {High-coherence superconducting qubits made using industry-standard,
  advanced semiconductor manufacturing}},\ }\href
  {https://arxiv.org/abs/2403.01312} {\bibfield  {journal} {\bibinfo  {journal}
  {arXiv preprint arXiv:2403.01312}\ } (\bibinfo {year} {2024})}\BibitemShut
  {NoStop}%
\bibitem [{\citenamefont {Martinis}\ \emph {et~al.}(2005)\citenamefont
  {Martinis}, \citenamefont {Nam}, \citenamefont {Aumentado},\ and\
  \citenamefont {Urbina}}]{martinis2005decoherence}%
  \BibitemOpen
  \bibfield  {author} {\bibinfo {author} {\bibfnamefont {J.~M.}\ \bibnamefont
  {Martinis}}, \bibinfo {author} {\bibfnamefont {S.~H.}\ \bibnamefont {Nam}},
  \bibinfo {author} {\bibfnamefont {J.}~\bibnamefont {Aumentado}}, \ and\
  \bibinfo {author} {\bibfnamefont {C.}~\bibnamefont {Urbina}},\ }\bibfield
  {title} {\emph {\bibinfo {title} {Decoherence in superconducting qubits}},\
  }\href {https://journals.aps.org/prl/abstract/10.1103/PhysRevLett.95.210503}
  {\bibfield  {journal} {\bibinfo  {journal} {Physical Review Letters}\
  }\textbf {\bibinfo {volume} {95}},\ \bibinfo {pages} {210503} (\bibinfo
  {year} {2005})}\BibitemShut {NoStop}%
\bibitem [{\citenamefont {Kjaergaard}\ \emph {et~al.}(2020)\citenamefont
  {Kjaergaard}, \citenamefont {Schwartz}, \citenamefont {Braum{\"u}ller},
  \citenamefont {Krantz}, \citenamefont {Wang}, \citenamefont {Gustavsson},\
  and\ \citenamefont {Oliver}}]{kjaergaard2020superconducting}%
  \BibitemOpen
  \bibfield  {author} {\bibinfo {author} {\bibfnamefont {M.}~\bibnamefont
  {Kjaergaard}}, \bibinfo {author} {\bibfnamefont {M.~E.}\ \bibnamefont
  {Schwartz}}, \bibinfo {author} {\bibfnamefont {J.}~\bibnamefont
  {Braum{\"u}ller}}, \bibinfo {author} {\bibfnamefont {P.}~\bibnamefont
  {Krantz}}, \bibinfo {author} {\bibfnamefont {J.~I.-J.}\ \bibnamefont {Wang}},
  \bibinfo {author} {\bibfnamefont {S.}~\bibnamefont {Gustavsson}}, \ and\
  \bibinfo {author} {\bibfnamefont {W.~D.}\ \bibnamefont {Oliver}},\ }\bibfield
   {title} {\emph {\bibinfo {title} {Superconducting qubits: Current state of
  play}},\ }\href
  {https://www.annualreviews.org/content/journals/10.1146/annurev-conmatphys-031119-050605}
  {\bibfield  {journal} {\bibinfo  {journal} {Annual Review of Condensed Matter
  Physics}\ }\textbf {\bibinfo {volume} {11}},\ \bibinfo {pages} {369}
  (\bibinfo {year} {2020})}\BibitemShut {NoStop}%
\bibitem [{\citenamefont {Schl{\"o}r}\ \emph {et~al.}(2019)\citenamefont
  {Schl{\"o}r}, \citenamefont {Lisenfeld}, \citenamefont {M{\"u}ller},
  \citenamefont {Bilmes}, \citenamefont {Schneider}, \citenamefont {Pappas},
  \citenamefont {Ustinov},\ and\ \citenamefont
  {Weides}}]{PhysRevLett.123.190502}%
  \BibitemOpen
  \bibfield  {author} {\bibinfo {author} {\bibfnamefont {S.}~\bibnamefont
  {Schl{\"o}r}}, \bibinfo {author} {\bibfnamefont {J.}~\bibnamefont
  {Lisenfeld}}, \bibinfo {author} {\bibfnamefont {C.}~\bibnamefont
  {M{\"u}ller}}, \bibinfo {author} {\bibfnamefont {A.}~\bibnamefont {Bilmes}},
  \bibinfo {author} {\bibfnamefont {A.}~\bibnamefont {Schneider}}, \bibinfo
  {author} {\bibfnamefont {D.~P.}\ \bibnamefont {Pappas}}, \bibinfo {author}
  {\bibfnamefont {A.~V.}\ \bibnamefont {Ustinov}}, \ and\ \bibinfo {author}
  {\bibfnamefont {M.}~\bibnamefont {Weides}},\ }\bibfield  {title} {\emph
  {\bibinfo {title} {Correlating decoherence in transmon qubits: Low frequency
  noise by single fluctuators}},\ }\href {\doibase
  10.1103/PhysRevLett.123.190502} {\bibfield  {journal} {\bibinfo  {journal}
  {Physical Review Letters}\ }\textbf {\bibinfo {volume} {123}},\ \bibinfo
  {pages} {190502} (\bibinfo {year} {2019})}\BibitemShut {NoStop}%
\bibitem [{\citenamefont {Lake}\ \emph {et~al.}(2024)\citenamefont {Lake},
  \citenamefont {Simbierowicz} \emph {et~al.}}]{lake2024thermal}%
  \BibitemOpen
  \bibfield  {author} {\bibinfo {author} {\bibfnamefont {R.~E.}\ \bibnamefont
  {Lake}}, \bibinfo {author} {\bibfnamefont {S.}~\bibnamefont {Simbierowicz}},
  \emph {et~al.},\ }\bibfield  {title} {\emph {\bibinfo {title} {Inherent
  thermal-noise problem in addressing qubits}},\ }\href
  {https://doi.org/10.1103/PRXQuantum.5.030302} {\bibfield  {journal} {\bibinfo
   {journal} {PRX Quantum}\ }\textbf {\bibinfo {volume} {5}},\ \bibinfo {pages}
  {030302} (\bibinfo {year} {2024})}\BibitemShut {NoStop}%
\bibitem [{\citenamefont {Pfeiffer}\ \emph {et~al.}(2024)\citenamefont
  {Pfeiffer}, \citenamefont {Werninghaus}, \citenamefont {Schweizer},
  \citenamefont {Bruckmoser}, \citenamefont {Koch}, \citenamefont {Glaser},
  \citenamefont {Huber}, \citenamefont {Bunch}, \citenamefont {Haslbeck},
  \citenamefont {Knudsen}, \citenamefont {Krylov}, \citenamefont {Liegener},
  \citenamefont {Marx}, \citenamefont {Richard}, \citenamefont {Romeiro},
  \citenamefont {Roy}, \citenamefont {Schirk}, \citenamefont {Schneider},
  \citenamefont {Singh}, \citenamefont {S{\"o}dergren}, \citenamefont
  {Tsitsilin}, \citenamefont {Wallner}, \citenamefont {Riofr{\'i}o},\ and\
  \citenamefont {Filipp}}]{decoupling2024}%
  \BibitemOpen
  \bibfield  {author} {\bibinfo {author} {\bibfnamefont {F.}~\bibnamefont
  {Pfeiffer}}, \bibinfo {author} {\bibfnamefont {M.}~\bibnamefont
  {Werninghaus}}, \bibinfo {author} {\bibfnamefont {C.}~\bibnamefont
  {Schweizer}}, \bibinfo {author} {\bibfnamefont {N.}~\bibnamefont
  {Bruckmoser}}, \bibinfo {author} {\bibfnamefont {L.}~\bibnamefont {Koch}},
  \bibinfo {author} {\bibfnamefont {N.~J.}\ \bibnamefont {Glaser}}, \bibinfo
  {author} {\bibfnamefont {G.~B.~P.}\ \bibnamefont {Huber}}, \bibinfo {author}
  {\bibfnamefont {D.}~\bibnamefont {Bunch}}, \bibinfo {author} {\bibfnamefont
  {F.~X.}\ \bibnamefont {Haslbeck}}, \bibinfo {author} {\bibfnamefont
  {M.}~\bibnamefont {Knudsen}}, \bibinfo {author} {\bibfnamefont
  {G.}~\bibnamefont {Krylov}}, \bibinfo {author} {\bibfnamefont
  {K.}~\bibnamefont {Liegener}}, \bibinfo {author} {\bibfnamefont
  {A.}~\bibnamefont {Marx}}, \bibinfo {author} {\bibfnamefont {L.}~\bibnamefont
  {Richard}}, \bibinfo {author} {\bibfnamefont {J.~H.}\ \bibnamefont
  {Romeiro}}, \bibinfo {author} {\bibfnamefont {F.~A.}\ \bibnamefont {Roy}},
  \bibinfo {author} {\bibfnamefont {J.}~\bibnamefont {Schirk}}, \bibinfo
  {author} {\bibfnamefont {C.}~\bibnamefont {Schneider}}, \bibinfo {author}
  {\bibfnamefont {M.}~\bibnamefont {Singh}}, \bibinfo {author} {\bibfnamefont
  {L.}~\bibnamefont {S{\"o}dergren}}, \bibinfo {author} {\bibfnamefont
  {I.}~\bibnamefont {Tsitsilin}}, \bibinfo {author} {\bibfnamefont
  {F.}~\bibnamefont {Wallner}}, \bibinfo {author} {\bibfnamefont {C.~A.}\
  \bibnamefont {Riofr{\'i}o}}, \ and\ \bibinfo {author} {\bibfnamefont
  {S.}~\bibnamefont {Filipp}},\ }\bibfield  {title} {\emph {\bibinfo {title}
  {Efficient decoupling of a nonlinear qubit mode from its environment}},\
  }\href {\doibase 10.1103/PhysRevX.14.041007} {\bibfield  {journal} {\bibinfo
  {journal} {Physical Review X}\ }\textbf {\bibinfo {volume} {14}},\ \bibinfo
  {pages} {041007} (\bibinfo {year} {2024})}\BibitemShut {NoStop}%
\bibitem [{\citenamefont {Biercuk}\ \emph {et~al.}(2011)\citenamefont
  {Biercuk}, \citenamefont {Doherty},\ and\ \citenamefont
  {Uys}}]{biercuk2011dynamical}%
  \BibitemOpen
  \bibfield  {author} {\bibinfo {author} {\bibfnamefont {M.}~\bibnamefont
  {Biercuk}}, \bibinfo {author} {\bibfnamefont {A.}~\bibnamefont {Doherty}}, \
  and\ \bibinfo {author} {\bibfnamefont {H.}~\bibnamefont {Uys}},\ }\bibfield
  {title} {\emph {\bibinfo {title} {Dynamical decoupling sequence construction
  as a filter-design problem}},\ }\href@noop {} {\bibfield  {journal} {\bibinfo
   {journal} {Journal of Physics B: Atomic, Molecular and Optical Physics}\
  }\textbf {\bibinfo {volume} {44}},\ \bibinfo {pages} {154002} (\bibinfo
  {year} {2011})}\BibitemShut {NoStop}%
\bibitem [{\citenamefont {Carr}\ and\ \citenamefont
  {Purcell}(1954)}]{carr1954effects}%
  \BibitemOpen
  \bibfield  {author} {\bibinfo {author} {\bibfnamefont {H.~Y.}\ \bibnamefont
  {Carr}}\ and\ \bibinfo {author} {\bibfnamefont {E.~M.}\ \bibnamefont
  {Purcell}},\ }\bibfield  {title} {\emph {\bibinfo {title} {Effects of
  diffusion on free precession in nuclear magnetic resonance experiments}},\
  }\href@noop {} {\bibfield  {journal} {\bibinfo  {journal} {Physical Review}\
  }\textbf {\bibinfo {volume} {94}},\ \bibinfo {pages} {630} (\bibinfo {year}
  {1954})}\BibitemShut {NoStop}%
\bibitem [{\citenamefont {Khodjasteh}\ and\ \citenamefont
  {Viola}(2009)}]{khodjasteh2009dynamically}%
  \BibitemOpen
  \bibfield  {author} {\bibinfo {author} {\bibfnamefont {K.}~\bibnamefont
  {Khodjasteh}}\ and\ \bibinfo {author} {\bibfnamefont {L.}~\bibnamefont
  {Viola}},\ }\bibfield  {title} {\emph {\bibinfo {title} {Dynamically
  error-corrected gates for universal quantum computation}},\ }\href@noop {}
  {\bibfield  {journal} {\bibinfo  {journal} {Physical Review Letters}\
  }\textbf {\bibinfo {volume} {102}},\ \bibinfo {pages} {080501} (\bibinfo
  {year} {2009})}\BibitemShut {NoStop}%
\bibitem [{\citenamefont {Wu}\ \emph {et~al.}(2018)\citenamefont {Wu},
  \citenamefont {Chu}, \citenamefont {Owens},\ and\ \citenamefont
  {Rabitz}}]{wu2018data}%
  \BibitemOpen
  \bibfield  {author} {\bibinfo {author} {\bibfnamefont {R.-B.}\ \bibnamefont
  {Wu}}, \bibinfo {author} {\bibfnamefont {B.}~\bibnamefont {Chu}}, \bibinfo
  {author} {\bibfnamefont {D.~H.}\ \bibnamefont {Owens}}, \ and\ \bibinfo
  {author} {\bibfnamefont {H.}~\bibnamefont {Rabitz}},\ }\bibfield  {title}
  {\emph {\bibinfo {title} {Data-driven gradient algorithm for high-precision
  quantum control}},\ }\href@noop {} {\bibfield  {journal} {\bibinfo  {journal}
  {Physical Review A}\ }\textbf {\bibinfo {volume} {97}},\ \bibinfo {pages}
  {042122} (\bibinfo {year} {2018})}\BibitemShut {NoStop}%
\bibitem [{\citenamefont {Wu}\ \emph {et~al.}(2019)\citenamefont {Wu},
  \citenamefont {Ding}, \citenamefont {Dong},\ and\ \citenamefont
  {Wang}}]{wu2019learning}%
  \BibitemOpen
  \bibfield  {author} {\bibinfo {author} {\bibfnamefont {R.-B.}\ \bibnamefont
  {Wu}}, \bibinfo {author} {\bibfnamefont {H.}~\bibnamefont {Ding}}, \bibinfo
  {author} {\bibfnamefont {D.}~\bibnamefont {Dong}}, \ and\ \bibinfo {author}
  {\bibfnamefont {X.}~\bibnamefont {Wang}},\ }\bibfield  {title} {\emph
  {\bibinfo {title} {Learning robust and high-precision quantum controls}},\
  }\href@noop {} {\bibfield  {journal} {\bibinfo  {journal} {Physical Review
  A}\ }\textbf {\bibinfo {volume} {99}},\ \bibinfo {pages} {042327} (\bibinfo
  {year} {2019})}\BibitemShut {NoStop}%
\bibitem [{\citenamefont {Abdelhafez}\ \emph {et~al.}(2019)\citenamefont
  {Abdelhafez}, \citenamefont {Schuster},\ and\ \citenamefont
  {Koch}}]{abdelhafez2019gradient}%
  \BibitemOpen
  \bibfield  {author} {\bibinfo {author} {\bibfnamefont {M.}~\bibnamefont
  {Abdelhafez}}, \bibinfo {author} {\bibfnamefont {D.~I.}\ \bibnamefont
  {Schuster}}, \ and\ \bibinfo {author} {\bibfnamefont {J.}~\bibnamefont
  {Koch}},\ }\bibfield  {title} {\emph {\bibinfo {title} {Gradient-based
  optimal control of open quantum systems using quantum trajectories and
  automatic differentiation}},\ }\href@noop {} {\bibfield  {journal} {\bibinfo
  {journal} {Physical Review A}\ }\textbf {\bibinfo {volume} {99}},\ \bibinfo
  {pages} {052327} (\bibinfo {year} {2019})}\BibitemShut {NoStop}%
\bibitem [{\citenamefont {Ciaramella}\ \emph {et~al.}(2015)\citenamefont
  {Ciaramella}, \citenamefont {Borz{\`\i}}, \citenamefont {Dirr},\ and\
  \citenamefont {Wachsmuth}}]{ciaramella2015newton}%
  \BibitemOpen
  \bibfield  {author} {\bibinfo {author} {\bibfnamefont {G.}~\bibnamefont
  {Ciaramella}}, \bibinfo {author} {\bibfnamefont {A.}~\bibnamefont
  {Borz{\`\i}}}, \bibinfo {author} {\bibfnamefont {G.}~\bibnamefont {Dirr}}, \
  and\ \bibinfo {author} {\bibfnamefont {D.}~\bibnamefont {Wachsmuth}},\
  }\bibfield  {title} {\emph {\bibinfo {title} {Newton methods for the optimal
  control of closed quantum spin systems}},\ }\href@noop {} {\bibfield
  {journal} {\bibinfo  {journal} {SIAM Journal on Scientific Computing}\
  }\textbf {\bibinfo {volume} {37}},\ \bibinfo {pages} {A319} (\bibinfo {year}
  {2015})}\BibitemShut {NoStop}%
\bibitem [{\citenamefont {Sivak}\ \emph {et~al.}(2022)\citenamefont {Sivak},
  \citenamefont {Eickbusch}, \citenamefont {Liu}, \citenamefont {Royer},
  \citenamefont {Tsioutsios},\ and\ \citenamefont {Devoret}}]{sivak2022model}%
  \BibitemOpen
  \bibfield  {author} {\bibinfo {author} {\bibfnamefont {V.}~\bibnamefont
  {Sivak}}, \bibinfo {author} {\bibfnamefont {A.}~\bibnamefont {Eickbusch}},
  \bibinfo {author} {\bibfnamefont {H.}~\bibnamefont {Liu}}, \bibinfo {author}
  {\bibfnamefont {B.}~\bibnamefont {Royer}}, \bibinfo {author} {\bibfnamefont
  {I.}~\bibnamefont {Tsioutsios}}, \ and\ \bibinfo {author} {\bibfnamefont
  {M.}~\bibnamefont {Devoret}},\ }\bibfield  {title} {\emph {\bibinfo {title}
  {Model-free quantum control with reinforcement learning}},\ }\href@noop {}
  {\bibfield  {journal} {\bibinfo  {journal} {Physical Review X}\ }\textbf
  {\bibinfo {volume} {12}},\ \bibinfo {pages} {011059} (\bibinfo {year}
  {2022})}\BibitemShut {NoStop}%
\bibitem [{\citenamefont {Niu}\ \emph {et~al.}(2019)\citenamefont {Niu},
  \citenamefont {Boixo}, \citenamefont {Smelyanskiy},\ and\ \citenamefont
  {Neven}}]{niu2019universal}%
  \BibitemOpen
  \bibfield  {author} {\bibinfo {author} {\bibfnamefont {M.~Y.}\ \bibnamefont
  {Niu}}, \bibinfo {author} {\bibfnamefont {S.}~\bibnamefont {Boixo}}, \bibinfo
  {author} {\bibfnamefont {V.~N.}\ \bibnamefont {Smelyanskiy}}, \ and\ \bibinfo
  {author} {\bibfnamefont {H.}~\bibnamefont {Neven}},\ }\bibfield  {title}
  {\emph {\bibinfo {title} {Universal quantum control through deep
  reinforcement learning}},\ }\href@noop {} {\bibfield  {journal} {\bibinfo
  {journal} {npj Quantum Information}\ }\textbf {\bibinfo {volume} {5}},\
  \bibinfo {pages} {33} (\bibinfo {year} {2019})}\BibitemShut {NoStop}%
\bibitem [{\citenamefont {Burgarth}\ and\ \citenamefont
  {Yuasa}(2012)}]{burgarth2012quantum}%
  \BibitemOpen
  \bibfield  {author} {\bibinfo {author} {\bibfnamefont {D.}~\bibnamefont
  {Burgarth}}\ and\ \bibinfo {author} {\bibfnamefont {K.}~\bibnamefont
  {Yuasa}},\ }\bibfield  {title} {\emph {\bibinfo {title} {Quantum system
  identification}},\ }\href@noop {} {\bibfield  {journal} {\bibinfo  {journal}
  {Physical Review Letters}\ }\textbf {\bibinfo {volume} {108}},\ \bibinfo
  {pages} {080502} (\bibinfo {year} {2012})}\BibitemShut {NoStop}%
\bibitem [{\citenamefont {Wiebe}\ \emph {et~al.}(2014)\citenamefont {Wiebe},
  \citenamefont {Granade}, \citenamefont {Ferrie},\ and\ \citenamefont
  {Cory}}]{wiebe2014hamiltonian}%
  \BibitemOpen
  \bibfield  {author} {\bibinfo {author} {\bibfnamefont {N.}~\bibnamefont
  {Wiebe}}, \bibinfo {author} {\bibfnamefont {C.}~\bibnamefont {Granade}},
  \bibinfo {author} {\bibfnamefont {C.}~\bibnamefont {Ferrie}}, \ and\ \bibinfo
  {author} {\bibfnamefont {D.~G.}\ \bibnamefont {Cory}},\ }\bibfield  {title}
  {\emph {\bibinfo {title} {{Hamiltonian} learning and certification using
  quantum resources}},\ }\href@noop {} {\bibfield  {journal} {\bibinfo
  {journal} {Physical Review Letters}\ }\textbf {\bibinfo {volume} {112}},\
  \bibinfo {pages} {190501} (\bibinfo {year} {2014})}\BibitemShut {NoStop}%
\bibitem [{\citenamefont {Granade}\ \emph {et~al.}(2012)\citenamefont
  {Granade}, \citenamefont {Ferrie}, \citenamefont {Wiebe},\ and\ \citenamefont
  {Cory}}]{granade2012robust}%
  \BibitemOpen
  \bibfield  {author} {\bibinfo {author} {\bibfnamefont {C.~E.}\ \bibnamefont
  {Granade}}, \bibinfo {author} {\bibfnamefont {C.}~\bibnamefont {Ferrie}},
  \bibinfo {author} {\bibfnamefont {N.}~\bibnamefont {Wiebe}}, \ and\ \bibinfo
  {author} {\bibfnamefont {D.~G.}\ \bibnamefont {Cory}},\ }\bibfield  {title}
  {\emph {\bibinfo {title} {Robust online {Hamiltonian} learning}},\
  }\href@noop {} {\bibfield  {journal} {\bibinfo  {journal} {New Journal of
  Physics}\ }\textbf {\bibinfo {volume} {14}},\ \bibinfo {pages} {103013}
  (\bibinfo {year} {2012})}\BibitemShut {NoStop}%
\bibitem [{\citenamefont {Hangleiter}\ \emph {et~al.}(2024)\citenamefont
  {Hangleiter}, \citenamefont {Roth}, \citenamefont {Fuksa} \emph
  {et~al.}}]{hangleiter2024robustly}%
  \BibitemOpen
  \bibfield  {author} {\bibinfo {author} {\bibfnamefont {D.}~\bibnamefont
  {Hangleiter}}, \bibinfo {author} {\bibfnamefont {I.}~\bibnamefont {Roth}},
  \bibinfo {author} {\bibfnamefont {J.}~\bibnamefont {Fuksa}},  \emph
  {et~al.},\ }\bibfield  {title} {\emph {\bibinfo {title} {Robustly learning
  the {Hamiltonian} dynamics of a superconducting quantum processor}},\
  }\href@noop {} {\bibfield  {journal} {\bibinfo  {journal} {Nature
  Communications}\ }\textbf {\bibinfo {volume} {15}},\ \bibinfo {pages} {9595}
  (\bibinfo {year} {2024})}\BibitemShut {NoStop}%
\bibitem [{\citenamefont {Youssry}\ \emph {et~al.}(2024)\citenamefont
  {Youssry}, \citenamefont {Yang}, \citenamefont {Chapman} \emph
  {et~al.}}]{youssry2024experimental}%
  \BibitemOpen
  \bibfield  {author} {\bibinfo {author} {\bibfnamefont {A.}~\bibnamefont
  {Youssry}}, \bibinfo {author} {\bibfnamefont {Y.}~\bibnamefont {Yang}},
  \bibinfo {author} {\bibfnamefont {R.~J.}\ \bibnamefont {Chapman}},  \emph
  {et~al.},\ }\bibfield  {title} {\emph {\bibinfo {title} {Experimental graybox
  quantum system identification and control}},\ }\href@noop {} {\bibfield
  {journal} {\bibinfo  {journal} {npj Quantum Information}\ }\textbf {\bibinfo
  {volume} {10}},\ \bibinfo {pages} {9} (\bibinfo {year} {2024})}\BibitemShut
  {NoStop}%
\bibitem [{\citenamefont {Klimov}\ \emph {et~al.}(2024)\citenamefont {Klimov},
  \citenamefont {Bengtsson}, \citenamefont {Quintana}, \citenamefont
  {Bourassa}, \citenamefont {Hong}, \citenamefont {Dunsworth}, \citenamefont
  {Satzinger}, \citenamefont {Livingston}, \citenamefont {Sivak}, \citenamefont
  {Niu} \emph {et~al.}}]{klimov2024optimizing}%
  \BibitemOpen
  \bibfield  {author} {\bibinfo {author} {\bibfnamefont {P.~V.}\ \bibnamefont
  {Klimov}}, \bibinfo {author} {\bibfnamefont {A.}~\bibnamefont {Bengtsson}},
  \bibinfo {author} {\bibfnamefont {C.}~\bibnamefont {Quintana}}, \bibinfo
  {author} {\bibfnamefont {A.}~\bibnamefont {Bourassa}}, \bibinfo {author}
  {\bibfnamefont {S.}~\bibnamefont {Hong}}, \bibinfo {author} {\bibfnamefont
  {A.}~\bibnamefont {Dunsworth}}, \bibinfo {author} {\bibfnamefont {K.~J.}\
  \bibnamefont {Satzinger}}, \bibinfo {author} {\bibfnamefont {W.~P.}\
  \bibnamefont {Livingston}}, \bibinfo {author} {\bibfnamefont
  {V.}~\bibnamefont {Sivak}}, \bibinfo {author} {\bibfnamefont {M.~Y.}\
  \bibnamefont {Niu}},  \emph {et~al.},\ }\bibfield  {title} {\emph {\bibinfo
  {title} {Optimizing quantum gates towards the scale of logical qubits}},\
  }\href@noop {} {\bibfield  {journal} {\bibinfo  {journal} {Nature
  Communications}\ }\textbf {\bibinfo {volume} {15}},\ \bibinfo {pages} {2442}
  (\bibinfo {year} {2024})}\BibitemShut {NoStop}%
\bibitem [{\citenamefont {Wittler}\ \emph {et~al.}(2021)\citenamefont
  {Wittler}, \citenamefont {Roy}, \citenamefont {Pack}, \citenamefont
  {Werninghaus}, \citenamefont {Roy}, \citenamefont {Egger}, \citenamefont
  {Filipp}, \citenamefont {Wilhelm},\ and\ \citenamefont
  {Machnes}}]{wittler2021integrated}%
  \BibitemOpen
  \bibfield  {author} {\bibinfo {author} {\bibfnamefont {N.}~\bibnamefont
  {Wittler}}, \bibinfo {author} {\bibfnamefont {F.}~\bibnamefont {Roy}},
  \bibinfo {author} {\bibfnamefont {K.}~\bibnamefont {Pack}}, \bibinfo {author}
  {\bibfnamefont {M.}~\bibnamefont {Werninghaus}}, \bibinfo {author}
  {\bibfnamefont {A.~S.}\ \bibnamefont {Roy}}, \bibinfo {author} {\bibfnamefont
  {D.~J.}\ \bibnamefont {Egger}}, \bibinfo {author} {\bibfnamefont
  {S.}~\bibnamefont {Filipp}}, \bibinfo {author} {\bibfnamefont {F.~K.}\
  \bibnamefont {Wilhelm}}, \ and\ \bibinfo {author} {\bibfnamefont
  {S.}~\bibnamefont {Machnes}},\ }\bibfield  {title} {\emph {\bibinfo {title}
  {Integrated tool set for control, calibration, and characterization of
  quantum devices applied to superconducting qubits}},\ }\href@noop {}
  {\bibfield  {journal} {\bibinfo  {journal} {Physical Review Applied}\
  }\textbf {\bibinfo {volume} {15}},\ \bibinfo {pages} {034080} (\bibinfo
  {year} {2021})}\BibitemShut {NoStop}%
\bibitem [{\citenamefont {Majumder}\ \emph {et~al.}(2020)\citenamefont
  {Majumder}, \citenamefont {Andreta~de Castro},\ and\ \citenamefont
  {Brown}}]{majumder2020realtime}%
  \BibitemOpen
  \bibfield  {author} {\bibinfo {author} {\bibfnamefont {S.}~\bibnamefont
  {Majumder}}, \bibinfo {author} {\bibfnamefont {L.}~\bibnamefont {Andreta~de
  Castro}}, \ and\ \bibinfo {author} {\bibfnamefont {K.~R.}\ \bibnamefont
  {Brown}},\ }\bibfield  {title} {\emph {\bibinfo {title} {Real-time
  calibration with spectator qubits}},\ }\href@noop {} {\bibfield  {journal}
  {\bibinfo  {journal} {npj Quantum Information}\ }\textbf {\bibinfo {volume}
  {6}},\ \bibinfo {pages} {19} (\bibinfo {year} {2020})}\BibitemShut {NoStop}%
\bibitem [{\citenamefont {Sarovar}\ \emph {et~al.}(2020)\citenamefont
  {Sarovar}, \citenamefont {Proctor}, \citenamefont {Rudinger}, \citenamefont
  {Young}, \citenamefont {Nielsen},\ and\ \citenamefont
  {Blume-Kohout}}]{Sarovar2020detectingcrosstalk}%
  \BibitemOpen
  \bibfield  {author} {\bibinfo {author} {\bibfnamefont {M.}~\bibnamefont
  {Sarovar}}, \bibinfo {author} {\bibfnamefont {T.}~\bibnamefont {Proctor}},
  \bibinfo {author} {\bibfnamefont {K.}~\bibnamefont {Rudinger}}, \bibinfo
  {author} {\bibfnamefont {K.}~\bibnamefont {Young}}, \bibinfo {author}
  {\bibfnamefont {E.}~\bibnamefont {Nielsen}}, \ and\ \bibinfo {author}
  {\bibfnamefont {R.}~\bibnamefont {Blume-Kohout}},\ }\bibfield  {title} {\emph
  {\bibinfo {title} {Detecting crosstalk errors in quantum information
  processors}},\ }\href {\doibase 10.22331/q-2020-09-11-321} {\bibfield
  {journal} {\bibinfo  {journal} {Quantum}\ }\textbf {\bibinfo {volume} {4}},\
  \bibinfo {pages} {321} (\bibinfo {year} {2020})}\BibitemShut {NoStop}%
\bibitem [{\citenamefont {Spirtes}\ and\ \citenamefont
  {Glymour}(1991)}]{spirtes1991fast}%
  \BibitemOpen
  \bibfield  {author} {\bibinfo {author} {\bibfnamefont {P.}~\bibnamefont
  {Spirtes}}\ and\ \bibinfo {author} {\bibfnamefont {C.}~\bibnamefont
  {Glymour}},\ }\bibfield  {title} {\emph {\bibinfo {title} {An algorithm for
  fast recovery of sparse causal graphs}},\ }\href@noop {} {\bibfield
  {journal} {\bibinfo  {journal} {Social Science Computer Review}\ }\textbf
  {\bibinfo {volume} {9}},\ \bibinfo {pages} {62} (\bibinfo {year}
  {1991})}\BibitemShut {NoStop}%
\bibitem [{\citenamefont {Colombo}\ and\ \citenamefont
  {Maathuis}(2014)}]{colombo2014order}%
  \BibitemOpen
  \bibfield  {author} {\bibinfo {author} {\bibfnamefont {D.}~\bibnamefont
  {Colombo}}\ and\ \bibinfo {author} {\bibfnamefont {M.~H.}\ \bibnamefont
  {Maathuis}},\ }\bibfield  {title} {\emph {\bibinfo {title} {Order-independent
  constraint-based causal structure learning}},\ }\href
  {https://jmlr.org/papers/v15/colombo14a.html} {\bibfield  {journal} {\bibinfo
   {journal} {Journal of Machine Learning Research}\ }\textbf {\bibinfo
  {volume} {15}},\ \bibinfo {pages} {3921} (\bibinfo {year}
  {2014})}\BibitemShut {NoStop}%
\bibitem [{\citenamefont {Runge}(2018)}]{runge2018conditional}%
  \BibitemOpen
  \bibfield  {author} {\bibinfo {author} {\bibfnamefont {J.}~\bibnamefont
  {Runge}},\ }\bibfield  {title} {\emph {\bibinfo {title} {Conditional
  independence testing based on a nearest-neighbor estimator of conditional
  mutual information}},\ }in\ \href
  {https://proceedings.mlr.press/v84/runge18a.html} {\emph {\bibinfo
  {booktitle} {Proceedings of the Twenty-First International Conference on
  Artificial Intelligence and Statistics}}},\ \bibinfo {series} {Proceedings of
  Machine Learning Research}, Vol.~\bibinfo {volume} {84}\ (\bibinfo
  {publisher} {PMLR},\ \bibinfo {year} {2018})\ pp.\ \bibinfo {pages}
  {938--947}\BibitemShut {NoStop}%
\bibitem [{\citenamefont {Runge}\ \emph {et~al.}(2019)\citenamefont {Runge}
  \emph {et~al.}}]{runge2019detecting}%
  \BibitemOpen
  \bibfield  {author} {\bibinfo {author} {\bibfnamefont {J.}~\bibnamefont
  {Runge}} \emph {et~al.},\ }\bibfield  {title} {\emph {\bibinfo {title}
  {Detecting and quantifying causation from time series with conditional
  independence tests}},\ }\href@noop {} {\bibfield  {journal} {\bibinfo
  {journal} {Nature Communications}\ }\textbf {\bibinfo {volume} {10}},\
  \bibinfo {pages} {2553} (\bibinfo {year} {2019})}\BibitemShut {NoStop}%
\bibitem [{\citenamefont {Heinze-Deml}\ \emph {et~al.}(2018)\citenamefont
  {Heinze-Deml}, \citenamefont {Maathuis},\ and\ \citenamefont
  {Meinshausen}}]{heinze2018causalstructure}%
  \BibitemOpen
  \bibfield  {author} {\bibinfo {author} {\bibfnamefont {C.}~\bibnamefont
  {Heinze-Deml}}, \bibinfo {author} {\bibfnamefont {M.~H.}\ \bibnamefont
  {Maathuis}}, \ and\ \bibinfo {author} {\bibfnamefont {N.}~\bibnamefont
  {Meinshausen}},\ }\bibfield  {title} {\emph {\bibinfo {title} {Causal
  structure learning}},\ }\href {\doibase
  10.1146/annurev-statistics-031017-100630} {\bibfield  {journal} {\bibinfo
  {journal} {Annual Review of Statistics and Its Application}\ }\textbf
  {\bibinfo {volume} {5}},\ \bibinfo {pages} {371} (\bibinfo {year}
  {2018})}\BibitemShut {NoStop}%
\bibitem [{\citenamefont {Pearl}(2009)}]{pearl2009causality}%
  \BibitemOpen
  \bibfield  {author} {\bibinfo {author} {\bibfnamefont {J.}~\bibnamefont
  {Pearl}},\ }\href@noop {} {\emph {\bibinfo {title} {Causality: Models,
  Reasoning, and Inference}}},\ \bibinfo {edition} {2nd}\ ed.\ (\bibinfo
  {publisher} {Cambridge University Press},\ \bibinfo {year}
  {2009})\BibitemShut {NoStop}%
\bibitem [{\citenamefont {Spirtes}\ \emph {et~al.}(1995)\citenamefont
  {Spirtes}, \citenamefont {Meek},\ and\ \citenamefont
  {Richardson}}]{spirtes1995latent}%
  \BibitemOpen
  \bibfield  {author} {\bibinfo {author} {\bibfnamefont {P.}~\bibnamefont
  {Spirtes}}, \bibinfo {author} {\bibfnamefont {C.}~\bibnamefont {Meek}}, \
  and\ \bibinfo {author} {\bibfnamefont {T.~S.}\ \bibnamefont {Richardson}},\
  }\bibfield  {title} {\emph {\bibinfo {title} {Causal inference in the
  presence of latent variables and selection bias}},\ }in\ \href@noop {} {\emph
  {\bibinfo {booktitle} {Proceedings of the Eleventh Conference on Uncertainty
  in Artificial Intelligence}}}\ (\bibinfo  {publisher} {Morgan Kaufmann},\
  \bibinfo {year} {1995})\ pp.\ \bibinfo {pages} {499--506}\BibitemShut
  {NoStop}%
\bibitem [{\citenamefont {Zhang}(2008)}]{zhang2008completeness}%
  \BibitemOpen
  \bibfield  {author} {\bibinfo {author} {\bibfnamefont {J.}~\bibnamefont
  {Zhang}},\ }\bibfield  {title} {\emph {\bibinfo {title} {On the completeness
  of orientation rules for causal discovery in the presence of latent
  confounders and selection bias}},\ }\href@noop {} {\bibfield  {journal}
  {\bibinfo  {journal} {Artificial Intelligence}\ }\textbf {\bibinfo {volume}
  {172}},\ \bibinfo {pages} {1873} (\bibinfo {year} {2008})}\BibitemShut
  {NoStop}%
\bibitem [{\citenamefont {Frenzel}\ and\ \citenamefont
  {Pompe}(2007)}]{frenzel2007partial}%
  \BibitemOpen
  \bibfield  {author} {\bibinfo {author} {\bibfnamefont {S.}~\bibnamefont
  {Frenzel}}\ and\ \bibinfo {author} {\bibfnamefont {B.}~\bibnamefont
  {Pompe}},\ }\bibfield  {title} {\emph {\bibinfo {title} {Partial mutual
  information for coupling analysis of multivariate time series}},\ }\href@noop
  {} {\bibfield  {journal} {\bibinfo  {journal} {Physical Review Letters}\
  }\textbf {\bibinfo {volume} {99}},\ \bibinfo {pages} {204101} (\bibinfo
  {year} {2007})}\BibitemShut {NoStop}%
\bibitem [{\citenamefont {Dai}\ \emph {et~al.}(2021)\citenamefont {Dai},
  \citenamefont {Tennant}, \citenamefont {Trappen}, \citenamefont {Martinez},
  \citenamefont {Melanson}, \citenamefont {Yurtalan}, \citenamefont {Tang},
  \citenamefont {Novikov}, \citenamefont {Grover}, \citenamefont {Disseler},
  \citenamefont {Basham}, \citenamefont {Das}, \citenamefont {Kim},
  \citenamefont {Melville}, \citenamefont {Niedzielski}, \citenamefont {Weber},
  \citenamefont {Yoder}, \citenamefont {Lidar},\ and\ \citenamefont
  {Lupascu}}]{Dai2021Calibration}%
  \BibitemOpen
  \bibfield  {author} {\bibinfo {author} {\bibfnamefont {X.}~\bibnamefont
  {Dai}}, \bibinfo {author} {\bibfnamefont {D.~M.}\ \bibnamefont {Tennant}},
  \bibinfo {author} {\bibfnamefont {R.}~\bibnamefont {Trappen}}, \bibinfo
  {author} {\bibfnamefont {A.~J.}\ \bibnamefont {Martinez}}, \bibinfo {author}
  {\bibfnamefont {D.}~\bibnamefont {Melanson}}, \bibinfo {author}
  {\bibfnamefont {M.~A.}\ \bibnamefont {Yurtalan}}, \bibinfo {author}
  {\bibfnamefont {Y.}~\bibnamefont {Tang}}, \bibinfo {author} {\bibfnamefont
  {S.}~\bibnamefont {Novikov}}, \bibinfo {author} {\bibfnamefont {J.~A.}\
  \bibnamefont {Grover}}, \bibinfo {author} {\bibfnamefont {S.~M.}\
  \bibnamefont {Disseler}}, \bibinfo {author} {\bibfnamefont {J.~I.}\
  \bibnamefont {Basham}}, \bibinfo {author} {\bibfnamefont {R.}~\bibnamefont
  {Das}}, \bibinfo {author} {\bibfnamefont {D.~K.}\ \bibnamefont {Kim}},
  \bibinfo {author} {\bibfnamefont {A.~J.}\ \bibnamefont {Melville}}, \bibinfo
  {author} {\bibfnamefont {B.~M.}\ \bibnamefont {Niedzielski}}, \bibinfo
  {author} {\bibfnamefont {S.~J.}\ \bibnamefont {Weber}}, \bibinfo {author}
  {\bibfnamefont {J.~L.}\ \bibnamefont {Yoder}}, \bibinfo {author}
  {\bibfnamefont {D.~A.}\ \bibnamefont {Lidar}}, \ and\ \bibinfo {author}
  {\bibfnamefont {A.}~\bibnamefont {Lupascu}},\ }\bibfield  {title} {\emph
  {\bibinfo {title} {Calibration of flux crosstalk in large-scale flux-tunable
  superconducting quantum circuits}},\ }\href {\doibase
  10.1103/PRXQuantum.2.040313} {\bibfield  {journal} {\bibinfo  {journal} {PRX
  Quantum}\ }\textbf {\bibinfo {volume} {2}},\ \bibinfo {pages} {040313}
  (\bibinfo {year} {2021})}\BibitemShut {NoStop}%
\bibitem [{\citenamefont {Wang}\ \emph {et~al.}(2022)\citenamefont {Wang},
  \citenamefont {Zhao}, \citenamefont {Jin},\ and\ \citenamefont
  {Yu}}]{Wang2022MicrowaveCrosstalk}%
  \BibitemOpen
  \bibfield  {author} {\bibinfo {author} {\bibfnamefont {R.}~\bibnamefont
  {Wang}}, \bibinfo {author} {\bibfnamefont {P.}~\bibnamefont {Zhao}}, \bibinfo
  {author} {\bibfnamefont {Y.}~\bibnamefont {Jin}}, \ and\ \bibinfo {author}
  {\bibfnamefont {H.}~\bibnamefont {Yu}},\ }\bibfield  {title} {\emph {\bibinfo
  {title} {Control and mitigation of microwave crosstalk effect with
  superconducting qubits}},\ }\href {\doibase 10.1063/5.0115393} {\bibfield
  {journal} {\bibinfo  {journal} {Applied Physics Letters}\ }\textbf {\bibinfo
  {volume} {121}},\ \bibinfo {pages} {152602} (\bibinfo {year}
  {2022})}\BibitemShut {NoStop}%
\bibitem [{\citenamefont {Mundada}\ \emph {et~al.}(2019)\citenamefont
  {Mundada}, \citenamefont {Zhang}, \citenamefont {Hazard},\ and\ \citenamefont
  {Houck}}]{Mundada2018Suppression}%
  \BibitemOpen
  \bibfield  {author} {\bibinfo {author} {\bibfnamefont {P.}~\bibnamefont
  {Mundada}}, \bibinfo {author} {\bibfnamefont {G.}~\bibnamefont {Zhang}},
  \bibinfo {author} {\bibfnamefont {T.}~\bibnamefont {Hazard}}, \ and\ \bibinfo
  {author} {\bibfnamefont {A.}~\bibnamefont {Houck}},\ }\bibfield  {title}
  {\emph {\bibinfo {title} {Suppression of qubit crosstalk in a tunable
  coupling superconducting circuit}},\ }\href {\doibase
  10.1103/PhysRevApplied.12.054023} {\bibfield  {journal} {\bibinfo  {journal}
  {Physical Review Applied}\ }\textbf {\bibinfo {volume} {12}},\ \bibinfo
  {pages} {054023} (\bibinfo {year} {2019})}\BibitemShut {NoStop}%
\bibitem [{\citenamefont {Ding}\ \emph {et~al.}(2020)\citenamefont {Ding},
  \citenamefont {Gokhale}, \citenamefont {Lin}, \citenamefont {Rines},
  \citenamefont {Propson},\ and\ \citenamefont
  {Chong}}]{Ding2020FrequencyAware}%
  \BibitemOpen
  \bibfield  {author} {\bibinfo {author} {\bibfnamefont {Y.}~\bibnamefont
  {Ding}}, \bibinfo {author} {\bibfnamefont {P.}~\bibnamefont {Gokhale}},
  \bibinfo {author} {\bibfnamefont {S.~F.}\ \bibnamefont {Lin}}, \bibinfo
  {author} {\bibfnamefont {R.}~\bibnamefont {Rines}}, \bibinfo {author}
  {\bibfnamefont {T.}~\bibnamefont {Propson}}, \ and\ \bibinfo {author}
  {\bibfnamefont {F.~T.}\ \bibnamefont {Chong}},\ }\bibfield  {title} {\emph
  {\bibinfo {title} {Systematic crosstalk mitigation for superconducting qubits
  via frequency-aware compilation}},\ }in\ \href {\doibase
  10.1109/MICRO50266.2020.00028} {\emph {\bibinfo {booktitle} {2020 53rd Annual
  IEEE/ACM International Symposium on Microarchitecture (MICRO)}}}\ (\bibinfo
  {publisher} {IEEE},\ \bibinfo {year} {2020})\ pp.\ \bibinfo {pages}
  {201--214}\BibitemShut {NoStop}%
\bibitem [{\citenamefont {Diestel}(2017)}]{Diestel2017GraphTheory}%
  \BibitemOpen
  \bibfield  {author} {\bibinfo {author} {\bibfnamefont {R.}~\bibnamefont
  {Diestel}},\ }\href {\doibase 10.1007/978-3-662-53622-3} {\emph {\bibinfo
  {title} {Graph Theory}}},\ \bibinfo {edition} {5th}\ ed.,\ \bibinfo {series}
  {Graduate Texts in Mathematics}, Vol.\ \bibinfo {volume} {173}\ (\bibinfo
  {publisher} {Springer},\ \bibinfo {address} {Berlin, Heidelberg},\ \bibinfo
  {year} {2017})\BibitemShut {NoStop}%
\bibitem [{\citenamefont {Coleman}\ and\ \citenamefont
  {Mor{\'e}}(1983)}]{ColemanMore1983SparseJacobian}%
  \BibitemOpen
  \bibfield  {author} {\bibinfo {author} {\bibfnamefont {T.~F.}\ \bibnamefont
  {Coleman}}\ and\ \bibinfo {author} {\bibfnamefont {J.~J.}\ \bibnamefont
  {Mor{\'e}}},\ }\bibfield  {title} {\emph {\bibinfo {title} {Estimation of
  sparse {Jacobian} matrices and graph coloring problems}},\ }\href {\doibase
  10.1137/0720013} {\bibfield  {journal} {\bibinfo  {journal} {SIAM Journal on
  Numerical Analysis}\ }\textbf {\bibinfo {volume} {20}},\ \bibinfo {pages}
  {187} (\bibinfo {year} {1983})}\BibitemShut {NoStop}%
\bibitem [{\citenamefont {Byrd}\ \emph {et~al.}(1995)\citenamefont {Byrd},
  \citenamefont {Lu}, \citenamefont {Nocedal},\ and\ \citenamefont
  {Zhu}}]{Byrd1995LBFGSB}%
  \BibitemOpen
  \bibfield  {author} {\bibinfo {author} {\bibfnamefont {R.~H.}\ \bibnamefont
  {Byrd}}, \bibinfo {author} {\bibfnamefont {P.}~\bibnamefont {Lu}}, \bibinfo
  {author} {\bibfnamefont {J.}~\bibnamefont {Nocedal}}, \ and\ \bibinfo
  {author} {\bibfnamefont {C.}~\bibnamefont {Zhu}},\ }\bibfield  {title} {\emph
  {\bibinfo {title} {A limited memory algorithm for bound constrained
  optimization}},\ }\href {\doibase 10.1137/0916069} {\bibfield  {journal}
  {\bibinfo  {journal} {SIAM Journal on Scientific Computing}\ }\textbf
  {\bibinfo {volume} {16}},\ \bibinfo {pages} {1190} (\bibinfo {year}
  {1995})}\BibitemShut {NoStop}%
\bibitem [{\citenamefont {Zhuang}\ \emph {et~al.}(2026)\citenamefont {Zhuang},
  \citenamefont {Qian}, \citenamefont {Xiao}, \citenamefont {Zhao},
  \citenamefont {Gu}, \citenamefont {Chai},\ and\ \citenamefont
  {Liu}}]{CausalQRevisionPackage}%
  \BibitemOpen
  \bibfield  {author} {\bibinfo {author} {\bibfnamefont {W.-F.}\ \bibnamefont
  {Zhuang}}, \bibinfo {author} {\bibfnamefont {P.}~\bibnamefont {Qian}},
  \bibinfo {author} {\bibfnamefont {X.}~\bibnamefont {Xiao}}, \bibinfo {author}
  {\bibfnamefont {Z.}~\bibnamefont {Zhao}}, \bibinfo {author} {\bibfnamefont
  {Y.-W.}\ \bibnamefont {Gu}}, \bibinfo {author} {\bibfnamefont {X.-D.}\
  \bibnamefont {Chai}}, \ and\ \bibinfo {author} {\bibfnamefont {D.~E.}\
  \bibnamefont {Liu}},\ }\href
  {https://github.com/BAQIS-Quantum/Causal-Q/tree/v2026.11.20.1} {\emph
  {\bibinfo {title} {{Causal-Q}: Code and data for the revised calibration
  benchmarks}}},\ \bibinfo {howpublished} {GitHub, version v2026.11.20.1}
  (\bibinfo {year} {2026})\BibitemShut {NoStop}%
\bibitem [{\citenamefont {{BAQIS Quantum}}(2026)}]{CausalQSoftware}%
  \BibitemOpen
  \bibfield  {author} {\bibinfo {author} {\bibnamefont {{BAQIS Quantum}}},\
  }\href
  {https://github.com/BAQIS-Quantum/Causal-Q/tree/c7c13fcda80cdf8a480bcb3bd5e8c2ed3fcd1c4e}
  {\emph {\bibinfo {title} {{Causal-Q}}}},\ \bibinfo {howpublished} {GitHub
  repository, commit c7c13fc} (\bibinfo {year} {2026})\BibitemShut {NoStop}%
\bibitem [{\citenamefont {Koch}\ \emph {et~al.}(2007)\citenamefont {Koch},
  \citenamefont {Yu}, \citenamefont {Gambetta}, \citenamefont {Houck},
  \citenamefont {Schuster}, \citenamefont {Majer}, \citenamefont {Blais},
  \citenamefont {Devoret}, \citenamefont {Girvin},\ and\ \citenamefont
  {Schoelkopf}}]{koch2007transmon}%
  \BibitemOpen
  \bibfield  {author} {\bibinfo {author} {\bibfnamefont {J.}~\bibnamefont
  {Koch}}, \bibinfo {author} {\bibfnamefont {T.~M.}\ \bibnamefont {Yu}},
  \bibinfo {author} {\bibfnamefont {J.}~\bibnamefont {Gambetta}}, \bibinfo
  {author} {\bibfnamefont {A.~A.}\ \bibnamefont {Houck}}, \bibinfo {author}
  {\bibfnamefont {D.~I.}\ \bibnamefont {Schuster}}, \bibinfo {author}
  {\bibfnamefont {J.}~\bibnamefont {Majer}}, \bibinfo {author} {\bibfnamefont
  {A.}~\bibnamefont {Blais}}, \bibinfo {author} {\bibfnamefont {M.~H.}\
  \bibnamefont {Devoret}}, \bibinfo {author} {\bibfnamefont {S.~M.}\
  \bibnamefont {Girvin}}, \ and\ \bibinfo {author} {\bibfnamefont {R.~J.}\
  \bibnamefont {Schoelkopf}},\ }\bibfield  {title} {\emph {\bibinfo {title}
  {Charge-insensitive qubit design derived from the {Cooper} pair box}},\
  }\href@noop {} {\bibfield  {journal} {\bibinfo  {journal} {Phys. Rev. A}\
  }\textbf {\bibinfo {volume} {76}},\ \bibinfo {pages} {042319} (\bibinfo
  {year} {2007})}\BibitemShut {NoStop}%
\bibitem [{\citenamefont {Kraskov}\ \emph {et~al.}(2004)\citenamefont
  {Kraskov}, \citenamefont {St{\"o}gbauer},\ and\ \citenamefont
  {Grassberger}}]{kraskov2004estimating}%
  \BibitemOpen
  \bibfield  {author} {\bibinfo {author} {\bibfnamefont {A.}~\bibnamefont
  {Kraskov}}, \bibinfo {author} {\bibfnamefont {H.}~\bibnamefont
  {St{\"o}gbauer}}, \ and\ \bibinfo {author} {\bibfnamefont {P.}~\bibnamefont
  {Grassberger}},\ }\bibfield  {title} {\emph {\bibinfo {title} {Estimating
  mutual information}},\ }\href {https://doi.org/10.1103/PhysRevE.69.066138}
  {\bibfield  {journal} {\bibinfo  {journal} {Physical Review E}\ }\textbf
  {\bibinfo {volume} {69}},\ \bibinfo {pages} {066138} (\bibinfo {year}
  {2004})}\BibitemShut {NoStop}%
\bibitem [{\citenamefont {Gao}\ \emph {et~al.}(2017)\citenamefont {Gao},
  \citenamefont {Oh},\ and\ \citenamefont {Viswanath}}]{gao2017demystifying}%
  \BibitemOpen
  \bibfield  {author} {\bibinfo {author} {\bibfnamefont {W.}~\bibnamefont
  {Gao}}, \bibinfo {author} {\bibfnamefont {S.}~\bibnamefont {Oh}}, \ and\
  \bibinfo {author} {\bibfnamefont {P.}~\bibnamefont {Viswanath}},\ }\bibfield
  {title} {\emph {\bibinfo {title} {Demystifying fixed k-nearest neighbor
  information estimators}},\ }in\ \href
  {https://doi.org/10.1109/ISIT.2017.8006766} {\emph {\bibinfo {booktitle}
  {2017 IEEE International Symposium on Information Theory (ISIT)}}}\ (\bibinfo
  {organization} {IEEE},\ \bibinfo {year} {2017})\ pp.\ \bibinfo {pages}
  {1267--1271}\BibitemShut {NoStop}%
\bibitem [{\citenamefont {Lord}\ \emph {et~al.}(2018)\citenamefont {Lord},
  \citenamefont {Sun},\ and\ \citenamefont {Bollt}}]{lord2018geometric}%
  \BibitemOpen
  \bibfield  {author} {\bibinfo {author} {\bibfnamefont {W.~M.}\ \bibnamefont
  {Lord}}, \bibinfo {author} {\bibfnamefont {J.}~\bibnamefont {Sun}}, \ and\
  \bibinfo {author} {\bibfnamefont {E.~M.}\ \bibnamefont {Bollt}},\ }\bibfield
  {title} {\emph {\bibinfo {title} {Geometric k-nearest neighbor estimation of
  entropy and mutual information}},\ }\href {https://doi.org/10.1063/1.5024410}
  {\bibfield  {journal} {\bibinfo  {journal} {Chaos: An Interdisciplinary
  Journal of Nonlinear Science}\ }\textbf {\bibinfo {volume} {28}},\ \bibinfo
  {pages} {033114} (\bibinfo {year} {2018})}\BibitemShut {NoStop}%
\bibitem [{\citenamefont {Ver~Steeg}(2022)}]{NPEETSoftware}%
  \BibitemOpen
  \bibfield  {author} {\bibinfo {author} {\bibfnamefont {G.}~\bibnamefont
  {Ver~Steeg}},\ }\href
  {https://github.com/gregversteeg/NPEET/commit/8b0d9485423f74e5eb199324cf362765596538d3}
  {\emph {\bibinfo {title} {{NPEET}: Non-parametric entropy estimation
  toolbox}}},\ \bibinfo {howpublished} {Version 1.0.1, commit 8b0d948}
  (\bibinfo {year} {2022})\BibitemShut {NoStop}%
\bibitem [{\citenamefont {Sz{\'e}kely}\ \emph {et~al.}(2007)\citenamefont
  {Sz{\'e}kely}, \citenamefont {Rizzo},\ and\ \citenamefont
  {Bakirov}}]{Szekely2007DistanceCorrelation}%
  \BibitemOpen
  \bibfield  {author} {\bibinfo {author} {\bibfnamefont {G.~J.}\ \bibnamefont
  {Sz{\'e}kely}}, \bibinfo {author} {\bibfnamefont {M.~L.}\ \bibnamefont
  {Rizzo}}, \ and\ \bibinfo {author} {\bibfnamefont {N.~K.}\ \bibnamefont
  {Bakirov}},\ }\bibfield  {title} {\emph {\bibinfo {title} {Measuring and
  testing dependence by correlation of distances}},\ }\href {\doibase
  10.1214/009053607000000505} {\bibfield  {journal} {\bibinfo  {journal} {The
  Annals of Statistics}\ }\textbf {\bibinfo {volume} {35}},\ \bibinfo {pages}
  {2769} (\bibinfo {year} {2007})}\BibitemShut {NoStop}%
\end{thebibliography}%

\end{document}